\documentclass[12pt]{amsart}
\usepackage[T1]{fontenc}
\usepackage[utf8]{inputenc}
\usepackage{stix}
\usepackage[a4paper,hmargin=2cm,top=2.4cm,bottom=2.2cm]{geometry}
\usepackage{xcolor}
\usepackage{graphicx}
\usepackage[numbers,sort&compress]{natbib}
\usepackage[colorlinks=true,linkcolor=blue!50!black,citecolor=blue!50!black,urlcolor=blue!50!black]{hyperref}
\hypersetup{hypertexnames=false}
\allowdisplaybreaks[1]

\newtheorem{theorem}{Theorem}[section]
\newtheorem{definition}{Definition}[section]
\newtheorem{proposition}{Proposition}[section]
\newtheorem{remark}{Remark}[section]
\newtheorem{corollary}{Corollary}[section]
\newtheorem{lemma}{Lemma}[section]
\def\nn{\nonumber}
\newcommand{\fq}{\mathfrak{q}}
\newcommand{\pn}[1]{[#1]_{\mathcal{R}(p,q)}}
\newcommand{\pf}[1]{[#1]!_{\mathcal{R}(p,q)}}
\newcommand{\dR}{d_{\mathcal{R}(p,q)}}
\newcommand{\GR}{\Gamma_{\mathcal{R}(p,q)}}
\newcommand{\BR}{\mathfrak{B}_{\mathcal{R}(p,q)}}
\newcommand{\BB}{\mathcal{B}_{\mathcal{R}(p,q)}}
\newcommand{\Gq}{\Gamma_{\mathfrak{q}}}
\newcommand{\Bq}{\mathrm{B}_{\mathfrak{q}}}
\newcommand{\Kq}{K_{\mathfrak{q}}}
\newcommand{\Hphi}{\textnormal{(H}_{\phi}\textnormal{)}}
\newcommand{\Pch}[2]{\big(#1\big)_{#2}}

\newcommand{\EE}{\mathbb{E}}
\newcommand{\PP}{\mathbb{P}}
\newcommand{\XB}[2]{\Xi^{\mathrm{B}}_{#1}(#2)}
\newcommand{\XF}[2]{\Xi^{\mathrm{F}}_{#1}(#2)}
\newcommand{\ZB}[2]{Z^{\mathrm{B}}_{#1}(#2)}
\newcommand{\ZF}[2]{Z^{\mathrm{F}}_{#1}(#2)}
\newcommand{\Zp}{\mathcal{Z}}
\newcommand{\Hgauge}{\textnormal{(H}^{c}_{\phi}\textnormal{)}}
\newcommand{\qbin}[2]{\bigg[\begin{array}{c} #1 \\ #2\end{array}\bigg]_{\fq}}
\newcommand{\Rbin}[2]{\bigg[\begin{array}{c} #1 \\ #2\end{array}\bigg]_{\mathcal{R}(p,q)}}
\newcommand{\qbins}[2]{\big[\begin{smallmatrix} #1 \\ #2\end{smallmatrix}\big]_{\fq}}
\newcommand{\Rbins}[2]{\big[\begin{smallmatrix} #1 \\ #2\end{smallmatrix}\big]_{\mathcal{R}(p,q)}}

\newcommand{\MM}{\mathcal{M}}
\newcommand{\SR}{S_{\mathcal{R}(p,q)}}

\newcommand{\qhyp}[5]{{}_{#1}\phi_{#2}\left(\begin{matrix}#3\\ #4\end{matrix}\,\middle|\,\fq;\,#5\right)}
\newcommand{\bhyp}[5]{{}_{#1}\psi_{#2}\left(\begin{matrix}#3\\ #4\end{matrix}\,\middle|\,\fq;\,#5\right)}
\newcommand{\Rhyp}[5]{{}_{#1}F_{#2}^{\mathcal{R}(p,q)}\left(\begin{matrix}#3\\ #4\end{matrix}\,\middle|\,#5\right)}

\makeatletter
\@namedef{subjclassname@2020}{\textup{2020} Mathematics Subject Classification}
\makeatother

\begin{document}
\everymath{\displaystyle}

\title[Deformed statistics of two quantum gases]{$\mathcal{R}(p,q)-$deformed Bose-Einstein and Fermi-Dirac statistics of two quantum gases of spin $\left(\frac{1}{2}\right)$ type: hypergeometric representation, probability distributions and conditional entropies}

\author{Kawèyim Lankpetre}
\address{Laboratoire de Physique des Matériaux et des Composants à Semi-conducteurs (LPMCS), Department of Physics, Faculty of Sciences, University of Lomé, 01 B.P. 1515, Lomé 01, Togo}
\email{lankpetre.kaweyim.myhal@gmail.com}

\author{Isiaka Aremua}
\address{Laboratoire de Physique des Matériaux et des Composants à Semi-conducteurs (LPMCS), Department of Physics, Faculty of Sciences, University of Lomé, 01 B.P. 1515, Lomé 01, Togo}
\address{International Chair of Mathematical Physics and Applications (ICMPA-UNESCO Chair), University of Abomey-Calavi, 072 B.P. 50, Cotonou, Republic of Benin}
\email{claudisak@gmail.com}

\author{Joseph Désiré Bukweli Kyemba}
\address{International Chair of Mathematical Physics and Applications (ICMPA-UNESCO Chair), University of Abomey-Calavi, 072 B.P. 50, Cotonou, Republic of Benin}
\address{Department of Mathematics, Statistics and Computer Science, Faculty of Sciences and Technology, University of Kinshasa, Kinshasa, Democratic Republic of the Congo}
\email{desire.bukweli@unikin.ac.cd}


\begin{abstract}
In our previous study of the $\mathcal{R}(p,q)-$deformed beta functions of the first and second kind, we established their closed forms and the probability laws that they define. In this article, we show that these two functions describe the statistical physics of two quantum gases with equidistant levels. The function of the first kind is the grand partition function of a Bose gas; that of the second kind is the discrete Mellin transform of the inverse of that of a Fermi gas. When the fugacity fluctuates according to the deformed beta laws, one deformed P\'olya urn realizes both gases. The generating functions of the particle numbers are then ${}_{2}\phi_{1}$ hypergeometric series with opposite first parameters: the normalization of the fermions is the Chu-Vandermonde summation, that of the bosons the Gauss summation, and conditioning on the fugacity gives Heine's transformation. We compute the laws of prediction and retrodiction, the conditional expectations and covariances, and the uncertainty that remains on the fugacity once all levels have been observed. The fugacity and the particle number form a pair of coupled modes whose partition function is the beta function. A level of the Fermi gas, empty or occupied, has only two states: it is of spin $\left(\frac{1}{2}\right)$ type. Finally, we obtain the conditional and relative Shannon entropies of the two gases, and a deformed entropy that composes like the deformed numbers.
\end{abstract}

\maketitle

\section{Introduction}\label{sec:II-intro}

In 1924, Bose recovered Planck's law by changing the way of counting: instead of distributing particles among states, he enumerated occupations \cite{Bose1924}. Fermi then quantized the ideal gas by admitting at most one particle per state \cite{Fermi1926}, and Dirac related these two countings to the symmetry of wave functions \cite{Dirac1926}. Feller gives a purely probabilistic reading: all admissible occupations are equally likely \cite{Feller1968}.

This equiprobability assumes levels of equal energy. For levels separated by a constant gap $\delta$, an occupation $(f_{0},f_{1},\ldots,f_{n-1})$ receives the weight $e^{-\beta\delta\sum_{i}if_{i}}$. The Boltzmann factor $\fq=e^{-\beta\delta}$ enters every enumeration, and the binomial coefficients become Gauss coefficients. Deformed combinatorics is thus the natural combinatorics of quantum gases at finite temperature. It requires a suitable analysis, and this is where the deformed beta functions of \cite{PI} come in.

Equidistant levels are those of the harmonic oscillator. Cold atoms, confined in traps that are often harmonic, offer the most direct experimental realization for the two statistics \cite{BlochDalibardZwerger2008, DalfovoGiorginiPitaevskiiStringari1999}. On the theoretical side, the deformed bosons of Arik and Coon \cite{ArikCoon1976}, Biedenharn \cite{Biedenharn1989} and Macfarlane \cite{Macfarlane1989} led to a thermodynamics built on Jackson's derivative \cite{LavagnoSwamy2002}, and stochastic versions of the two statistics were studied by Charalambides \cite{Charalambides2022} and then by Melong and Hounkonnou \cite{MelongHounkonnouFDBE}.

Three mathematical structures meet in these gases. The first is probabilistic: the sequences of occupations are $\fq-$exchangeable in the sense of Gnedin and Olshanski \cite{GnedinOlshanski2009, GnedinOlshanski2010}, the order of the observations matters, and conditional entropy measures what is learned and what will never be learned. The second is analytic: the generating functions of the two gases are basic hypergeometric series, studied since Heine and presented in \cite{AndrewsAskeyRoy1999, GasperRahman}. Classical identities between these series become statements about particles, with proofs that consist in counting in two ways. The third is algebraic: the addition formula $\pn{a+b}=\phi_{1}^{b}\pn{a}+\phi_{2}^{a}\pn{b}$ acts as the drawing rule of the urn, as the filling probability of a level and as the composition rule of an entropy.

\subsection*{Problem and contributions}

In \cite{PI}, we constructed two deformed beta functions, one by an integral on $[0,1]$, the other on the half-line. A deformed P\'olya law linked them, and a short remark pointed out the presence of the Bose-Einstein and Fermi-Dirac weights. The question remained open: are these functions only objects of analysis, or do they describe an identifiable physical system? And, if this system exists, why are two kinds of functions needed? The classical beta function is at once an Euler integral, the normalization constant of a law and the conjugate prior of the binomial law. In the deformed setting, these roles are shared between two kinds, and exchanging the two arguments is no longer a symmetry. We shall see that the first kind normalizes a counting of bosons and the second a counting of fermions. The defect of symmetry, which could pass for an accident of computation, then expresses that the levels are arranged by increasing energy.

Now the temperature and the chemical potential of a gas are inferred from a measurement, hence with an error. We include it in the model by treating the fugacity as a random variable, in the spirit of the superstatistics of Beck and Cohen \cite{BeckCohen2003}, which averages the equilibrium law over the law of an intensive parameter. Three further questions then arise. What is the occupation probability of a level once the lower levels have been observed? How do two levels without interaction become correlated? What part of the initial ignorance about the fugacity disappears when the whole gas is known? For a fugacity distributed according to the deformed beta laws, each has an exact answer. Finally, a fermionic level has only two states, empty or occupied. It is in this sense that the two gases, linked by the same urn, are said to be of spin $\left(\frac{1}{2}\right)$ type. The realization of this gas by a chain of spins is the subject of \cite{PB}.

The present article shows that the desired system exists, and that it is twofold. It answers the preceding questions under the hypothesis $\Hphi$, which expresses the deformed numbers by means of two functions $\phi_{1}>\phi_{2}>0$, with $\fq=\phi_{2}/\phi_{1}$. The main results are the following.
\begin{enumerate}
\item[\textnormal{(a)}] Up to an explicit factor, $\BR(x,n)$ is the grand partition function of a Bose gas with $n$ levels, and $\BB$ a sum over fugacities of the inverse of that of a Fermi gas (Theorem~\ref{thm:partition-beta}). The pole of $\BR$ at $x=0$ is condensation (Theorem~\ref{thm:BE-cond}).
\item[\textnormal{(b)}] At random fugacity, the levels of the Fermi gas are the successive draws from a deformed P\'olya urn, and the Bose gas is the same urn stopped at the $n-$th black ball (Theorems~\ref{thm:FD-urn}, \ref{thm:BE-super} and~\ref{thm:BF-common}).
\item[\textnormal{(c)}] The generating functions of the two gases are ${}_{2}F_{1}^{\mathcal{R}(p,q)}$ series with first parameter $-n$ and $n$ (Theorem~\ref{thm:hyp-gas}); Heine's transformation, a bilateral series and $\fq-$difference equations follow (Theorems~\ref{thm:hyp-heine} and~\ref{thm:hyp-diff}).
\item[\textnormal{(d)}] Observing levels shifts the arguments of the beta functions (Theorems~\ref{thm:bayes-beta} to~\ref{thm:hyp-cond}). Unlike in the classical case, the fugacity is never fully revealed (Theorem~\ref{thm:martingale}).
\item[\textnormal{(e)}] The weighted occupations, the beta variables and the fugacity-particle pair have covariances in closed form (Theorems~\ref{thm:cov-eps}, \ref{thm:cov-beta} and~\ref{thm:pair-cov}).
\item[\textnormal{(f)}] The relative entropy of two deformed beta laws is the Bregman divergence of the logarithm of the beta function (Theorem~\ref{thm:bregman}), and the $\mathcal{R}(p,q)-$deformed entropy composes like the deformed numbers (Theorem~\ref{thm:SR}).
\end{enumerate}

\subsection*{Organization of the article}

The formulas borrowed from \cite{PI} are collected in Section~\ref{sec:frame}. The two gases, their urn and their hypergeometric series occupy Section~\ref{sec:BE-FD}. Conditioning, covariances and the pair of coupled modes are treated in Section~\ref{sec:cond}, and the entropies in Section~\ref{sec:entropy}. Section~\ref{sec:II-gauge} reviews the usual deformations. A second article \cite{PB} continues the study on the quantum side, starting from a chain of spins $\left(\frac{1}{2}\right)$.

\begingroup\everymath{\displaystyle}
\section{Framework: deformed numbers, beta laws and urn}\label{sec:frame}

\emph{This section gathers the definitions and formulas used below, borrowed from \cite{PI}, where they are proved. Formulas that can be checked in one line come with that line. A reader who knows \cite{PI} may go directly to Section~\ref{sec:BE-FD}.}

\medskip\noindent\textbf{Deformed numbers and powers.}
Following \cite{HounkBuk, Mahouton_Kyemba_Rpq_calculs}, let $\mathcal{R}(u,v)$ be a meromorphic structure function such that $\mathcal{R}(p^{n},q^{n})>0$ for $n\in\mathbb{N}$ and $\mathcal{R}(1,1)=0$.

\begin{definition}[Two-root hypothesis]\label{def:Hphi}
The structure function satisfies hypothesis $\Hphi$ if there exist two deformation functions $\phi_{1}=\phi_{1}(p,q)$ and $\phi_{2}=\phi_{2}(p,q)$, meromorphic in $(p,q)$ like the function $\mathcal{R}(p,q)$ itself, whose values at the pair $(p,q)$ under consideration are real and satisfy $\phi_{1}>\phi_{2}>0$, such that $\mathcal{R}(p^{n},q^{n})=(\phi_{1}^{n}-\phi_{2}^{n})/(\phi_{1}-\phi_{2})$ for $n\in\mathbb{N}\cup\{0\}$. One then puts, for $a\in\mathbb{C}$, $n,r\in\mathbb{N}\cup\{0\}$ and $0\leq k\leq n$,
\begin{align}
\fq&:=\frac{\phi_{2}}{\phi_{1}}\in(0,1),\qquad \pn{a}:=\frac{\phi_{1}^{a}-\phi_{2}^{a}}{\phi_{1}-\phi_{2}},\qquad [a]_{\fq}:=\frac{1-\fq^{a}}{1-\fq},\label{eq:II-num}\\
\pf{n}&:=\prod_{j=1}^{n}\pn{j},\qquad \Pch{\pn{a}}{r}:=\prod_{i=0}^{r-1}\pn{a+i},\qquad [a]_{r,\mathcal{R}(p,q)}:=\prod_{i=0}^{r-1}\pn{a-i},\label{eq:II-poch}\\
\Rbin{n}{k}&:=\frac{\pf{n}}{\pf{k}\,\pf{n-k}},\nn\\
(1\ominus b)^{n}_{\mathcal{R}(p,q)}&:=\prod_{k=0}^{n-1}(\phi_{1}^{k}-\phi_{2}^{k}b),\qquad (1\oplus b)^{n}_{\mathcal{R}(p,q)}:=\prod_{k=0}^{n-1}(\phi_{1}^{k}+\phi_{2}^{k}b),\label{eq:II-pow}
\end{align}
and $[a]_{r,\fq}$, $\qbins{n}{k}$ denote the analogous quantities built on $[a]_{\fq}$, with $(b;\fq)_{n}=\prod_{k=0}^{n-1}(1-b\fq^{k})$, $(b;\fq)_{\infty}=\prod_{k\geq0}(1-b\fq^{k})$ and $(b;\fq)_{-n}=1/(b\fq^{-n};\fq)_{n}$.
\end{definition}

\begin{lemma}[Conversions and addition formula]\label{lem:powers}
Suppose $\Hphi$. Then, for $a,b\in\mathbb{C}$, $n,r\in\mathbb{N}\cup\{0\}$ and $0\leq k\leq n$,
\begin{enumerate}
\item[\textnormal{(i)}] $(1\ominus b)^{n}_{\mathcal{R}(p,q)}=\phi_{1}^{\binom{n}{2}}(b;\fq)_{n}$ and $(1\oplus b)^{n}_{\mathcal{R}(p,q)}=\phi_{1}^{\binom{n}{2}}(-b;\fq)_{n}$;
\item[\textnormal{(ii)}] $\pn{a+b}=\phi_{1}^{b}\pn{a}+\phi_{2}^{a}\pn{b}$;
\item[\textnormal{(iii)}] $(1\ominus b)^{n}_{\mathcal{R}(p,q)}=\sum_{k=0}^{n}(-1)^{k}\Rbin{n}{k}\phi_{1}^{\binom{n-k}{2}}\phi_{2}^{\binom{k}{2}}b^{k}$;
\item[\textnormal{(iv)}] the following conversions hold:
\end{enumerate}
\begin{align}
\Pch{\pn{a}}{r}&=\phi_{1}^{r(a-1)+\binom{r}{2}}\,\frac{(\fq^{a};\fq)_{r}}{(1-\fq)^{r}},\qquad
\frac{\Pch{\pn{a}}{r}}{\Pch{\pn{b}}{r}}=\phi_{1}^{r(a-b)}\,\frac{(\fq^{a};\fq)_{r}}{(\fq^{b};\fq)_{r}},\label{eq:conv-poch}\\
[a]_{r,\mathcal{R}(p,q)}&=\phi_{1}^{ra-\binom{r+1}{2}}\,[a]_{r,\fq},\label{eq:conv-fact}\\
\Rbin{n}{k}&=\phi_{1}^{k(n-k)}\qbin{n}{k} .\label{eq:conv-binom}
\end{align}
\end{lemma}
{\it Proof.}
(i) $\phi_{1}^{k}-\phi_{2}^{k}b=\phi_{1}^{k}(1-\fq^{k}b)$ and $\sum_{k=0}^{n-1}k=\binom{n}{2}$. (ii) $(\phi_{1}-\phi_{2})(\phi_{1}^{b}\pn{a}+\phi_{2}^{a}\pn{b})=\phi_{1}^{a+b}-\phi_{1}^{b}\phi_{2}^{a}+\phi_{2}^{a}\phi_{1}^{b}-\phi_{2}^{a+b}$. (iv) All relations follow from $\pn{a}=\phi_{1}^{a-1}[a]_{\fq}$ by taking products, with $\sum_{i=0}^{r-1}(a+i-1)=r(a-1)+\binom{r}{2}$, $\sum_{i=0}^{r-1}(a-i-1)=ra-\binom{r+1}{2}$ and $\binom{n}{2}-\binom{k}{2}-\binom{n-k}{2}=k(n-k)$. (iii) is the Gauss formula $(b;\fq)_{n}=\sum_{k}(-1)^{k}\fq^{\binom{k}{2}}\qbins{n}{k}b^{k}$ \cite{GasperRahman} multiplied by $\phi_{1}^{\binom{n}{2}}$ and converted by (iv). \hfill\(\Box\)

Two classical summations of \cite{GasperRahman} are used: the $\fq-$binomial theorem and Ramanujan's summation.

\begin{lemma}\label{lem:binomial}
For $b\in\mathbb{C}$ and $|w|<1$, respectively $|b/a|<|w'|<1$,
\begin{align}
\sum_{n\geq0}\frac{(b;\fq)_{n}}{(\fq;\fq)_{n}}\,w^{n}&=\frac{(bw;\fq)_{\infty}}{(w;\fq)_{\infty}},\label{eq:II-qbinom}\\
\sum_{k\in\mathbb{Z}}\frac{(a;\fq)_{k}}{(b;\fq)_{k}}\,w'^{\,k}&=\frac{(\fq,b/a,aw',\fq/(aw');\fq)_{\infty}}{(b,\fq/a,w',b/(aw');\fq)_{\infty}} .\label{eq:psi11}
\end{align}
\end{lemma}

\medskip\noindent\textbf{Deformed gamma and beta functions.}
The deformed integral on $[0,a]$ and the bilateral integral are
\begin{align*}
\int_{0}^{a}f(t)\,\dR t&=(1-\fq)\,a\sum_{k\geq0}\fq^{k}f\Big(\frac{a\fq^{k}}{\phi_{1}}\Big),\qquad
\int_{0}^{\infty;a}f(t)\,\dR t=(1-\fq)\,a\sum_{k\in\mathbb{Z}}\fq^{k}f\Big(\frac{a\fq^{k}}{\phi_{1}}\Big),
\end{align*}
and the powers with complex exponent are $(1\ominus b)^{\alpha}_{\mathcal{R}(p,q)}=\phi_{1}^{\alpha(\alpha-1)/2}(b;\fq)_{\infty}/(b\fq^{\alpha};\fq)_{\infty}$, with $-b$ in place of $b$ for $\oplus$.

\begin{definition}[{Deformed beta functions \cite{PI}}]\label{def:beta2}
Suppose $\Hphi$. For $x,y>0$, the deformed beta functions of the first and second kind are
\begin{align}
\BR(x,y)&:=\int_{0}^{1}t^{x-1}(1\ominus\phi_{2}t)^{y-1}_{\mathcal{R}(p,q)}\,\dR t,\qquad
\BB(x,y):=\int_{0}^{\infty;1}\frac{t^{x-1}}{(1\oplus\phi_{1}t)^{x+y}_{\mathcal{R}(p,q)}}\,\dR t .\label{eq:II-beta-def}
\end{align}
\end{definition}

\begin{proposition}[{Closed forms and shifts \cite{PI}}]\label{prop:II-beta}
Suppose $\Hphi$, $x,y>0$ and $k,u\in\mathbb{N}\cup\{0\}$. Then
\begin{align}
\Gq(x)&=\frac{(\fq;\fq)_{\infty}}{(\fq^{x};\fq)_{\infty}}(1-\fq)^{1-x},\qquad \Bq(x,y)=\frac{\Gq(x)\Gq(y)}{\Gq(x+y)},\label{eq:Jackson-gamma}\\
\GR(x)&=\phi_{1}^{\frac{(x-1)(x-2)}{2}}\,\Gq(x),\nn\\
\GR(x+1)&=\pn{x}\,\GR(x),\quad \GR(k+1)=\pf{k},\label{eq:gamma1-closed}\\
\BR(x,y)&=\phi_{1}^{\frac{(y-1)(2x+y-2)}{2}}\,\frac{\GR(x)\,\GR(y)}{\GR(x+y)}\nn\\
&=\phi_{1}^{1-x+\frac{(y-1)(y-2)}{2}}\,\Bq(x,y),\label{eq:beta1-gamma}\\
\BB(x,y)&=(1-\fq)\,\phi_{1}^{1-x-\frac{(x+y)(x+y-1)}{2}}\sum_{l\in\mathbb{Z}}\fq^{lx}\,\frac{(-\fq^{l+x+y};\fq)_{\infty}}{(-\fq^{l};\fq)_{\infty}},\label{eq:beta2-series}\\
\frac{\BR(x+k,y+u)}{\BR(x,y)}&=\phi_{1}^{\,k(y-1)+u(x+y)+ku+\frac{u(u-3)}{2}}\,\frac{\Pch{\pn{x}}{k}\,\Pch{\pn{y}}{u}}{\Pch{\pn{x+y}}{k+u}},\label{eq:II-shift1}\\
\frac{\BB(x+k,y+u)}{\BB(x,y)}&=\phi_{1}^{-k-uy-\frac{u(u-1)}{2}}\,\phi_{2}^{-kx-\frac{k(k-1)}{2}}\,\frac{\Pch{\pn{x}}{k}\,\Pch{\pn{y}}{u}}{\Pch{\pn{x+y}}{k+u}} .\label{eq:II-shift2}
\end{align}
\end{proposition}

The function of the second kind involves the theta quotient
\begin{align}
\Kq(z)&:=\frac{(-\fq^{z},-\fq^{1-z};\fq)_{\infty}}{(-1,-\fq;\fq)_{\infty}},\qquad \Kq(z+1)=\fq^{-z}\,\Kq(z),\qquad \Kq(z+k)=\fq^{-kz-\binom{k}{2}}\,\Kq(z),\label{eq:II-K}
\end{align}
the second relation following from $(1+\fq^{-z})/(1+\fq^{z})=\fq^{-z}$ and the third by iteration, for $k\in\mathbb{N}$.

\medskip\noindent\textbf{The two deformed beta laws and their indices.}
The deformed beta law of the first kind $\mu^{(1)}_{x,y}$ is carried by the nodes $t_{j}=\fq^{j}/\phi_{1}$, $j\geq0$, and that of the second kind $\mu^{(2)}_{x,y}$ by the nodes $t_{l}=\fq^{l}/\phi_{1}$, $l\in\mathbb{Z}$, with masses proportional to the terms of the series defining $\BR(x,y)$ and $\BB(x,y)$ \cite{PI}.

\begin{definition}\label{def:indices}
If $T$ has law $\mu^{(1)}_{x,y}$ and $T'$ has law $\mu^{(2)}_{x,y}$, their indices $J=J_{x,y}\in\mathbb{N}\cup\{0\}$ and $L=L_{x,y}\in\mathbb{Z}$ are defined by $T=\fq^{J}/\phi_{1}$ and $T'=\fq^{L}/\phi_{1}$.
\end{definition}

\begin{theorem}[{Law of the first index \cite{PI}}]\label{thm:J-pgf}
Suppose $\Hphi$, $x,y>0$, $j\in\mathbb{N}\cup\{0\}$, $r\in\mathbb{N}$ and $|s|<\fq^{-x}$. Then
\begin{align}
\PP(J=j)&=\frac{(\fq^{x};\fq)_{\infty}}{(\fq^{x+y};\fq)_{\infty}}\,\frac{(\fq^{y};\fq)_{j}}{(\fq;\fq)_{j}}\,\fq^{jx},\label{eq:J-law-q}\\
\EE\big[s^{J}\big]&=\frac{(\fq^{x},s\fq^{x+y};\fq)_{\infty}}{(\fq^{x+y},s\fq^{x};\fq)_{\infty}},\label{eq:J-pgf}\\
\log\EE\big[s^{J}\big]&=\sum_{m\geq1}\frac{\fq^{mx}}{m}\,[y]_{\fq^{m}}\,(s^{m}-1),\qquad \fq^{mx}[y]_{\fq^{m}}=\big(\phi_{2}^{x}\phi_{1}^{1-x-y}\big)^{m}\,\frac{\pn{my}}{\pn{m}},\label{eq:J-levy}\\
\EE\big([J]_{r,\fq}\big)&=A_{x}^{\,r}\,\frac{\Pch{\pn{y}}{r}}{\Pch{\pn{x+y}}{r}},\qquad A_{x}:=\frac{\phi_{1}\phi_{2}^{x}}{\phi_{1}-\phi_{2}},\label{eq:J-fact}\\
\EE\big[T^{r}\big]&=\frac{\BR(x+r,y)}{\BR(x,y)}=\phi_{1}^{r(y-1)}\,\frac{\Pch{\pn{x}}{r}}{\Pch{\pn{x+y}}{r}},\label{eq:moments1}\\
\frac{\partial}{\partial x}\log\BR(x,y)&=-\log\phi_{1}+\log\fq\;\EE[J],\qquad
\frac{\partial^{2}}{\partial x^{2}}\log\BR(x,y)=(\log\fq)^{2}\,\mathrm{Var}[J] .\label{eq:J-dlog}
\end{align}
\end{theorem}
{\it Proof.}
Relation \eqref{eq:J-pgf} is \eqref{eq:II-qbinom} with $b=\fq^{y}$, $w=s\fq^{x}$, and contains the normalization of \eqref{eq:J-law-q}. Its logarithm is expanded by $\log(1-a)=-\sum_{m\geq1}a^{m}/m$, and $[y]_{\fq^{m}}=(1-\fq^{my})/(1-\fq^{m})=\phi_{1}^{-m(y-1)}\pn{my}/\pn{m}$. For \eqref{eq:J-dlog}, one differentiates $\BR(x,y)=(1-\fq)\phi_{1}^{1-x+(y-1)(y-2)/2}\sum_{j}\fq^{jx}c_{j}$, where $c_{j}$ does not depend on $x$. The remaining two relations are proved in \cite{PI}. \hfill\(\Box\)

\begin{theorem}[{Law of the second index \cite{PI}}]\label{thm:L-law}
Suppose $\Hphi$, $x,y>0$, $l\in\mathbb{Z}$ and $-x<u<y$. Then
\begin{align}
\PP(L=l)&=\frac{1}{\psi_{x,y}}\,\frac{(-1;\fq)_{l}}{(-\fq^{x+y};\fq)_{l}}\,\fq^{lx},\qquad
\psi_{x,y}=\frac{(\fq,\fq^{x+y},-\fq^{x},-\fq^{1-x};\fq)_{\infty}}{(-\fq^{x+y},-\fq,\fq^{x},\fq^{y};\fq)_{\infty}},\label{eq:psi-xy}\\
\EE\big[\fq^{uL}\big]&=\frac{\Kq(x+u)}{\Kq(x)}\,\frac{(\fq^{x},\fq^{y};\fq)_{\infty}}{(\fq^{x+u},\fq^{y-u};\fq)_{\infty}} .\label{eq:L-mellin}
\end{align}
\end{theorem}

\medskip\noindent\textbf{Deformed trial schemes, urn and P\'olya law.}
For $\sigma=(\sigma_{0},\sigma_{1},\ldots,\sigma_{n-1})\in\{0,1\}^{n}$, $\mathrm{inv}(\sigma)$ is the number of pairs $i<i'$ such that $\sigma_{i}=0$ and $\sigma_{i'}=1$, and \cite{Andrews1976}
\begin{align}
\sum_{\sigma:\ \sum_{i}\sigma_{i}=k}\fq^{\mathrm{inv}(\sigma)}&=\qbin{n}{k} .\label{eq:inversions}
\end{align}

\begin{definition}\label{def:binomial-laws}
Suppose $\Hphi$. For $n\in\mathbb{N}$, $0\leq k\leq n$, $0\leq w\leq1$, $\zeta\geq0$ and $x,y>0$, put
\begin{align}
b^{(1)}_{n,w}(k)&:=\qbin{n}{k}w^{k}(w;\fq)_{n-k}=\phi_{1}^{\binom{k}{2}-\binom{n}{2}}\Rbin{n}{k}w^{k}(1\ominus w)^{n-k}_{\mathcal{R}(p,q)},\label{eq:bin1}\\
b^{(2)}_{n,\zeta}(k)&:=\qbin{n}{k}\frac{\fq^{\binom{k}{2}}\zeta^{k}}{(-\zeta;\fq)_{n}}=\Rbin{n}{k}\frac{\phi_{1}^{\binom{n-k}{2}}\phi_{2}^{\binom{k}{2}}\zeta^{k}}{(1\oplus\zeta)^{n}_{\mathcal{R}(p,q)}},\label{eq:bin2}\\
\pi_{n;x,y}(k)&:=\Rbin{n}{k}\phi_{1}^{x(n-k)}\phi_{2}^{yk}\,\frac{\Pch{\pn{x}}{k}\,\Pch{\pn{y}}{n-k}}{\Pch{\pn{x+y}}{n}} .\label{eq:polya}
\end{align}
\end{definition}

The law $b^{(1)}_{n,w}$ is that of the number of successes in $n$ trials where the success probability equals $w$ at the start and is multiplied by $\fq$ after each failure: a sequence $\sigma$ with $k$ successes has probability $w^{k}\fq^{\mathrm{inv}(\sigma)}(w;\fq)_{n-k}$ \cite{Charalambides2010, Kupershmidt2000}. The law $b^{(2)}_{n,\zeta}$ is that of the number of successes in $n$ independent trials, the $(i+1)-$th having success probability $\zeta\phi_{2}^{i}/(\phi_{1}^{i}+\zeta\phi_{2}^{i})$.

\begin{theorem}[{Deformed P\'olya law and urn \cite{PI}}]\label{thm:polya}
Suppose $\Hphi$, $n\in\mathbb{N}$ and $x,y>0$. Then:
\begin{enumerate}
\item[\textnormal{(i)}] $\pi_{n;x,y}$ is a probability law on $\{0,1,\ldots,n\}$, and
\begin{align}
\pi_{n;x,y}(k)&=\qbin{n}{k}\fq^{yk}\,\frac{(\fq^{x};\fq)_{k}(\fq^{y};\fq)_{n-k}}{(\fq^{x+y};\fq)_{n}},\qquad
\sum_{k=0}^{n}[k]_{\fq}\,\pi_{n;x,y}(k)=\phi_{2}^{y}\phi_{1}^{1-n}\,\frac{\pn{n}\,\pn{x}}{\pn{x+y}};\label{eq:polya-q}
\end{align}
\item[\textnormal{(ii)}] if $T$ has law $\mu^{(1)}_{x,y}$ and $w(T):=\phi_{2}\fq^{y-1}T=\fq^{y+J}$, the mixture of the laws $b^{(1)}_{n,w(T)}$ is $\pi_{n;x,y}$;
\item[\textnormal{(iii)}] if $T'$ has law $\mu^{(2)}_{x,y}$ and $\zeta(T'):=\phi_{1}\fq^{x+y}T'=\fq^{x+y+L}$, the mixture of the laws $b^{(2)}_{n,\zeta(T')}$ is $\pi_{n;x,y}$;
\item[\textnormal{(iv)}] an urn contains white and black balls with initial weights $x$ and $y$; at weights $(w,b)$, a white ball is drawn with probability $\phi_{2}^{b}\pn{w}/\pn{w+b}$, a black one with probability $\phi_{1}^{w}\pn{b}/\pn{w+b}$, and a ball of the drawn colour is added. A sequence of draws $\sigma$ with $k$ white balls (coded by $1$) has probability
\begin{align}
\PP(\sigma)&=\phi_{1}^{(x+k)(n-k)-\mathrm{inv}(\sigma)}\phi_{2}^{yk+\mathrm{inv}(\sigma)}\,\frac{\Pch{\pn{x}}{k}\,\Pch{\pn{y}}{n-k}}{\Pch{\pn{x+y}}{n}}=\fq^{\mathrm{inv}(\sigma)}\,\frac{\pi_{n;x,y}(k)}{\qbins{n}{k}};\label{eq:urn-seq}
\end{align}
\item[\textnormal{(v)}] the total number $K_{\infty}$ of white balls drawn is almost surely finite, with the law of $J_{y,x}$.
\end{enumerate}
\end{theorem}

\begin{remark}[Dual law]\label{rem:polya-dual}
Exchanging $\phi_{1}$ and $\phi_{2}$ in \eqref{eq:polya} gives the $\mathcal{R}(p,q)-$deformed P\'olya law of Hounkonnou and Melong \cite{Mahouton_Melong_Rpq_analogues_distribution},
\begin{align}
\pi^{*}_{n;x,y}(k)&:=\Rbin{n}{k}\phi_{1}^{yk}\phi_{2}^{x(n-k)}\,\frac{\Pch{\pn{x}}{k}\,\Pch{\pn{y}}{n-k}}{\Pch{\pn{x+y}}{n}}=\qbin{n}{k}\fq^{x(n-k)}\,\frac{(\fq^{x};\fq)_{k}(\fq^{y};\fq)_{n-k}}{(\fq^{x+y};\fq)_{n}} .\label{eq:polya-dual}
\end{align}
\end{remark}

Theorem~\ref{thm:polya}(iv) is a statement of de Finetti type: infinite $\fq-$exchangeable sequences, whose law depends only on $k$ and on $\mathrm{inv}$, were classified by Gnedin and Olshanski \cite{GnedinOlshanski2009, GnedinOlshanski2010}. The urn above is the family with deformed beta mixing law, and it is this urn that we shall read as a quantum gas.

\section{The two deformed gases and their partition functions}\label{sec:BE-FD}

Consider $n$ equidistant energy levels $\mathcal{E}_{i}=\mathcal{E}_{0}+i\delta$, $0\leq i\leq n-1$, in equilibrium at inverse temperature $\beta$, and identify the ratio of the deformation functions with the Boltzmann factor, $\fq=\phi_{2}/\phi_{1}=e^{-\beta\delta}$. The model is that of the $\fq-$Bose-Einstein and $\fq-$Fermi-Dirac statistics of \cite{Charalambides2022, MelongHounkonnouFDBE}, related here to the two deformed beta laws.

\begin{proposition}\label{prop:BE-FD}
Suppose $\Hphi$ and $n\in\mathbb{N}$.
\begin{enumerate}
\item[\textnormal{(i)}] (Bose-Einstein) Let $x>0$ and let $\eta_{0},\eta_{1},\ldots,\eta_{n-1}$ be independent variables with laws $\PP(\eta_{i}=f)=(1-\fq^{x+i})\fq^{(x+i)f}$, $f\geq0$, the bosonic occupation numbers of the levels $\mathcal{E}_{i}$ at chemical potential $\mathcal{E}_{0}-x\delta$. Then $J:=\sum_{i=0}^{n-1}\eta_{i}$ has the law of the index $J_{x,n}$, and, if $\sum_{i}f_{i}=j$,
\begin{align}
\PP\big(\eta=f\,\big|\,J=j\big)&=\frac{\fq^{\sum_{i}if_{i}}}{\qbins{n+j-1}{j}}=\frac{\phi_{1}^{\,j(n-1)-\sum_{i}if_{i}}\,\phi_{2}^{\sum_{i}if_{i}}}{\Rbins{n+j-1}{j}} .\label{eq:BE-uniform}
\end{align}
\item[\textnormal{(ii)}] (Fermi-Dirac) Let $\zeta>0$ and let $\xi_{0},\xi_{1},\ldots,\xi_{n-1}$ be independent Bernoulli variables, $\PP(\xi_{i}=1)=\zeta\phi_{2}^{i}/(\phi_{1}^{i}+\zeta\phi_{2}^{i})$, the fermionic occupation numbers of the levels $\mathcal{E}_{i}$ at fugacity $\zeta e^{\beta\mathcal{E}_{0}}$. Then $N:=\sum_{i=0}^{n-1}\xi_{i}$ has law $b^{(2)}_{n,\zeta}$, and, if $\sum_{i}e_{i}=k$,
\begin{align}
\PP\big(\xi=e\,\big|\,N=k\big)&=\frac{\fq^{\sum_{i}ie_{i}-\binom{k}{2}}}{\qbins{n}{k}}=\frac{\phi_{1}^{\,k(n-k)}\,\fq^{\sum_{i}ie_{i}-\binom{k}{2}}}{\Rbins{n}{k}} .\label{eq:FD-uniform}
\end{align}
\end{enumerate}
\end{proposition}
{\it Proof.}
(i) The generating function of $J$ is
\begin{align*}
\EE\big[s^{J}\big]&=\prod_{i=0}^{n-1}\frac{1-\fq^{x+i}}{1-s\fq^{x+i}}=\frac{(\fq^{x};\fq)_{n}}{(s\fq^{x};\fq)_{n}}=\frac{(\fq^{x},s\fq^{x+n};\fq)_{\infty}}{(\fq^{x+n},s\fq^{x};\fq)_{\infty}},
\end{align*}
which is \eqref{eq:J-pgf} for $y=n$. By \eqref{eq:J-law-q}, $\PP(J=j)=(\fq^{x};\fq)_{n}\,\fq^{xj}\,\qbins{n+j-1}{j}$, while $\PP(\eta=f)=(\fq^{x};\fq)_{n}\,\fq^{xj}\,\fq^{\sum_{i}if_{i}}$; the quotient is \eqref{eq:BE-uniform}, and \eqref{eq:conv-binom} gives the second form. (ii) Similarly,
\begin{align*}
\PP(\xi=e)&=\prod_{i=0}^{n-1}\frac{(\zeta\fq^{i})^{e_{i}}}{1+\zeta\fq^{i}}=\frac{\zeta^{k}\,\fq^{\sum_{i}ie_{i}}}{(-\zeta;\fq)_{n}},
\end{align*}
and the quotient by $b^{(2)}_{n,\zeta}(k)=\qbins{n}{k}\fq^{\binom{k}{2}}\zeta^{k}/(-\zeta;\fq)_{n}$ is \eqref{eq:FD-uniform}. \hfill\(\Box\)

\begin{remark}\label{rem:statistics}
For $y=n$, $T=\fq^{J}/\phi_{1}=e^{-\beta\delta J}/\phi_{1}$ is thus, up to the constant $\phi_{1}$, the exponential of the creation energy of $J$ quanta; for non-integer $y$, the L\'evy measure \eqref{eq:J-levy} interpolates the Bose gas to a non-integer number of levels. The conditional laws \eqref{eq:BE-uniform} and \eqref{eq:FD-uniform} depend neither on $x$ nor on $\zeta$.
\end{remark}

\subsection{Partition functions, occupations and canonical laws}\label{subsec:partition}

\emph{We now develop Proposition~\ref{prop:BE-FD}: grand canonical and canonical partition functions, their expression through the deformed beta functions of both kinds, occupation numbers, and then the canonical laws of a single level. The notation is that of Proposition~\ref{prop:BE-FD}; energy is counted from $\mathcal{E}_{0}$ in units of $\delta$, and $\beta\delta=\log(1/\fq)=\log\phi_{1}-\log\phi_{2}$.}

\begin{definition}\label{def:partition}
Suppose $\Hphi$. For $x,y>0$, $\zeta\geq0$, $n\in\mathbb{N}$ and $j,k\in\mathbb{N}\cup\{0\}$, the bosonic and fermionic partition functions are
\begin{align}
\XB{y}{x}&:=\frac{(\fq^{x+y};\fq)_{\infty}}{(\fq^{x};\fq)_{\infty}},&
\ZB{n}{j}&:=\sum_{f\in(\mathbb{N}\cup\{0\})^{n},\ \sum_{i}f_{i}=j}\fq^{\sum_{i=0}^{n-1}if_{i}},\label{eq:def-ZB}\\
\XF{n}{\zeta}&:=\prod_{i=0}^{n-1}\big(1+\zeta\fq^{i}\big),&
\ZF{n}{k}&:=\sum_{e\in\{0,1\}^{n},\ \sum_{i}e_{i}=k}\fq^{\sum_{i=0}^{n-1}ie_{i}} .\label{eq:def-ZF}
\end{align}
\end{definition}

\begin{theorem}[Deformed partition functions]\label{thm:partition}
Suppose $\Hphi$, $x>0$, $\zeta\geq0$, $n\in\mathbb{N}$, $j\in\mathbb{N}\cup\{0\}$ and $0\leq k\leq n$. Then
\begin{align}
\XB{n}{x}&=\prod_{i=0}^{n-1}\frac{1}{1-\fq^{x+i}}
=\frac{\phi_{1}^{\binom{n}{2}}}{(1\ominus\fq^{x})^{n}_{\mathcal{R}(p,q)}}
=\sum_{j\geq0}\fq^{xj}\,\ZB{n}{j},\label{eq:XB}\\
\XF{n}{\zeta}&=\phi_{1}^{-\binom{n}{2}}\,(1\oplus\zeta)^{n}_{\mathcal{R}(p,q)}
=\sum_{k=0}^{n}\zeta^{k}\,\ZF{n}{k},\label{eq:XF}\\
\ZB{n}{j}&=\qbin{n+j-1}{j}=\phi_{1}^{-j(n-1)}\Rbin{n+j-1}{j},\label{eq:ZB}\\
\ZF{n}{k}&=\fq^{\binom{k}{2}}\qbin{n}{k}=\phi_{1}^{-k(n-k)-\binom{k}{2}}\phi_{2}^{\binom{k}{2}}\Rbin{n}{k} .\label{eq:ZF}
\end{align}
\end{theorem}
{\it Proof.}
The factors of index $k\geq n$ in the two infinite products cancel:
\begin{align*}
\XB{n}{x}&=\frac{\prod_{k\geq0}(1-\fq^{x+n+k})}{\prod_{k\geq0}(1-\fq^{x+k})}\\
&=\frac{\prod_{k\geq n}(1-\fq^{x+k})}{\prod_{k\geq0}(1-\fq^{x+k})}\\
&=\prod_{i=0}^{n-1}\frac{1}{1-\fq^{x+i}}\\
&=\frac{1}{(\fq^{x};\fq)_{n}} .
\end{align*}
By Lemma~\ref{lem:powers}(i) with $b=\fq^{x}$, $(\fq^{x};\fq)_{n}=\phi_{1}^{-\binom{n}{2}}(1\ominus\fq^{x})^{n}_{\mathcal{R}(p,q)}$, which gives the second form. Since $0<\fq^{x+i}<1$, each factor is a geometric series, and the finite product of absolutely convergent series expands as
\begin{align*}
\prod_{i=0}^{n-1}\frac{1}{1-\fq^{x+i}}&=\prod_{i=0}^{n-1}\,\sum_{f_{i}\geq0}\fq^{(x+i)f_{i}}\\
&=\sum_{f\in(\mathbb{N}\cup\{0\})^{n}}\fq^{\sum_{i=0}^{n-1}(x+i)f_{i}}\\
&=\sum_{f\in(\mathbb{N}\cup\{0\})^{n}}\fq^{x\sum_{i}f_{i}}\,\fq^{\sum_{i}if_{i}}\\
&=\sum_{j\geq0}\fq^{xj}\sum_{f:\ \sum_{i}f_{i}=j}\fq^{\sum_{i}if_{i}}\\
&=\sum_{j\geq0}\fq^{xj}\,\ZB{n}{j},
\end{align*}
which is \eqref{eq:XB}. The same computation holds with $w\in[0,1)$ in place of $\fq^{x}$, and Lemma~\ref{lem:binomial} with $b=\fq^{n}$ gives
\begin{align*}
\sum_{j\geq0}w^{j}\,\ZB{n}{j}&=\frac{1}{(w;\fq)_{n}}\\
&=\frac{(w\fq^{n};\fq)_{\infty}}{(w;\fq)_{\infty}}\\
&=\sum_{j\geq0}\frac{(\fq^{n};\fq)_{j}}{(\fq;\fq)_{j}}\,w^{j} .
\end{align*}
By uniqueness of power series coefficients and by \eqref{eq:conv-binom},
\begin{align*}
\ZB{n}{j}&=\frac{(\fq^{n};\fq)_{j}}{(\fq;\fq)_{j}}\\
&=\frac{(\fq;\fq)_{n+j-1}}{(\fq;\fq)_{n-1}\,(\fq;\fq)_{j}}\\
&=\qbin{n+j-1}{j}\\
&=\phi_{1}^{-j(n-1)}\Rbin{n+j-1}{j} .
\end{align*}
For fermions, one expands the finite product by choosing in each factor either the term $1$ ($e_{i}=0$) or the term $\zeta\fq^{i}$ ($e_{i}=1$):
\begin{align*}
\prod_{i=0}^{n-1}(1+\zeta\fq^{i})&=\sum_{e\in\{0,1\}^{n}}\,\prod_{i=0}^{n-1}(\zeta\fq^{i})^{e_{i}}\\
&=\sum_{k=0}^{n}\zeta^{k}\sum_{e:\ \sum_{i}e_{i}=k}\fq^{\sum_{i}ie_{i}}\\
&=\sum_{k=0}^{n}\zeta^{k}\,\ZF{n}{k} .
\end{align*}
On the other hand, Lemma~\ref{lem:powers}(i) and then (iii) with $b=-\zeta$ give
\begin{align*}
\prod_{i=0}^{n-1}(1+\zeta\fq^{i})&=\phi_{1}^{-\binom{n}{2}}(1\oplus\zeta)^{n}_{\mathcal{R}(p,q)}\\
&=\sum_{k=0}^{n}\phi_{1}^{-\binom{n}{2}+\binom{n-k}{2}}\,\phi_{2}^{\binom{k}{2}}\,\Rbin{n}{k}\,\zeta^{k}\\
&=\sum_{k=0}^{n}\phi_{1}^{-k(n-k)-\binom{k}{2}}\,\phi_{2}^{\binom{k}{2}}\,\Rbin{n}{k}\,\zeta^{k}\\
&=\sum_{k=0}^{n}\fq^{\binom{k}{2}}\qbin{n}{k}\,\zeta^{k},
\end{align*}
where $\binom{n}{2}=\binom{k}{2}+\binom{n-k}{2}+k(n-k)$ and then \eqref{eq:conv-binom} were used. Identifying the coefficients of $\zeta^{k}$ gives \eqref{eq:XF} and \eqref{eq:ZF}. \hfill\(\Box\)

The next theorem is the central link of this part: up to explicit factors, the deformed beta functions of the two kinds are the partition function of the Bose gas and the discrete Mellin transform of the inverse partition function of the Fermi gas.

\begin{theorem}[Deformed beta functions and partition functions]\label{thm:partition-beta}
Suppose $\Hphi$. \begin{align}
\BR(x,y)&=\phi_{1}^{1-x-y}\,(\phi_{1}-\phi_{2})^{y}\,\GR(y)\;\XB{y}{x},\qquad x,y>0,\label{eq:beta-XB}\\
\BR(x,n)&=\phi_{1}^{1-x-n}\,(\phi_{1}-\phi_{2})^{n}\,\pf{n-1}\;\XB{n}{x},\qquad x>0,\ n\in\mathbb{N},\label{eq:beta-XBn}\\
\BB(x,n-x)&=(1-\fq)\,\phi_{1}^{1-x-\binom{n}{2}}\sum_{l\in\mathbb{Z}}\frac{\fq^{lx}}{\XF{n}{\fq^{l}}},\qquad n\in\mathbb{N},\ 0<x<n,\label{eq:beta-XF}\\
\PP(J_{x,n}=0)&=\frac{1}{\XB{n}{x}},\qquad \PP(N=0)=\frac{1}{\XF{n}{\zeta}} .\label{eq:vacuum}
\end{align}
\end{theorem}
{\it Proof.}
By \eqref{eq:Jackson-gamma},
\begin{align*}
\frac{\Gq(x)}{\Gq(x+y)}&=\frac{(\fq;\fq)_{\infty}(1-\fq)^{1-x}}{(\fq^{x};\fq)_{\infty}}\cdot\frac{(\fq^{x+y};\fq)_{\infty}}{(\fq;\fq)_{\infty}(1-\fq)^{1-x-y}}\\
&=(1-\fq)^{y}\,\frac{(\fq^{x+y};\fq)_{\infty}}{(\fq^{x};\fq)_{\infty}}\\
&=(1-\fq)^{y}\,\XB{y}{x} .
\end{align*}
The second form of \eqref{eq:beta1-gamma} and \eqref{eq:gamma1-closed} then give
\begin{align*}
\BR(x,y)&=\phi_{1}^{1-x+\frac{(y-1)(y-2)}{2}}\,\Bq(x,y)\\
&=\phi_{1}^{1-x+\frac{(y-1)(y-2)}{2}}\,\Gq(y)\,(1-\fq)^{y}\,\XB{y}{x}\\
&=\phi_{1}^{1-x}\,\GR(y)\,(1-\fq)^{y}\,\XB{y}{x}\\
&=\phi_{1}^{1-x}\,\GR(y)\,\phi_{1}^{-y}(\phi_{1}-\phi_{2})^{y}\,\XB{y}{x}\\
&=\phi_{1}^{1-x-y}\,(\phi_{1}-\phi_{2})^{y}\,\GR(y)\,\XB{y}{x},
\end{align*}
since $1-\fq=(\phi_{1}-\phi_{2})/\phi_{1}$. For $y=n$, $\GR(n)=\pf{n-1}$ gives \eqref{eq:beta-XBn}. For \eqref{eq:beta-XF}, the series \eqref{eq:beta2-series} with $s=x+(n-x)=n$ reads
\begin{align*}
\BB(x,n-x)&=(1-\fq)\,\phi_{1}^{1-x-\frac{n(n-1)}{2}}\sum_{l\in\mathbb{Z}}\fq^{lx}\,\frac{(-\fq^{l+n};\fq)_{\infty}}{(-\fq^{l};\fq)_{\infty}}\\
&=(1-\fq)\,\phi_{1}^{1-x-\binom{n}{2}}\sum_{l\in\mathbb{Z}}\frac{\fq^{lx}}{\prod_{i=0}^{n-1}(1+\fq^{l+i})}\\
&=(1-\fq)\,\phi_{1}^{1-x-\binom{n}{2}}\sum_{l\in\mathbb{Z}}\frac{\fq^{lx}}{\XF{n}{\fq^{l}}} .
\end{align*}
Finally, independence of the occupation numbers gives
\begin{align*}
\PP(J_{x,n}=0)&=\prod_{i=0}^{n-1}\PP(\eta_{i}=0)=\prod_{i=0}^{n-1}(1-\fq^{x+i})=\frac{1}{\XB{n}{x}},\\
\PP(N=0)&=\prod_{i=0}^{n-1}\PP(\xi_{i}=0)=\prod_{i=0}^{n-1}\frac{\phi_{1}^{i}}{\phi_{1}^{i}+\zeta\phi_{2}^{i}}=\prod_{i=0}^{n-1}\frac{1}{1+\zeta\fq^{i}}=\frac{1}{\XF{n}{\zeta}} .
\end{align*}
\hfill\(\Box\)

\begin{remark}\label{rem:mellin-fermi}
At the node $t_{l}=\fq^{l}/\phi_{1}$, the quantity $\fq^{l}=\phi_{1}t_{l}$ is a fugacity: \eqref{eq:beta-XF} is the deformed integral $\int_{0}^{\infty;1}t^{x-1}\big(\phi_{1}^{\binom{n}{2}}\XF{n}{\phi_{1}t}\big)^{-1}\dR t$, that is, Definition~\ref{def:beta2} read in terms of fugacity. For $n=2$ and $x=1$ one recovers $\BB(1,1)=1/\phi_{1}$ \cite{PI}.
\end{remark}

\begin{theorem}[Deformed occupation numbers]\label{thm:occupation}
Suppose $\Hphi$, $x>0$, $\zeta>0$, $r\in\mathbb{N}$ and $0\leq i\leq n-1$. Then
\begin{align}
\EE[\eta_{i}]&=\frac{\phi_{2}^{x+i}}{(\phi_{1}-\phi_{2})\,\pn{x+i}},&
\mathrm{Var}[\eta_{i}]&=\frac{(\phi_{1}\phi_{2})^{x+i}}{(\phi_{1}-\phi_{2})^{2}\,\pn{x+i}^{2}},\label{eq:BE-occ}\\
\EE[\xi_{i}]&=\frac{\zeta\phi_{2}^{i}}{\phi_{1}^{i}+\zeta\phi_{2}^{i}},&
\mathrm{Var}[\xi_{i}]&=\frac{\zeta(\phi_{1}\phi_{2})^{i}}{(\phi_{1}^{i}+\zeta\phi_{2}^{i})^{2}},\label{eq:FD-occ}\\
\EE\big([\eta_{i}]_{r,\fq}\big)&=\Big(\frac{\phi_{1}\phi_{2}^{x+i}}{\phi_{1}-\phi_{2}}\Big)^{r}\frac{\pf{r}}{\Pch{\pn{x+i+1}}{r}},&
\EE\big([\xi_{i}]_{r,\fq}\big)&=0\quad(r\geq2),\label{eq:occ-fact}\\
\frac{\EE\big([\eta_{i}]_{2,\fq}\big)}{\EE\big([\eta_{i}]_{\fq}\big)^{2}}&=\frac{\pn{2}\,\pn{x+i+1}}{\pn{x+i+2}}\in(1,1+\fq) .\label{eq:bunching}
\end{align}
\end{theorem}
{\it Proof.}
Put $a=x+i$ and $u=\fq^{a}\in(0,1)$. Then $\PP(\eta_{i}=f)=(1-u)u^{f}$ and
\begin{align*}
\EE[\eta_{i}]&=(1-u)\sum_{f\geq1}fu^{f}\\
&=(1-u)\,\frac{u}{(1-u)^{2}}\\
&=\frac{u}{1-u}\\
&=\frac{\phi_{2}^{a}}{\phi_{1}^{a}-\phi_{2}^{a}}\\
&=\frac{\phi_{2}^{x+i}}{(\phi_{1}-\phi_{2})\,\pn{x+i}} .
\end{align*}
Similarly,
\begin{align*}
\mathrm{Var}[\eta_{i}]&=(1-u)\sum_{f\geq2}f(f-1)u^{f}+\frac{u}{1-u}-\frac{u^{2}}{(1-u)^{2}}\\
&=\frac{2u^{2}}{(1-u)^{2}}+\frac{u}{1-u}-\frac{u^{2}}{(1-u)^{2}}\\
&=\frac{u^{2}+u(1-u)}{(1-u)^{2}}\\
&=\frac{u}{(1-u)^{2}}\\
&=\frac{\phi_{2}^{a}\phi_{1}^{a}}{(\phi_{1}^{a}-\phi_{2}^{a})^{2}}\\
&=\frac{(\phi_{1}\phi_{2})^{x+i}}{(\phi_{1}-\phi_{2})^{2}\,\pn{x+i}^{2}} .
\end{align*}
For the Bernoulli variable $\xi_{i}$ the mean is the success probability, and
\begin{align*}
\mathrm{Var}[\xi_{i}]&=\frac{\zeta\phi_{2}^{i}}{\phi_{1}^{i}+\zeta\phi_{2}^{i}}\Big(1-\frac{\zeta\phi_{2}^{i}}{\phi_{1}^{i}+\zeta\phi_{2}^{i}}\Big)\\
&=\frac{\zeta\phi_{2}^{i}}{\phi_{1}^{i}+\zeta\phi_{2}^{i}}\cdot\frac{\phi_{1}^{i}}{\phi_{1}^{i}+\zeta\phi_{2}^{i}}\\
&=\frac{\zeta(\phi_{1}\phi_{2})^{i}}{(\phi_{1}^{i}+\zeta\phi_{2}^{i})^{2}} .
\end{align*}
The law of $\eta_{i}$ is that of the index $J_{a,1}$, and \eqref{eq:J-fact} with $(x,y)$ replaced by $(a,1)$ gives
\begin{align*}
\EE\big([\eta_{i}]_{r,\fq}\big)&=A_{a}^{\,r}\,\frac{\Pch{\pn{1}}{r}}{\Pch{\pn{a+1}}{r}}\\
&=\Big(\frac{\phi_{1}\phi_{2}^{a}}{\phi_{1}-\phi_{2}}\Big)^{r}\frac{\pf{r}}{\Pch{\pn{a+1}}{r}},
\end{align*}
while $[0]_{r,\fq}=[1]_{r,\fq}=0$ for $r\geq2$. For \eqref{eq:bunching},
\begin{align*}
\frac{\EE\big([\eta_{i}]_{2,\fq}\big)}{\EE\big([\eta_{i}]_{\fq}\big)^{2}}
&=\frac{A_{a}^{2}\,\pn{1}\pn{2}}{\pn{a+1}\pn{a+2}}\cdot\frac{\pn{a+1}^{2}}{A_{a}^{2}\,\pn{1}^{2}}\\
&=\frac{\pn{2}\,\pn{a+1}}{\pn{a+2}}\\
&=\frac{\phi_{1}(1+\fq)\,\phi_{1}^{a}(1-\fq^{a+1})}{\phi_{1}^{a+1}(1-\fq^{a+2})}\\
&=\frac{(1+\fq)(1-\fq^{a+1})}{1-\fq^{a+2}} .
\end{align*}
Since $(1+\fq)(1-\fq^{a+1})-(1-\fq^{a+2})=\fq(1-\fq^{a})>0$, this quotient is strictly greater than $1$, and $1-\fq^{a+1}<1-\fq^{a+2}$ shows that it is strictly less than $1+\fq$. \hfill\(\Box\)

The bounds in \eqref{eq:bunching} are the deformed version of boson bunching, and the vanishing of $\EE([\xi_{i}]_{2,\fq})$ that of the exclusion principle; no valuation factor appears in \eqref{eq:bunching}.

\begin{theorem}[Canonical laws of one level]\label{thm:canonical}
Suppose $\Hphi$, $0\leq i\leq n-1$, $j\in\mathbb{N}$ and $1\leq k\leq n$. Then
\begin{align}
\PP(\eta_{i}\geq r\,|\,J=j)&=\fq^{ir}\,\frac{\ZB{n}{j-r}}{\ZB{n}{j}}
=\phi_{1}^{r(n-1-i)}\phi_{2}^{ir}\,\frac{[j]_{r,\mathcal{R}(p,q)}}{[n+j-1]_{r,\mathcal{R}(p,q)}},\qquad 1\leq r\leq j,\label{eq:BE-can}\\
\EE[\eta_{i}\,|\,J=j]&=\sum_{r=1}^{j}\phi_{1}^{r(n-1-i)}\phi_{2}^{ir}\,\frac{[j]_{r,\mathcal{R}(p,q)}}{[n+j-1]_{r,\mathcal{R}(p,q)}},\label{eq:BE-can-mean}\\
\sum_{i=0}^{n-1}\PP(\eta_{i}\geq1\,|\,J=j)&=\frac{\pn{n}\,\pn{j}}{\pn{n+j-1}},\qquad j\geq1,\label{eq:BE-nonempty}\\
\PP(\xi_{i}=1\,|\,N=k)&=\sum_{r=1}^{k}(-1)^{r-1}\fq^{ir}\,\frac{\ZF{n}{k-r}}{\ZF{n}{k}}\nn\\
&=\sum_{r=1}^{k}(-1)^{r-1}\fq^{r(i-k)+\binom{r+1}{2}}\,\phi_{1}^{r(n-2k+r)}\,\frac{[k]_{r,\mathcal{R}(p,q)}}{[n-k+r]_{r,\mathcal{R}(p,q)}} .\label{eq:FD-can}
\end{align}
\end{theorem}
{\it Proof.}
By Proposition~\ref{prop:BE-FD}, the conditional law of $\eta$ given $J=j$ is $f\mapsto\fq^{\sum_{l}lf_{l}}/\ZB{n}{j}$. The map $f\mapsto f'$ replacing $f_{i}$ by $f_{i}-r$ is a bijection from $\{f:\sum_{l}f_{l}=j,\ f_{i}\geq r\}$ onto $\{f':\sum_{l}f'_{l}=j-r\}$, with $\sum_{l}lf_{l}=\sum_{l}lf'_{l}+ir$; hence
\begin{align*}
\PP(\eta_{i}\geq r\,|\,J=j)&=\frac{1}{\ZB{n}{j}}\sum_{f:\ \sum_{l}f_{l}=j,\ f_{i}\geq r}\fq^{\sum_{l}lf_{l}}\\
&=\frac{\fq^{ir}}{\ZB{n}{j}}\sum_{f':\ \sum_{l}f'_{l}=j-r}\fq^{\sum_{l}lf'_{l}}\\
&=\fq^{ir}\,\frac{\ZB{n}{j-r}}{\ZB{n}{j}}\\
&=\fq^{ir}\,\frac{(\fq;\fq)_{n+j-r-1}}{(\fq;\fq)_{n-1}(\fq;\fq)_{j-r}}\cdot\frac{(\fq;\fq)_{n-1}(\fq;\fq)_{j}}{(\fq;\fq)_{n+j-1}}\\
&=\fq^{ir}\,\frac{[j]_{r,\fq}}{[n+j-1]_{r,\fq}} .
\end{align*}
By \eqref{eq:conv-fact}, $[j]_{r,\fq}=\phi_{1}^{\binom{r+1}{2}-rj}[j]_{r,\mathcal{R}(p,q)}$ and $[n+j-1]_{r,\fq}=\phi_{1}^{\binom{r+1}{2}-r(n+j-1)}[n+j-1]_{r,\mathcal{R}(p,q)}$, so
\begin{align*}
\fq^{ir}\,\frac{[j]_{r,\fq}}{[n+j-1]_{r,\fq}}&=\phi_{2}^{ir}\phi_{1}^{-ir}\,\phi_{1}^{-rj+r(n+j-1)}\,\frac{[j]_{r,\mathcal{R}(p,q)}}{[n+j-1]_{r,\mathcal{R}(p,q)}}\\
&=\phi_{1}^{r(n-1-i)}\phi_{2}^{ir}\,\frac{[j]_{r,\mathcal{R}(p,q)}}{[n+j-1]_{r,\mathcal{R}(p,q)}} .
\end{align*}
The formula $\EE[\eta]=\sum_{r\geq1}\PP(\eta\geq r)$ gives \eqref{eq:BE-can-mean}. For $r=1$, one sums over $i$ by means of the iterated addition formula
\begin{align*}
\sum_{i=0}^{n-1}\phi_{1}^{n-1-i}\phi_{2}^{i}&=\frac{\phi_{1}^{n}-\phi_{2}^{n}}{\phi_{1}-\phi_{2}}=\pn{n},\\
\sum_{i=0}^{n-1}\PP(\eta_{i}\geq1\,|\,J=j)&=\frac{\pn{j}}{\pn{n+j-1}}\sum_{i=0}^{n-1}\phi_{1}^{n-1-i}\phi_{2}^{i}=\frac{\pn{n}\,\pn{j}}{\pn{n+j-1}} .
\end{align*}
For fermions, let $Z^{(i)}(k)$ be the sum \eqref{eq:def-ZF} restricted to the $e$ with $e_{i}=0$. Separating the cases $e_{i}=0$ and $e_{i}=1$, for $k\geq1$,
\begin{align*}
\ZF{n}{k}&=Z^{(i)}(k)+\fq^{i}Z^{(i)}(k-1),\qquad \ZF{n}{0}=Z^{(i)}(0)=1,\\
\fq^{i}Z^{(i)}(k-1)&=\fq^{i}\ZF{n}{k-1}-\fq^{2i}Z^{(i)}(k-2)\\
&=\fq^{i}\ZF{n}{k-1}-\fq^{2i}\ZF{n}{k-2}+\fq^{3i}Z^{(i)}(k-3)\\
&=\sum_{r=1}^{k}(-1)^{r-1}\fq^{ir}\,\ZF{n}{k-r},
\end{align*}
the last line by induction on $k$. Since $\PP(\xi_{i}=1|N=k)=\fq^{i}Z^{(i)}(k-1)/\ZF{n}{k}$, this is the first form of \eqref{eq:FD-can}. By \eqref{eq:ZF},
\begin{align*}
\frac{\ZF{n}{k-r}}{\ZF{n}{k}}&=\fq^{\binom{k-r}{2}-\binom{k}{2}}\,\frac{(\fq;\fq)_{k}(\fq;\fq)_{n-k}}{(\fq;\fq)_{k-r}(\fq;\fq)_{n-k+r}}\\
&=\fq^{\binom{r+1}{2}-rk}\,\frac{[k]_{r,\fq}}{[n-k+r]_{r,\fq}}\\
&=\fq^{\binom{r+1}{2}-rk}\,\phi_{1}^{r(n-k+r)-rk}\,\frac{[k]_{r,\mathcal{R}(p,q)}}{[n-k+r]_{r,\mathcal{R}(p,q)}},
\end{align*}
because $\binom{k-r}{2}-\binom{k}{2}=\frac{(k-r)(k-r-1)-k(k-1)}{2}=\frac{r^{2}+r-2rk}{2}$. Multiplication by $\fq^{ir}$ gives the second form. \hfill\(\Box\)

\begin{corollary}[Uniform limit]\label{cor:uniform}
Suppose $\Hphi$, $\sum_{i}f_{i}=j$, $\sum_{i}e_{i}=k$ and $0\leq i\leq n-1$. Then
\begin{align}
\lim_{\fq\to1^{-}}\PP(\eta=f\,|\,J=j)&=\binom{n+j-1}{j}^{-1},&
\lim_{\fq\to1^{-}}\PP(\xi=e\,|\,N=k)&=\binom{n}{k}^{-1},\label{eq:uniform-limit}\\
\lim_{\fq\to1^{-}}\EE[\eta_{i}\,|\,J=j]&=\frac{j}{n},&
\lim_{\fq\to1^{-}}\PP(\xi_{i}=1\,|\,N=k)&=\frac{k}{n} .\label{eq:uniform-mean}
\end{align}
\end{corollary}
{\it Proof.}
The conditional probabilities are $\fq^{\sum_{i}if_{i}}/\ZB{n}{j}$ and $\fq^{\sum_{i}ie_{i}}/\ZF{n}{k}$. The numerators tend to $1$, and the finite sums \eqref{eq:def-ZB} and \eqref{eq:def-ZF} tend to their numbers of terms, $\binom{n+j-1}{j}$ and $\binom{n}{k}$. The limit laws are invariant under permutations of the levels, so the limiting means do not depend on $i$, and their sums over $i$ equal $j$ and $k$. \hfill\(\Box\)

The equiprobability hypotheses of Bose-Einstein and Fermi-Dirac \cite{Feller1968} are thus recovered. The next two subsections exploit Theorem~\ref{thm:partition-beta}, first for bosons and the law of the first kind, then for fermions and the law of the second kind.

\subsection{Deformed Bose-Einstein statistics and the beta law of the first kind}\label{subsec:BE-beta1}

\emph{Theorem~\ref{thm:partition-beta} allows one to read the law $\mu^{(1)}_{x,y}$ as the grand canonical law of a deformed Bose gas with $y$ levels. We deduce the thermodynamics of the gas, the effect of a change of chemical potential, the union of two blocks of levels, the sharing of bosons between these blocks, and condensation.}

For $y=n\in\mathbb{N}$, $J=\sum_{i=0}^{n-1}\eta_{i}$ denotes the total number of bosons, $\mathcal{U}:=\sum_{i=0}^{n-1}i\,\eta_{i}$ the reduced energy, $\nu_{i}:=\EE[\eta_{i}]$, and $S_{\mathrm{B}}:=-\sum_{f}\PP(\eta=f)\log\PP(\eta=f)$ the entropy.

\begin{theorem}[Thermodynamics of the deformed Bose gas]\label{thm:BE-thermo}
Suppose $\Hphi$, $x>0$, $n\in\mathbb{N}$, $0\leq s\leq1$ and $0<u\leq1$. Then
\begin{align}
\EE\big[s^{J}u^{\,\mathcal{U}}\big]&=\prod_{i=0}^{n-1}\frac{1-\fq^{x+i}}{1-su^{i}\fq^{x+i}},\label{eq:BE-joint}\\
\EE[J]&=\sum_{i=0}^{n-1}\frac{\phi_{2}^{x+i}}{\phi_{1}^{x+i}-\phi_{2}^{x+i}}
=\frac{1}{\log\fq}\Big(\log\phi_{1}+\frac{\partial}{\partial x}\log\BR(x,n)\Big),\label{eq:BE-number}\\
\EE[\mathcal{U}]&=\sum_{i=0}^{n-1}\frac{i\,\phi_{2}^{x+i}}{\phi_{1}^{x+i}-\phi_{2}^{x+i}},\label{eq:BE-energy}\\
S_{\mathrm{B}}&=\log\XB{n}{x}+\beta\delta\,\big(x\,\EE[J]+\EE[\mathcal{U}]\big)\label{eq:BE-entropy1}\\
&=\sum_{i=0}^{n-1}\Big((1+\nu_{i})\log(1+\nu_{i})-\nu_{i}\log\nu_{i}\Big)\label{eq:BE-entropy2}\\
&=\log\frac{\phi_{1}^{x+n-1}\,\BR(x,n)}{(\phi_{1}-\phi_{2})^{n}\,\pf{n-1}}+\beta\delta\,\big(x\,\EE[J]+\EE[\mathcal{U}]\big) .\label{eq:BE-entropy3}
\end{align}
\end{theorem}
{\it Proof.}
By independence of the $\eta_{i}$,
\begin{align*}
\EE\big[s^{J}u^{\,\mathcal{U}}\big]&=\EE\Big[\prod_{i=0}^{n-1}(su^{i})^{\eta_{i}}\Big]\\
&=\prod_{i=0}^{n-1}\EE\big[(su^{i})^{\eta_{i}}\big]\\
&=\prod_{i=0}^{n-1}\,(1-\fq^{x+i})\sum_{f\geq0}(su^{i}\fq^{x+i})^{f}\\
&=\prod_{i=0}^{n-1}\frac{1-\fq^{x+i}}{1-su^{i}\fq^{x+i}} .
\end{align*}
The first form of \eqref{eq:BE-number} and \eqref{eq:BE-energy} are sums of \eqref{eq:BE-occ}. For the second form of \eqref{eq:BE-number}, \eqref{eq:beta-XBn} gives
\begin{align*}
\frac{\partial}{\partial x}\log\BR(x,n)&=-\log\phi_{1}+\frac{\partial}{\partial x}\log\XB{n}{x}\\
&=-\log\phi_{1}-\sum_{i=0}^{n-1}\frac{\partial}{\partial x}\log(1-\fq^{x+i})\\
&=-\log\phi_{1}+\log\fq\sum_{i=0}^{n-1}\frac{\fq^{x+i}}{1-\fq^{x+i}}\\
&=-\log\phi_{1}+\log\fq\;\EE[J] .
\end{align*}
For the entropy, $\PP(\eta=f)=\XB{n}{x}^{-1}\fq^{x\sum_{i}f_{i}+\sum_{i}if_{i}}$ and $\log\fq=-\beta\delta$ give
\begin{align*}
S_{\mathrm{B}}&=-\EE\big[\log\PP(\eta=f)|_{f=\eta}\big]\\
&=\EE\big[\log\XB{n}{x}+\beta\delta(xJ+\mathcal{U})\big]\\
&=\log\XB{n}{x}+\beta\delta\,\big(x\,\EE[J]+\EE[\mathcal{U}]\big).
\end{align*}
With $u_{i}=\fq^{x+i}$ one has $\nu_{i}=u_{i}/(1-u_{i})$, $1+\nu_{i}=1/(1-u_{i})$, $\nu_{i}/(1+\nu_{i})=u_{i}$ and $\beta\delta(x+i)=-\log u_{i}$, whence
\begin{align*}
S_{\mathrm{B}}&=\sum_{i=0}^{n-1}\Big(-\log(1-u_{i})-\nu_{i}\log u_{i}\Big)\\
&=\sum_{i=0}^{n-1}\Big(\log(1+\nu_{i})-\nu_{i}\log\nu_{i}+\nu_{i}\log(1+\nu_{i})\Big)\\
&=\sum_{i=0}^{n-1}\Big((1+\nu_{i})\log(1+\nu_{i})-\nu_{i}\log\nu_{i}\Big).
\end{align*}
Finally, \eqref{eq:beta-XBn} reads $\XB{n}{x}=\phi_{1}^{x+n-1}(\phi_{1}-\phi_{2})^{-n}\BR(x,n)/\pf{n-1}$, which turns \eqref{eq:BE-entropy1} into \eqref{eq:BE-entropy3}. \hfill\(\Box\)

The mean number of bosons is thus the logarithmic derivative of the deformed beta function of the first kind with respect to its first argument, corrected by the term $\log\phi_{1}$; this term is a gauge effect, absent in Jackson's case.

\begin{theorem}[Change of chemical potential]\label{thm:BE-shift}
Suppose $\Hphi$, $x,y>0$, $n\in\mathbb{N}$, $u>-x$, $j\in\mathbb{N}\cup\{0\}$ and $f\in(\mathbb{N}\cup\{0\})^{n}$, where $T_{x,y}=\fq^{J_{x,y}}/\phi_{1}$ has law $\mu^{(1)}_{x,y}$. Then
\begin{align}
\phi_{1}^{u}\,\EE\big[T_{x,y}^{\,u}\big]&=\EE\big[\fq^{uJ_{x,y}}\big]=\frac{\XB{y}{x+u}}{\XB{y}{x}},\label{eq:shift-moment}\\
\frac{\EE\big[T_{x,y}^{\,u}\,\mathbf{1}_{\{J_{x,y}=j\}}\big]}{\EE\big[T_{x,y}^{\,u}\big]}&=\PP\big(J_{x+u,y}=j\big),\label{eq:tilt}\\
\frac{\EE\big[T_{x,n}^{\,u}\,\mathbf{1}_{\{\eta=f\}}\big]}{\EE\big[T_{x,n}^{\,u}\big]}&=\prod_{i=0}^{n-1}\big(1-\fq^{x+u+i}\big)\fq^{(x+u+i)f_{i}},\label{eq:tilt-occ}\\
\EE\big[J_{x+u,y}\big]-\EE\big[J_{x,y}\big]&=\log\fq\int_{0}^{u}\mathrm{Var}\big[J_{x+v,y}\big]\,dv .\label{eq:shift-mean}
\end{align}
\end{theorem}
{\it Proof.}
Since $\phi_{1}T_{x,y}=\fq^{J_{x,y}}$, the generating function \eqref{eq:J-pgf} at $s=\fq^{u}$, with $\fq^{u}<\fq^{-x}$, gives
\begin{align*}
\phi_{1}^{u}\,\EE\big[T_{x,y}^{\,u}\big]&=\EE\big[\fq^{uJ_{x,y}}\big]\\
&=\frac{(\fq^{x};\fq)_{\infty}}{(\fq^{x+y};\fq)_{\infty}}\cdot\frac{(\fq^{x+u+y};\fq)_{\infty}}{(\fq^{x+u};\fq)_{\infty}}\\
&=\frac{\XB{y}{x+u}}{\XB{y}{x}} .
\end{align*}
By \eqref{eq:J-law-q}, $\PP(J_{x,y}=j)=\XB{y}{x}^{-1}\,\frac{(\fq^{y};\fq)_{j}}{(\fq;\fq)_{j}}\,\fq^{jx}$, so
\begin{align*}
\frac{\EE\big[T_{x,y}^{\,u}\,\mathbf{1}_{\{J_{x,y}=j\}}\big]}{\EE\big[T_{x,y}^{\,u}\big]}
&=\frac{\phi_{1}^{-u}\fq^{uj}\,\PP(J_{x,y}=j)}{\phi_{1}^{-u}\,\XB{y}{x+u}/\XB{y}{x}}\\
&=\frac{\XB{y}{x}}{\XB{y}{x+u}}\,\fq^{uj}\,\frac{1}{\XB{y}{x}}\,\frac{(\fq^{y};\fq)_{j}}{(\fq;\fq)_{j}}\,\fq^{jx}\\
&=\frac{1}{\XB{y}{x+u}}\,\frac{(\fq^{y};\fq)_{j}}{(\fq;\fq)_{j}}\,\fq^{j(x+u)}\\
&=\PP\big(J_{x+u,y}=j\big).
\end{align*}
For $y=n$, one replaces $\PP(J=j)$ by $\PP(\eta=f)=\XB{n}{x}^{-1}\fq^{\sum_{i}(x+i)f_{i}}$ with $j=\sum_{i}f_{i}$:
\begin{align*}
\frac{\fq^{u\sum_{i}f_{i}}\,\XB{n}{x}^{-1}\fq^{\sum_{i}(x+i)f_{i}}}{\XB{n}{x+u}/\XB{n}{x}}
&=\frac{\fq^{\sum_{i}(x+u+i)f_{i}}}{\XB{n}{x+u}}\\
&=\prod_{i=0}^{n-1}\big(1-\fq^{x+u+i}\big)\fq^{(x+u+i)f_{i}} .
\end{align*}
Finally, \eqref{eq:J-dlog} gives $\frac{\partial}{\partial x}\big(\log\fq\,\EE[J_{x,y}]\big)=(\log\fq)^{2}\,\mathrm{Var}[J_{x,y}]$, that is $\frac{\partial}{\partial x}\EE[J_{x,y}]=\log\fq\,\mathrm{Var}[J_{x,y}]$, and integration from $x$ to $x+u$ gives \eqref{eq:shift-mean}. \hfill\(\Box\)

Weighting the gas by $T^{u}$ therefore amounts to lowering its chemical potential by $u\delta$. For $u=k\in\mathbb{N}$, \eqref{eq:shift-moment} gives back the moments \eqref{eq:moments1}, since $\XB{y}{x+k}/\XB{y}{x}=(\fq^{x};\fq)_{k}/(\fq^{x+y};\fq)_{k}$.

\begin{theorem}[Union of two blocks of levels]\label{thm:BE-fusion}
Suppose $\Hphi$, $x,y,y'>0$, $n,n'\in\mathbb{N}$ and $m\in\mathbb{N}\cup\{0\}$, the variables on the left of \eqref{eq:fusion-J} and \eqref{eq:fusion-T} being independent. Then
\begin{align}
\XB{y}{x}\;\XB{y'}{x+y}&=\XB{y+y'}{x},\label{eq:fusion-X}\\
J_{x,y}+J_{x+y,y'}&\overset{\mathcal{L}}{=}J_{x,y+y'},\label{eq:fusion-J}\\
\phi_{1}\,T_{x,y}\,T_{x+y,y'}&\overset{\mathcal{L}}{=}T_{x,y+y'},\label{eq:fusion-T}\\
\frac{\BR(x,y)\,\BR(x+y,y')}{\BR(x,y+y')}&=\phi_{1}^{1-x-y}\,\frac{\GR(y)\,\GR(y')}{\GR(y+y')},\label{eq:fusion-beta}\\
\Rbin{n+n'+m-1}{m}&=\sum_{j=0}^{m}\phi_{1}^{jn'}\,\phi_{2}^{(m-j)n}\,\Rbin{n+j-1}{j}\,\Rbin{n'+m-j-1}{m-j} .\label{eq:fusion-binom}
\end{align}
\end{theorem}
{\it Proof.}
\begin{align*}
\XB{y}{x}\;\XB{y'}{x+y}&=\frac{(\fq^{x+y};\fq)_{\infty}}{(\fq^{x};\fq)_{\infty}}\cdot\frac{(\fq^{x+y+y'};\fq)_{\infty}}{(\fq^{x+y};\fq)_{\infty}}\\
&=\frac{(\fq^{x+y+y'};\fq)_{\infty}}{(\fq^{x};\fq)_{\infty}}\\
&=\XB{y+y'}{x} .
\end{align*}
For $s\in[0,1]$, independence and \eqref{eq:J-pgf} give
\begin{align*}
\EE\big[s^{J_{x,y}+J_{x+y,y'}}\big]&=\frac{(\fq^{x},s\fq^{x+y};\fq)_{\infty}}{(\fq^{x+y},s\fq^{x};\fq)_{\infty}}\cdot\frac{(\fq^{x+y},s\fq^{x+y+y'};\fq)_{\infty}}{(\fq^{x+y+y'},s\fq^{x+y};\fq)_{\infty}}\\
&=\frac{(\fq^{x},s\fq^{x+y+y'};\fq)_{\infty}}{(\fq^{x+y+y'},s\fq^{x};\fq)_{\infty}}\\
&=\EE\big[s^{J_{x,y+y'}}\big],
\end{align*}
which is \eqref{eq:fusion-J}; then
\begin{align*}
\phi_{1}\,T_{x,y}\,T_{x+y,y'}&=\phi_{1}\cdot\frac{\fq^{J_{x,y}}}{\phi_{1}}\cdot\frac{\fq^{J_{x+y,y'}}}{\phi_{1}}\\
&=\frac{\fq^{J_{x,y}+J_{x+y,y'}}}{\phi_{1}}\\
&\overset{\mathcal{L}}{=}\frac{\fq^{J_{x,y+y'}}}{\phi_{1}}\\
&=T_{x,y+y'} .
\end{align*}
Substituting \eqref{eq:beta-XB} three times and \eqref{eq:fusion-X},
\begin{align*}
\frac{\BR(x,y)\,\BR(x+y,y')}{\BR(x,y+y')}
&=\phi_{1}^{(1-x-y)+(1-x-y-y')-(1-x-y-y')}\,(\phi_{1}-\phi_{2})^{y+y'-(y+y')}\\
&\qquad\times\frac{\GR(y)\,\XB{y}{x}\;\GR(y')\,\XB{y'}{x+y}}{\GR(y+y')\,\XB{y+y'}{x}}\\
&=\phi_{1}^{1-x-y}\,\frac{\GR(y)\,\GR(y')}{\GR(y+y')}\cdot\frac{\XB{y}{x}\,\XB{y'}{x+y}}{\XB{y+y'}{x}}\\
&=\phi_{1}^{1-x-y}\,\frac{\GR(y)\,\GR(y')}{\GR(y+y')} .
\end{align*}
For \eqref{eq:fusion-binom}, one expands \eqref{eq:fusion-X}, with $y=n$, $y'=n'$, in powers of $\fq^{x}$ by \eqref{eq:XB} and identifies the coefficient of $\fq^{xm}$, with $\XB{n'}{x+n}=\sum_{i}\fq^{xi}\fq^{ni}\ZB{n'}{i}$:
\begin{align*}
\ZB{n+n'}{m}&=\sum_{j=0}^{m}\fq^{n(m-j)}\,\ZB{n}{j}\,\ZB{n'}{m-j},\\
\phi_{1}^{-m(n+n'-1)}\Rbin{n+n'+m-1}{m}&=\sum_{j=0}^{m}\phi_{2}^{n(m-j)}\phi_{1}^{-n(m-j)-j(n-1)-(m-j)(n'-1)}\\
&\qquad\times\Rbin{n+j-1}{j}\Rbin{n'+m-j-1}{m-j}.
\end{align*}
The balance of the exponent of $\phi_{1}$ after multiplication by $\phi_{1}^{m(n+n'-1)}$ is
\begin{align*}
&m(n+n'-1)-n(m-j)-j(n-1)-(m-j)(n'-1)\\
&\qquad=mn+mn'-m-mn+nj-jn+j-mn'+m+jn'-j\\
&\qquad=jn',
\end{align*}
which gives \eqref{eq:fusion-binom}. \hfill\(\Box\)

Relation \eqref{eq:fusion-T} is the deformed analogue of the classical property that the product of independent beta variables with parameters $(x,y)$ and $(x+y,y')$ is a beta variable with parameters $(x,y+y')$. The next result describes how the bosons are shared between the two blocks; it brings out the dual P\'olya law of Remark~\ref{rem:polya-dual}, that is, the law of Hounkonnou and Melong \cite{Mahouton_Melong_Rpq_analogues_distribution}.

\begin{theorem}[Sharing of bosons and dual P\'olya law]\label{thm:BE-share}
Suppose $\Hphi$, $x,y,y'>0$, $m\in\mathbb{N}$ and $0\leq j\leq m$, the two indices being independent; these laws do not depend on $x$. Then
\begin{align}
\PP\big(J_{x,y}=j\,\big|\,J_{x,y}+J_{x+y,y'}=m\big)&=\pi^{*}_{m;y,y'}(j)\nn\\
&=\Rbin{m}{j}\phi_{1}^{y'j}\phi_{2}^{y(m-j)}\,\frac{\Pch{\pn{y}}{j}\,\Pch{\pn{y'}}{m-j}}{\Pch{\pn{y+y'}}{m}},\label{eq:BE-share}\\
\EE\big([J_{x+y,y'}]_{\fq}\,\big|\,J_{x,y}+J_{x+y,y'}=m\big)&=\phi_{2}^{y}\,\phi_{1}^{1-m}\,\frac{\pn{m}\,\pn{y'}}{\pn{y+y'}} .\label{eq:BE-share-mean}
\end{align}
\end{theorem}
{\it Proof.}
By \eqref{eq:J-law-q}, \eqref{eq:fusion-X} and \eqref{eq:fusion-J},
\begin{align*}
&\PP\big(J_{x,y}=j\,\big|\,J_{x,y}+J_{x+y,y'}=m\big)
=\frac{\PP(J_{x,y}=j)\,\PP(J_{x+y,y'}=m-j)}{\PP(J_{x,y+y'}=m)}\\
&\qquad=\frac{\XB{y+y'}{x}}{\XB{y}{x}\XB{y'}{x+y}}\;
\frac{(\fq^{y};\fq)_{j}\,\fq^{jx}}{(\fq;\fq)_{j}}\;\frac{(\fq^{y'};\fq)_{m-j}\,\fq^{(m-j)(x+y)}}{(\fq;\fq)_{m-j}}\;\frac{(\fq;\fq)_{m}}{(\fq^{y+y'};\fq)_{m}\,\fq^{mx}}\\
&\qquad=\frac{(\fq;\fq)_{m}}{(\fq;\fq)_{j}(\fq;\fq)_{m-j}}\;\fq^{jx+(m-j)(x+y)-mx}\;\frac{(\fq^{y};\fq)_{j}\,(\fq^{y'};\fq)_{m-j}}{(\fq^{y+y'};\fq)_{m}}\\
&\qquad=\qbin{m}{j}\,\fq^{y(m-j)}\,\frac{(\fq^{y};\fq)_{j}\,(\fq^{y'};\fq)_{m-j}}{(\fq^{y+y'};\fq)_{m}},
\end{align*}
which is the second form of \eqref{eq:polya-dual} with $(n,x,y,k)$ replaced by $(m,y,y',j)$; its first form is \eqref{eq:BE-share}. Comparing with \eqref{eq:polya-q}, one reads
\begin{align*}
\pi^{*}_{m;y,y'}(m-i)&=\qbin{m}{i}\,\fq^{yi}\,\frac{(\fq^{y'};\fq)_{i}\,(\fq^{y};\fq)_{m-i}}{(\fq^{y+y'};\fq)_{m}}=\pi_{m;y',y}(i),
\end{align*}
so that, given the sum $m$, $J_{x+y,y'}$ has law $\pi_{m;y',y}$; the second relation of \eqref{eq:polya-q} with $(n,x,y)$ replaced by $(m,y',y)$ gives \eqref{eq:BE-share-mean}. \hfill\(\Box\)

\begin{theorem}[Condensation]\label{thm:BE-cond}
Suppose $\Hphi$. As $x\to0^{+}$, for fixed $y>0$ and $n\in\mathbb{N}$,
\begin{align}
\beta\delta\,x\,J_{x,y}&\overset{\mathcal{L}}{\longrightarrow}\mathcal{X},\qquad \PP(\mathcal{X}>t)=e^{-t}\quad(t\geq0),\label{eq:cond-exp}\\
\big(\phi_{1}T_{x,y}\big)^{x}&\overset{\mathcal{L}}{\longrightarrow}\mathcal{V},\qquad \PP(\mathcal{V}\leq v)=v\quad(0\leq v\leq1),\label{eq:cond-unif}\\
\frac{\eta_{0}}{J_{x,n}}&\overset{\PP}{\longrightarrow}1,\qquad
\EE[\eta_{i}]\longrightarrow\frac{\phi_{2}^{i}}{\phi_{1}^{i}-\phi_{2}^{i}}\quad(1\leq i\leq n-1),\label{eq:cond-ground}\\
\pn{x}\,\BR(x,y)&\longrightarrow\phi_{1}^{\frac{(y-1)(y-2)}{2}} .\label{eq:cond-beta}
\end{align}
\end{theorem}
{\it Proof.}
For $t\geq0$, $e^{-t\beta\delta xJ}=\fq^{txJ}$, and \eqref{eq:shift-moment} with $u=tx$ gives
\begin{align*}
\EE\big[e^{-t\beta\delta xJ_{x,y}}\big]&=\frac{(\fq^{x};\fq)_{\infty}\,(\fq^{(1+t)x+y};\fq)_{\infty}}{(\fq^{x+y};\fq)_{\infty}\,(\fq^{(1+t)x};\fq)_{\infty}}\\
&=\frac{1-\fq^{x}}{1-\fq^{(1+t)x}}\cdot\frac{(\fq^{1+x};\fq)_{\infty}\,(\fq^{(1+t)x+y};\fq)_{\infty}}{(\fq^{x+y};\fq)_{\infty}\,(\fq^{1+(1+t)x};\fq)_{\infty}}\\
&\underset{x\to0^{+}}{\longrightarrow}\frac{1}{1+t}\cdot\frac{(\fq;\fq)_{\infty}\,(\fq^{y};\fq)_{\infty}}{(\fq^{y};\fq)_{\infty}\,(\fq;\fq)_{\infty}}\\
&=\frac{1}{1+t}=\int_{0}^{\infty}e^{-ts}e^{-s}\,ds,
\end{align*}
the Laplace transform of the exponential law; the continuity theorem gives \eqref{eq:cond-exp}. Since $(\phi_{1}T_{x,y})^{x}=\fq^{xJ_{x,y}}=e^{-\beta\delta xJ_{x,y}}$, the limit is $\mathcal{V}=e^{-\mathcal{X}}$, and
\begin{align*}
\PP(\mathcal{V}\leq v)&=\PP(\mathcal{X}\geq-\log v)=e^{\log v}=v,\qquad 0<v\leq1 .
\end{align*}
For $1\leq i\leq n-1$, \eqref{eq:BE-occ} gives $\EE[\eta_{i}]=\phi_{2}^{x+i}/(\phi_{1}^{x+i}-\phi_{2}^{x+i})\to\phi_{2}^{i}/(\phi_{1}^{i}-\phi_{2}^{i})<\infty$. For $\epsilon>0$ and $M>0$,
\begin{align*}
\PP\Big(1-\frac{\eta_{0}}{J_{x,n}}>\epsilon,\ J_{x,n}\geq1\Big)&=\PP\Big(\sum_{i=1}^{n-1}\eta_{i}>\epsilon J_{x,n},\ J_{x,n}\geq1\Big)\\
&\leq\PP\big(J_{x,n}\leq M\big)+\PP\Big(\sum_{i=1}^{n-1}\eta_{i}>\epsilon M\Big)\\
&\leq\PP\big(J_{x,n}\leq M\big)+\frac{1}{\epsilon M}\sum_{i=1}^{n-1}\EE[\eta_{i}] .
\end{align*}
By \eqref{eq:cond-exp}, $\PP(J_{x,n}\leq M)=\PP(\beta\delta xJ_{x,n}\leq\beta\delta xM)\to0$ as $x\to0^{+}$, and the second term is arbitrarily small for $M$ large, which gives \eqref{eq:cond-ground}. Finally, \eqref{eq:beta-XB} and $\pn{x}=\phi_{1}^{x-1}(1-\fq^{x})/(1-\fq)$ give
\begin{align*}
\pn{x}\,\BR(x,y)&=\frac{\phi_{1}^{x-1}(1-\fq^{x})}{1-\fq}\;\phi_{1}^{1-x+\frac{(y-1)(y-2)}{2}}\,\Gq(y)(1-\fq)^{y}\,\frac{(\fq^{x+y};\fq)_{\infty}}{(1-\fq^{x})(\fq^{x+1};\fq)_{\infty}}\\
&=\phi_{1}^{\frac{(y-1)(y-2)}{2}}\,\Gq(y)\,(1-\fq)^{y-1}\,\frac{(\fq^{x+y};\fq)_{\infty}}{(\fq^{x+1};\fq)_{\infty}}\\
&\underset{x\to0^{+}}{\longrightarrow}\phi_{1}^{\frac{(y-1)(y-2)}{2}}\,\Gq(y)\,(1-\fq)^{y-1}\,\frac{(\fq^{y};\fq)_{\infty}}{(\fq;\fq)_{\infty}}\\
&=\phi_{1}^{\frac{(y-1)(y-2)}{2}} .
\end{align*}
\hfill\(\Box\)

As the chemical potential approaches the ground level ($x\to0^{+}$), the bosons therefore accumulate in the level $\mathcal{E}_{0}$ while the excited levels saturate; the pole of $\BR(x,y)$ at $x=0$ is the analytic signature of this condensation, and its principal part depends on $y$ only through the valuation factor. The fluctuation of the occupation is of order $1/(\beta\delta x)$, like its mean: it remains macroscopic in the grand canonical ensemble.

\subsection{Deformed Fermi-Dirac statistics and the beta law of the second kind}\label{subsec:FD-beta2}

\emph{We study the deformed Fermi gas, first at fixed fugacity, then with a random fugacity distributed according to the deformed beta law of the second kind. In the second case, the full configuration of the levels has the same law as the sequence of draws from the deformed P\'olya urn of Theorem~\ref{thm:polya}(iv), and the total number of fermions on infinitely many levels has the law of a bosonic index.}

Let $N=\sum_{i=0}^{n-1}\xi_{i}$, $\mathcal{U}:=\sum_{i=0}^{n-1}i\,\xi_{i}$, $\rho_{i}:=\EE[\xi_{i}]$, and let $S_{\mathrm{F}}$ be the entropy of the law of $(\xi_{0},\xi_{1},\ldots,\xi_{n-1})$.

\begin{theorem}[Thermodynamics of the deformed Fermi gas]\label{thm:FD-thermo}
Suppose $\Hphi$, $\zeta>0$, $n\in\mathbb{N}$, $s\geq0$ and $u>0$. Then
\begin{align}
\EE\big[s^{N}u^{\,\mathcal{U}}\big]&=\prod_{i=0}^{n-1}\frac{\phi_{1}^{i}+su^{i}\zeta\phi_{2}^{i}}{\phi_{1}^{i}+\zeta\phi_{2}^{i}},\label{eq:FD-joint}\\
\EE[N]&=\sum_{i=0}^{n-1}\frac{\zeta\phi_{2}^{i}}{\phi_{1}^{i}+\zeta\phi_{2}^{i}}=\zeta\,\frac{\partial}{\partial\zeta}\log(1\oplus\zeta)^{n}_{\mathcal{R}(p,q)},\label{eq:FD-number}\\
\mathrm{Var}[N]&=\Big(\zeta\,\frac{\partial}{\partial\zeta}\Big)^{2}\log(1\oplus\zeta)^{n}_{\mathcal{R}(p,q)},\qquad
\EE[\mathcal{U}]=\sum_{i=0}^{n-1}\frac{i\,\zeta\phi_{2}^{i}}{\phi_{1}^{i}+\zeta\phi_{2}^{i}},\label{eq:FD-energy}\\
S_{\mathrm{F}}&=\log\XF{n}{\zeta}-\log\zeta\;\EE[N]+\beta\delta\,\EE[\mathcal{U}]\label{eq:FD-entropy1}\\
&=-\sum_{i=0}^{n-1}\Big(\rho_{i}\log\rho_{i}+(1-\rho_{i})\log(1-\rho_{i})\Big) .\label{eq:FD-entropy2}
\end{align}
\end{theorem}
{\it Proof.}
By independence of the $\xi_{i}$,
\begin{align*}
\EE\big[s^{N}u^{\,\mathcal{U}}\big]&=\prod_{i=0}^{n-1}\EE\big[(su^{i})^{\xi_{i}}\big]\\
&=\prod_{i=0}^{n-1}\Big(\frac{\phi_{1}^{i}}{\phi_{1}^{i}+\zeta\phi_{2}^{i}}+su^{i}\,\frac{\zeta\phi_{2}^{i}}{\phi_{1}^{i}+\zeta\phi_{2}^{i}}\Big)\\
&=\prod_{i=0}^{n-1}\frac{\phi_{1}^{i}+su^{i}\zeta\phi_{2}^{i}}{\phi_{1}^{i}+\zeta\phi_{2}^{i}} .
\end{align*}
With $(1\oplus\zeta)^{n}_{\mathcal{R}(p,q)}=\prod_{i=0}^{n-1}(\phi_{1}^{i}+\zeta\phi_{2}^{i})$,
\begin{align*}
\zeta\,\frac{\partial}{\partial\zeta}\log(1\oplus\zeta)^{n}_{\mathcal{R}(p,q)}&=\sum_{i=0}^{n-1}\zeta\,\frac{\partial}{\partial\zeta}\log(\phi_{1}^{i}+\zeta\phi_{2}^{i})\\
&=\sum_{i=0}^{n-1}\frac{\zeta\phi_{2}^{i}}{\phi_{1}^{i}+\zeta\phi_{2}^{i}}\\
&=\EE[N],\\
\Big(\zeta\,\frac{\partial}{\partial\zeta}\Big)^{2}\log(1\oplus\zeta)^{n}_{\mathcal{R}(p,q)}&=\sum_{i=0}^{n-1}\zeta\,\frac{\phi_{2}^{i}(\phi_{1}^{i}+\zeta\phi_{2}^{i})-\zeta\phi_{2}^{2i}}{(\phi_{1}^{i}+\zeta\phi_{2}^{i})^{2}}\\
&=\sum_{i=0}^{n-1}\frac{\zeta(\phi_{1}\phi_{2})^{i}}{(\phi_{1}^{i}+\zeta\phi_{2}^{i})^{2}}\\
&=\sum_{i=0}^{n-1}\mathrm{Var}[\xi_{i}]=\mathrm{Var}[N],
\end{align*}
by \eqref{eq:FD-occ}. Since $\PP(\xi=e)=\zeta^{\sum_{i}e_{i}}\fq^{\sum_{i}ie_{i}}/\XF{n}{\zeta}$ and $\log\fq=-\beta\delta$,
\begin{align*}
S_{\mathrm{F}}&=\EE\big[\log\XF{n}{\zeta}-N\log\zeta+\beta\delta\,\mathcal{U}\big]\\
&=\log\XF{n}{\zeta}-\log\zeta\;\EE[N]+\beta\delta\,\EE[\mathcal{U}].
\end{align*}
With $\zeta\fq^{i}=\rho_{i}/(1-\rho_{i})$ and $1+\zeta\fq^{i}=1/(1-\rho_{i})$,
\begin{align*}
S_{\mathrm{F}}&=\sum_{i=0}^{n-1}\Big(\log(1+\zeta\fq^{i})-\rho_{i}\log(\zeta\fq^{i})\Big)\\
&=\sum_{i=0}^{n-1}\Big(-\log(1-\rho_{i})-\rho_{i}\log\rho_{i}+\rho_{i}\log(1-\rho_{i})\Big)\\
&=-\sum_{i=0}^{n-1}\Big(\rho_{i}\log\rho_{i}+(1-\rho_{i})\log(1-\rho_{i})\Big).
\end{align*}
\hfill\(\Box\)

\begin{theorem}[Particle-hole symmetry]\label{thm:FD-hole}
Suppose $\Hphi$, $\zeta>0$ and $n\in\mathbb{N}$. Then
\begin{align}
\big(1-\xi_{n-1-i}\big)_{0\leq i\leq n-1}\ \text{at fugacity}\ \zeta&\overset{\mathcal{L}}{=}\big(\xi_{i}\big)_{0\leq i\leq n-1}\ \text{at fugacity}\ \zeta^{*}:=\frac{\phi_{1}^{n-1}}{\phi_{2}^{n-1}\,\zeta},\label{eq:hole-law}\\
b^{(2)}_{n,\zeta}(n-k)&=b^{(2)}_{n,\zeta^{*}}(k),\qquad 0\leq k\leq n,\label{eq:hole-bin}\\
\XF{n}{\zeta}&=\zeta^{n}\,\fq^{\binom{n}{2}}\,\XF{n}{\zeta^{*}},\label{eq:hole-X}\\
\EE_{\zeta}[N]+\EE_{\zeta^{*}}[N]&=n,\qquad \EE_{\zeta}[N]=\frac{n}{2}\quad\text{if}\ \zeta=\Big(\frac{\phi_{1}}{\phi_{2}}\Big)^{\frac{n-1}{2}} .\label{eq:half-filling}
\end{align}
\end{theorem}
{\it Proof.}
The variables $1-\xi_{n-1-i}$ are independent, and
\begin{align*}
\PP\big(1-\xi_{n-1-i}=1\big)&=\frac{1}{1+\zeta\fq^{n-1-i}}\\
&=\frac{\zeta^{-1}\fq^{-(n-1)+i}}{\zeta^{-1}\fq^{-(n-1)+i}+1}\\
&=\frac{\zeta^{*}\fq^{i}}{1+\zeta^{*}\fq^{i}}\\
&=\frac{\zeta^{*}\phi_{2}^{i}}{\phi_{1}^{i}+\zeta^{*}\phi_{2}^{i}},
\end{align*}
since $\zeta^{*}=\zeta^{-1}\fq^{-(n-1)}$, which is \eqref{eq:hole-law}. Summing the components, $n-N$ at fugacity $\zeta$ has the law of $N$ at fugacity $\zeta^{*}$, whence \eqref{eq:hole-bin} and the first relation of \eqref{eq:half-filling}; the second corresponds to the fixed point $\zeta=\zeta^{*}$, that is $\zeta^{2}=\fq^{-(n-1)}$. Finally,
\begin{align*}
\XF{n}{\zeta}&=\prod_{i=0}^{n-1}\zeta\fq^{i}\Big(1+\frac{1}{\zeta\fq^{i}}\Big)\\
&=\zeta^{n}\fq^{\sum_{i=0}^{n-1}i}\,\prod_{i=0}^{n-1}\big(1+\zeta^{*}\fq^{n-1-i}\big)\\
&=\zeta^{n}\,\fq^{\binom{n}{2}}\,\XF{n}{\zeta^{*}} .
\end{align*}
\hfill\(\Box\)

We turn to a random fugacity. In the rest of this subsection, $T'$ has law $\mu^{(2)}_{x,y}$, with index $L$, $\zeta=\zeta(T')=\phi_{1}\fq^{x+y}T'=\fq^{x+y+L}$ as in Theorem~\ref{thm:polya}(iii), and, given $T'$, $\xi=(\xi_{i})_{0\leq i\leq n-1}$ is the Fermi-Dirac configuration at fugacity $\zeta(T')$. We put $k_{i}:=\sum_{l=0}^{i-1}\xi_{l}$, and $\mathrm{inv}$ is defined before \eqref{eq:inversions}.

\begin{theorem}[Fermi gas with random fugacity and deformed P\'olya urn]\label{thm:FD-urn}
Suppose $\Hphi$, $x,y>0$, $n\in\mathbb{N}$, $0\leq i,i'\leq n-1$ and $e\in\{0,1\}^{n}$, $k=\sum_{i}e_{i}$. Then
\begin{align}
\PP(\xi=e)&=\fq^{\mathrm{inv}(e)}\,\frac{\pi_{n;x,y}(k)}{\qbins{n}{k}}
=\phi_{1}^{(x+k)(n-k)-\mathrm{inv}(e)}\,\phi_{2}^{yk+\mathrm{inv}(e)}\,\frac{\Pch{\pn{x}}{k}\,\Pch{\pn{y}}{n-k}}{\Pch{\pn{x+y}}{n}},\label{eq:FD-config}\\
\PP\big(\xi_{i}=1\,\big|\,\xi_{0},\xi_{1},\ldots,\xi_{i-1}\big)&=\phi_{2}^{\,y+i-k_{i}}\,\frac{\pn{x+k_{i}}}{\pn{x+y+i}},\label{eq:FD-fill}\\
\EE\big[\fq^{k_{i}}\,\xi_{i}\big]&=\frac{\phi_{2}^{y+i}}{\phi_{1}^{i}}\,\frac{\pn{x}}{\pn{x+y}},\label{eq:FD-weighted}\\
\PP(N=0)&=\phi_{1}^{nx}\,\frac{\Pch{\pn{y}}{n}}{\Pch{\pn{x+y}}{n}},\qquad
\PP(N=n)=\phi_{2}^{ny}\,\frac{\Pch{\pn{x}}{n}}{\Pch{\pn{x+y}}{n}},\label{eq:FD-extreme}\\
\mathrm{Cov}(\xi_{i},\xi_{i'})&>0,\qquad i\neq i' .\label{eq:FD-cov}
\end{align}
In particular, $\xi$ has the law of the sequence of the first $n$ draws from the urn of Theorem~\ref{thm:polya}(iv), an occupied level corresponding to a white ball.
\end{theorem}
{\it Proof.}
Let $i_{1}<i_{2}<\cdots<i_{k}$ be the occupied levels of $e$. The level $i_{r}$ is preceded by $i_{r}$ levels, of which $r-1$ are occupied, hence by $i_{r}-(r-1)$ empty levels, and
\begin{align*}
\mathrm{inv}(e)&=\sum_{r=1}^{k}\big(i_{r}-(r-1)\big)\\
&=\sum_{r=1}^{k}i_{r}-\sum_{r=1}^{k}(r-1)\\
&=\sum_{i=0}^{n-1}ie_{i}-\binom{k}{2} .
\end{align*}
Given $\zeta$, \eqref{eq:bin2} gives
\begin{align*}
\PP(\xi=e\,|\,\zeta)&=\frac{\zeta^{k}\,\fq^{\sum_{i}ie_{i}}}{(-\zeta;\fq)_{n}}\\
&=\fq^{\sum_{i}ie_{i}-\binom{k}{2}}\,\frac{\fq^{\binom{k}{2}}\zeta^{k}}{(-\zeta;\fq)_{n}}\\
&=\fq^{\mathrm{inv}(e)}\,\frac{b^{(2)}_{n,\zeta}(k)}{\qbins{n}{k}} .
\end{align*}
Taking the expectation with respect to $T'$ and using Theorem~\ref{thm:polya}(iii),
\begin{align*}
\PP(\xi=e)&=\frac{\fq^{\mathrm{inv}(e)}}{\qbins{n}{k}}\,\EE\big[b^{(2)}_{n,\zeta(T')}(k)\big]\\
&=\fq^{\mathrm{inv}(e)}\,\frac{\pi_{n;x,y}(k)}{\qbins{n}{k}},
\end{align*}
which is exactly \eqref{eq:urn-seq}; the second form of \eqref{eq:FD-config} is the first form of \eqref{eq:urn-seq}. The joint laws of $\xi$ and of the draws therefore coincide, and \eqref{eq:FD-fill} is the probability of drawing a white ball when the weights are $(w,b)=(x+k_{i},\,y+i-k_{i})$. This can also be checked directly: if $e'$ is the configuration $(\xi_{0},\ldots,\xi_{i-1})$ completed by $1$, then $\mathrm{inv}(e')=\mathrm{inv}(e)+(i-k_{i})$ and
\begin{align*}
\frac{\PP\big((\xi_{0},\ldots,\xi_{i})=e'\big)}{\PP\big((\xi_{0},\ldots,\xi_{i-1})=e\big)}
&=\phi_{1}^{(x+k_{i}+1)(i-k_{i})-(x+k_{i})(i-k_{i})-(i-k_{i})}\,\phi_{2}^{y+(i-k_{i})}\,\frac{\pn{x+k_{i}}}{\pn{x+y+i}}\\
&=\phi_{2}^{\,y+i-k_{i}}\,\frac{\pn{x+k_{i}}}{\pn{x+y+i}} .
\end{align*}
For \eqref{eq:FD-weighted}, $k_{i+1}=k_{i}+\xi_{i}$ and $\xi_{i}\in\{0,1\}$ give $[k_{i+1}]_{\fq}-[k_{i}]_{\fq}=\fq^{k_{i}}\xi_{i}$. Since $k_{i}$ has law $\pi_{i;x,y}$, the second relation of \eqref{eq:polya-q} gives
\begin{align*}
\EE\big[\fq^{k_{i}}\xi_{i}\big]&=\EE\big([k_{i+1}]_{\fq}\big)-\EE\big([k_{i}]_{\fq}\big)\\
&=\phi_{2}^{y}\,\frac{\pn{x}}{\pn{x+y}}\,\Big(\phi_{1}^{-i}\pn{i+1}-\phi_{1}^{1-i}\pn{i}\Big)\\
&=\phi_{2}^{y}\,\frac{\pn{x}}{\pn{x+y}}\,\Big([i+1]_{\fq}-[i]_{\fq}\Big)\\
&=\phi_{2}^{y}\,\fq^{i}\,\frac{\pn{x}}{\pn{x+y}} .
\end{align*}
The values \eqref{eq:FD-extreme} are \eqref{eq:polya} at $k=0$ and $k=n$. Finally, given $\zeta$, the $\xi_{i}$ are independent with means $\rho_{i}(\zeta)=\zeta\fq^{i}/(1+\zeta\fq^{i})$, strictly increasing in $\zeta$. If $\widetilde{\zeta}$ is an independent copy of $\zeta$,
\begin{align*}
\mathrm{Cov}(\xi_{i},\xi_{i'})&=\EE[\rho_{i}(\zeta)\rho_{i'}(\zeta)]-\EE[\rho_{i}(\zeta)]\,\EE[\rho_{i'}(\zeta)]\\
&=\frac{1}{2}\,\EE\Big[\big(\rho_{i}(\zeta)-\rho_{i}(\widetilde{\zeta})\big)\big(\rho_{i'}(\zeta)-\rho_{i'}(\widetilde{\zeta})\big)\Big]\\
&>0,
\end{align*}
because the product is nonnegative, and strictly positive on the event $\{\zeta\neq\widetilde{\zeta}\}$, which has nonzero probability. \hfill\(\Box\)

Fermi exclusion acts on each level, but the fluctuation of the fugacity correlates the levels positively; rule \eqref{eq:FD-fill} describes a sequential filling of the levels by increasing energy, in which only the occupation already achieved matters.

\begin{theorem}[Conditional law of the fugacity]\label{thm:FD-bayes}
Suppose $\Hphi$, $x,y>0$, $r\in\mathbb{N}$, $r<y$ (for \eqref{eq:FD-fug}) and $0\leq k\leq n$, $y+n-k>1$ (for \eqref{eq:FD-fug-post}), where $L_{x',y'}$ denotes the index of the law $\mu^{(2)}_{x',y'}$. Then
\begin{align}
\PP(L=l\,|\,\xi=e)&=\PP(L=l\,|\,N=k)=\PP\big(L_{x+k,y+n-k}=l\big),\qquad l\in\mathbb{Z},\label{eq:FD-posterior}\\
\EE\big[\zeta^{r}\big]&=\fq^{ry-\binom{r}{2}}\,\frac{(\fq^{x};\fq)_{r}}{(\fq^{y-r};\fq)_{r}}
=\phi_{1}^{-rx-\frac{r(r+1)}{2}}\,\phi_{2}^{\,ry-\binom{r}{2}}\,\frac{\Pch{\pn{x}}{r}}{\Pch{\pn{y-r}}{r}},\label{eq:FD-fug}\\
\EE\big[\zeta\,|\,N=k\big]&=\phi_{1}^{\,n-1-x-k}\,\phi_{2}^{\,y-k}\,\frac{\pn{x+k}}{\pn{y+n-k-1}} .\label{eq:FD-fug-post}
\end{align}
\end{theorem}
{\it Proof.}
The ratio $\PP(\xi=e|\zeta)/b^{(2)}_{n,\zeta}(k)$ does not depend on $\zeta$, whence the first equality. With $s=x+y$, Theorem~\ref{thm:L-law} and $(-\fq^{s};\fq)_{l}(-\fq^{s+l};\fq)_{n}=(-\fq^{s};\fq)_{n}(-\fq^{s+n};\fq)_{l}$ give
\begin{align*}
\PP(L=l,\,N=k)&=\frac{1}{\psi_{x,y}}\,\frac{(-1;\fq)_{l}\,\fq^{lx}}{(-\fq^{s};\fq)_{l}}\,\qbin{n}{k}\,\frac{\fq^{\binom{k}{2}+(s+l)k}}{(-\fq^{s+l};\fq)_{n}}\\
&=\frac{1}{\psi_{x,y}}\,\qbin{n}{k}\,\frac{\fq^{\binom{k}{2}+sk}}{(-\fq^{s};\fq)_{n}}\,\frac{(-1;\fq)_{l}}{(-\fq^{s+n};\fq)_{l}}\,\fq^{l(x+k)} .
\end{align*}
Only the last two factors depend on $l$; since $(x+k)+(y+n-k)=s+n$, normalization in $l$ gives \eqref{eq:FD-posterior}. For the moments, \eqref{eq:L-mellin} with $u=r$ and \eqref{eq:II-K} give
\begin{align*}
\EE\big[\zeta^{r}\big]&=\fq^{r(x+y)}\,\EE\big[\fq^{rL}\big]\\
&=\fq^{r(x+y)}\,\frac{\Kq(x+r)}{\Kq(x)}\,\frac{(\fq^{x},\fq^{y};\fq)_{\infty}}{(\fq^{x+r},\fq^{y-r};\fq)_{\infty}}\\
&=\fq^{r(x+y)}\,\fq^{-rx-\binom{r}{2}}\,\frac{(\fq^{x};\fq)_{r}}{(\fq^{y-r};\fq)_{r}}\\
&=\fq^{ry-\binom{r}{2}}\,\frac{(\fq^{x};\fq)_{r}}{(\fq^{y-r};\fq)_{r}}\\
&=\phi_{2}^{ry-\binom{r}{2}}\,\phi_{1}^{-ry+\binom{r}{2}}\,\phi_{1}^{r(y-r-x)}\,\frac{\Pch{\pn{x}}{r}}{\Pch{\pn{y-r}}{r}},
\end{align*}
by \eqref{eq:conv-poch}, and the exponent of $\phi_{1}$ is $\binom{r}{2}-r^{2}-rx=-rx-\frac{r(r+1)}{2}$. For \eqref{eq:FD-fug-post}, given $N=k$, $L$ has the law of $L_{x+k,y+n-k}$, and
\begin{align*}
\EE\big[\zeta\,|\,N=k\big]&=\fq^{x+y}\,\EE\big[\fq^{L_{x+k,y+n-k}}\big]\\
&=\fq^{x+y}\,\fq^{-(x+k)}\,\frac{1-\fq^{x+k}}{1-\fq^{y+n-k-1}}\\
&=\fq^{y-k}\,\phi_{1}^{(y+n-k-1)-(x+k)}\,\frac{\pn{x+k}}{\pn{y+n-k-1}}\\
&=\phi_{2}^{y-k}\,\phi_{1}^{n-1-x-k}\,\frac{\pn{x+k}}{\pn{y+n-k-1}} .
\end{align*}
\hfill\(\Box\)

\begin{theorem}[Infinitely many levels: the number of fermions is a bosonic index]\label{thm:FD-heine}
Suppose $\Hphi$, $x,y>0$ and $k\in\mathbb{N}\cup\{0\}$. Then
\begin{align}
\sum_{l\in\mathbb{Z}}\PP(L=l)\,\frac{\fq^{\binom{k}{2}}\,\fq^{(x+y+l)k}}{(\fq;\fq)_{k}\,(-\fq^{x+y+l};\fq)_{\infty}}&=\PP\big(J_{y,x}=k\big),\label{eq:FD-heine}\\
\lim_{n\to\infty}\PP\Big(\sum_{i=0}^{n-1}\xi_{i}=k\Big)&=\PP\big(J_{y,x}=k\big) .\label{eq:FD-infty}
\end{align}
For $x=m\in\mathbb{N}$, this is the law of the total number of bosons on $m$ levels at chemical potential $\mathcal{E}_{0}-y\delta$.
\end{theorem}
{\it Proof.}
Put $s=x+y$. Since $(-\fq^{s};\fq)_{l}\,(-\fq^{s+l};\fq)_{\infty}=(-\fq^{s};\fq)_{\infty}$ for all $l\in\mathbb{Z}$, the left-hand side of \eqref{eq:FD-heine} is
\begin{align*}
&\frac{1}{\psi_{x,y}}\sum_{l\in\mathbb{Z}}\frac{(-1;\fq)_{l}\,\fq^{lx}}{(-\fq^{s};\fq)_{l}}\,\frac{\fq^{\binom{k}{2}+sk+lk}}{(\fq;\fq)_{k}(-\fq^{s+l};\fq)_{\infty}}
=\frac{\fq^{\binom{k}{2}+sk}}{(\fq;\fq)_{k}\,(-\fq^{s};\fq)_{\infty}\,\psi_{x,y}}\sum_{l\in\mathbb{Z}}(-1;\fq)_{l}\,\fq^{l(x+k)} .
\end{align*}
The last sum is \eqref{eq:psi11} with $a=-1$, $b=0$, $w'=\fq^{x+k}$. With \eqref{eq:psi-xy},
\begin{align*}
\frac{1}{(-\fq^{s};\fq)_{\infty}\,\psi_{x,y}}\sum_{l\in\mathbb{Z}}(-1;\fq)_{l}\,\fq^{l(x+k)}
&=\frac{(-\fq,\fq^{x},\fq^{y};\fq)_{\infty}}{(\fq,\fq^{s},-\fq^{x},-\fq^{1-x};\fq)_{\infty}}\cdot\frac{(\fq,-\fq^{x+k},-\fq^{1-x-k};\fq)_{\infty}}{(-\fq,\fq^{x+k};\fq)_{\infty}}\\
&=\frac{(\fq^{y};\fq)_{\infty}}{(\fq^{s};\fq)_{\infty}}\cdot\frac{(\fq^{x};\fq)_{\infty}}{(\fq^{x+k};\fq)_{\infty}}\cdot\frac{(-\fq^{x+k},-\fq^{1-x-k};\fq)_{\infty}}{(-\fq^{x},-\fq^{1-x};\fq)_{\infty}}\\
&=\frac{(\fq^{y};\fq)_{\infty}}{(\fq^{s};\fq)_{\infty}}\,(\fq^{x};\fq)_{k}\,\frac{\Kq(x+k)}{\Kq(x)}\\
&=\frac{(\fq^{y};\fq)_{\infty}}{(\fq^{s};\fq)_{\infty}}\,(\fq^{x};\fq)_{k}\,\fq^{-kx-\binom{k}{2}} .
\end{align*}
Substituting,
\begin{align*}
\frac{\fq^{\binom{k}{2}+sk}}{(\fq;\fq)_{k}}\cdot\frac{(\fq^{y};\fq)_{\infty}}{(\fq^{s};\fq)_{\infty}}\,(\fq^{x};\fq)_{k}\,\fq^{-kx-\binom{k}{2}}
&=\frac{(\fq^{y};\fq)_{\infty}}{(\fq^{x+y};\fq)_{\infty}}\,\frac{(\fq^{x};\fq)_{k}}{(\fq;\fq)_{k}}\,\fq^{ky}\\
&=\PP\big(J_{y,x}=k\big).
\end{align*}
On the other hand, $\sum_{i<n}\xi_{i}$ has law $\pi_{n;x,y}$ by \eqref{eq:FD-config}, and its limit is that of Theorem~\ref{thm:polya}(v); the two computations agree. \hfill\(\Box\)

The factor $\fq^{\binom{k}{2}}\zeta^{k}/((\fq;\fq)_{k}(-\zeta;\fq)_{\infty})$ is the Heine law, that is, the law of the number of fermions on infinitely many levels at fugacity $\zeta$: \eqref{eq:FD-heine} states that a mixture of Heine laws, according to the deformed beta law of the second kind with parameters $(x,y)$, is the index of the deformed beta law of the first kind with parameters $(y,x)$. Fluctuations of the fugacity thus turn an exclusion statistics into a bunching statistics.

\subsection{Bose-Fermi duality and deformed bosonic superstatistics}\label{subsec:BF-duality}

\emph{We now compare the two statistics: inversion relation between the partition functions, canonical recurrences, Bose gas with a random fugacity distributed according to the deformed beta law of the first kind, and common behaviour of the two gases as the number of levels tends to infinity.}

\begin{theorem}[Bose-Fermi inversion]\label{thm:BF-inversion}
Suppose $\Hphi$, $x>0$, $n\in\mathbb{N}$ and $j\in\mathbb{N}\cup\{0\}$. Then
\begin{align}
\XB{n}{x}\cdot\prod_{i=0}^{n-1}\big(1-\fq^{x}\fq^{i}\big)&=1,\qquad
(1\ominus\fq^{x})^{n}_{\mathcal{R}(p,q)}\,\XB{n}{x}=\phi_{1}^{\binom{n}{2}},\label{eq:BF-inv}\\
\sum_{k=0}^{\min(n,j)}(-1)^{k}\,\ZF{n}{k}\,\ZB{n}{j-k}&=\delta_{j,0},\label{eq:BF-conv}\\
\sum_{k=0}^{\min(n,j)}(-1)^{k}\,(\phi_{1}\phi_{2})^{\binom{k}{2}}\,\Rbin{n}{k}\,\Rbin{n+j-k-1}{j-k}&=\delta_{j,0} .\label{eq:BF-conv-R}
\end{align}
\end{theorem}
{\it Proof.}
The two equalities in \eqref{eq:BF-inv} are \eqref{eq:XB}. Replacing $\fq^{x}$ by $w\in[0,1)$ and $\zeta$ by $-w$ in the expansions of Theorem~\ref{thm:partition}, the second of which is a polynomial identity,
\begin{align*}
1&=\prod_{i=0}^{n-1}(1-w\fq^{i})\cdot\prod_{i=0}^{n-1}\frac{1}{1-w\fq^{i}}\\
&=\Big(\sum_{k=0}^{n}(-w)^{k}\,\ZF{n}{k}\Big)\Big(\sum_{l\geq0}w^{l}\,\ZB{n}{l}\Big)\\
&=\sum_{j\geq0}w^{j}\sum_{k=0}^{\min(n,j)}(-1)^{k}\,\ZF{n}{k}\,\ZB{n}{j-k},
\end{align*}
and identifying the coefficients of $w^{j}$ gives \eqref{eq:BF-conv}. By \eqref{eq:ZB} and \eqref{eq:ZF}, the exponent of $\phi_{1}$ in $\ZF{n}{k}\,\ZB{n}{j-k}$ is
\begin{align*}
-k(n-k)-\binom{k}{2}-(j-k)(n-1)&=-kn+k^{2}-\frac{k(k-1)}{2}-j(n-1)+kn-k\\
&=k(k-1)-\frac{k(k-1)}{2}-j(n-1)\\
&=\binom{k}{2}-j(n-1),
\end{align*}
so that
\begin{align*}
\ZF{n}{k}\,\ZB{n}{j-k}&=\phi_{1}^{-j(n-1)}\,(\phi_{1}\phi_{2})^{\binom{k}{2}}\,\Rbin{n}{k}\,\Rbin{n+j-k-1}{j-k} .
\end{align*}
The factor $\phi_{1}^{-j(n-1)}$ does not depend on $k$, and \eqref{eq:BF-conv-R} follows. \hfill\(\Box\)

For $j=1$, \eqref{eq:BF-conv-R} reads $\pn{n}-\pn{n}=0$, and, for $j=2$, $\Rbins{n+1}{2}-\pn{n}^{2}+\phi_{1}\phi_{2}\Rbins{n}{2}=0$, that is $\pn{n+1}+\phi_{1}\phi_{2}\,\pn{n-1}=\pn{2}\,\pn{n}$, the three-term recurrence of the deformed numbers.

\begin{theorem}[Canonical recurrences]\label{thm:BF-rec}
Suppose $\Hphi$, $n,j\in\mathbb{N}$ and $1\leq k\leq n$. Then
\begin{align}
\ZB{n+1}{j}&=\ZB{n}{j}+\fq^{n}\,\ZB{n+1}{j-1},&
\ZF{n+1}{k}&=\ZF{n}{k}+\fq^{n}\,\ZF{n}{k-1},\label{eq:rec-level}\\
j\,\ZB{n}{j}&=\sum_{m=1}^{j}[n]_{\fq^{m}}\,\ZB{n}{j-m},&
k\,\ZF{n}{k}&=\sum_{m=1}^{k}(-1)^{m-1}[n]_{\fq^{m}}\,\ZF{n}{k-m},\label{eq:rec-power}
\end{align}
and, in $\mathcal{R}(p,q)-$deformed form,
\begin{align}
j\,\Rbin{n+j-1}{j}&=\sum_{m=1}^{j}\frac{\pn{mn}}{\pn{m}}\,\Rbin{n+j-m-1}{j-m},\label{eq:rec-power-RB}\\
k\,\Rbin{n}{k}&=\sum_{m=1}^{k}(-1)^{m-1}(\phi_{1}\phi_{2})^{\binom{m+1}{2}-mk}\,\frac{\pn{mn}}{\pn{m}}\,\Rbin{n}{k-m} .\label{eq:rec-power-RF}
\end{align}
\end{theorem}
{\it Proof.}
For \eqref{eq:rec-level}, separate the level of index $n$. The bosonic configurations of $j$ particles on $n+1$ levels with $f_{n}=0$ give $\ZB{n}{j}$, and those with $f_{n}\geq1$ give $\fq^{n}\ZB{n+1}{j-1}$, on removing one particle from level $n$. For fermions, $e_{n}=0$ gives $\ZF{n}{k}$ and $e_{n}=1$ gives $\fq^{n}\ZF{n}{k-1}$. For \eqref{eq:rec-power}, put $B(w)=\sum_{j\geq0}w^{j}\ZB{n}{j}=\prod_{i=0}^{n-1}(1-w\fq^{i})^{-1}$, $|w|<1$. Then
\begin{align*}
w\,\frac{B'(w)}{B(w)}&=\sum_{i=0}^{n-1}\frac{w\fq^{i}}{1-w\fq^{i}}\\
&=\sum_{i=0}^{n-1}\,\sum_{m\geq1}w^{m}\fq^{im}\\
&=\sum_{m\geq1}w^{m}\,\frac{1-\fq^{mn}}{1-\fq^{m}}\\
&=\sum_{m\geq1}[n]_{\fq^{m}}\,w^{m},\\
\sum_{j\geq1}j\,w^{j}\,\ZB{n}{j}&=w\,B'(w)=\Big(\sum_{m\geq1}[n]_{\fq^{m}}w^{m}\Big)\Big(\sum_{l\geq0}w^{l}\,\ZB{n}{l}\Big)\\
&=\sum_{j\geq1}w^{j}\sum_{m=1}^{j}[n]_{\fq^{m}}\,\ZB{n}{j-m} .
\end{align*}
Similarly, with $F(w)=\prod_{i=0}^{n-1}(1+w\fq^{i})$ and $|w|<1$,
\begin{align*}
w\,\frac{F'(w)}{F(w)}&=\sum_{i=0}^{n-1}\frac{w\fq^{i}}{1+w\fq^{i}}=\sum_{m\geq1}(-1)^{m-1}[n]_{\fq^{m}}\,w^{m},
\end{align*}
whence the second recurrence. For the deformed forms, $[n]_{\fq^{m}}=\phi_{1}^{-m(n-1)}\pn{mn}/\pn{m}$ (proof of Theorem~\ref{thm:J-pgf}). For bosons, \eqref{eq:ZB} gives on the right-hand side the exponent
\begin{align*}
-m(n-1)-(j-m)(n-1)&=-j(n-1),
\end{align*}
which is that of the left-hand side, whence \eqref{eq:rec-power-RB}. For fermions, \eqref{eq:ZF} reads $\ZF{n}{k}=\phi_{1}^{-kn+\binom{k+1}{2}}\phi_{2}^{\binom{k}{2}}\Rbins{n}{k}$, since $k^{2}-\binom{k}{2}=\binom{k+1}{2}$. The differences between the exponents of the term of index $m$ and those of the left-hand side are
\begin{align*}
\phi_{1}:\quad&-m(n-1)-(k-m)n+\binom{k-m+1}{2}+kn-\binom{k+1}{2}\\
&\qquad=m+\frac{(k-m+1)(k-m)-(k+1)k}{2}\\
&\qquad=m+\frac{m^{2}-m-2mk}{2}\\
&\qquad=\binom{m+1}{2}-mk,\\
\phi_{2}:\quad&\binom{k-m}{2}-\binom{k}{2}=\frac{m^{2}+m-2mk}{2}=\binom{m+1}{2}-mk,
\end{align*}
which gives \eqref{eq:rec-power-RF}. \hfill\(\Box\)

The number $[n]_{\fq^{m}}=\sum_{i=0}^{n-1}e^{-m\beta\delta i}$ is the one-particle partition function at inverse temperature $m\beta$: \eqref{eq:rec-power} is the usual canonical recurrence of ideal quantum gases, of which \eqref{eq:rec-power-RB} and \eqref{eq:rec-power-RF} are the intrinsic forms. The coefficients $\big(\phi_{2}^{x}\phi_{1}^{1-x-n}\big)^{m}\pn{mn}/(m\,\pn{m})$ of the L\'evy measure \eqref{eq:J-levy} are their grand canonical version.

Now consider a Bose gas whose fugacity is random. Let $T$ have law $\mu^{(1)}_{x,y}$, with index $J=J_{x,y}$, and $w(T)=\phi_{2}\fq^{y-1}T=\fq^{y+J}$ as in Theorem~\ref{thm:polya}(ii). Given $T$, the occupation numbers $\eta_{0},\eta_{1},\ldots,\eta_{n-1}$ are independent, with $\PP(\eta_{i}=f|T)=(1-w(T)\fq^{i})(w(T)\fq^{i})^{f}$, and we put $M:=\sum_{i=0}^{n-1}\eta_{i}$.

\begin{theorem}[Deformed bosonic superstatistics]\label{thm:BE-super}
Suppose $\Hphi$, $x,y>0$, $n\in\mathbb{N}$ and $m,j\in\mathbb{N}\cup\{0\}$. Then
\begin{align}
\PP(M=m)&=\qbin{n+m-1}{m}\,\fq^{ym}\,\frac{(\fq^{x};\fq)_{m}\,(\fq^{y};\fq)_{n}}{(\fq^{x+y};\fq)_{n+m}}\label{eq:BNB-q}\\
&=\Rbin{n+m-1}{m}\,\phi_{1}^{nx+m}\,\phi_{2}^{ym}\,\frac{\Pch{\pn{x}}{m}\,\Pch{\pn{y}}{n}}{\Pch{\pn{x+y}}{n+m}},\label{eq:BNB-R}\\
\PP(\eta=f)&=\frac{\fq^{\sum_{i}if_{i}}}{\ZB{n}{m}}\,\PP(M=m),\qquad m=\sum_{i=0}^{n-1}f_{i},\label{eq:BNB-config}\\
\PP(J=j\,|\,M=m)&=\PP\big(J_{x+m,y+n}=j\big),\label{eq:BNB-bayes}\\
\PP(M=m+1)&=\phi_{1}\phi_{2}^{y}\,\frac{\pn{n+m}\,\pn{x+m}}{\pn{m+1}\,\pn{x+y+n+m}}\,\PP(M=m),\label{eq:BNB-rec}\\
\mathrm{Cov}(\eta_{i},\eta_{i'})&>0,\qquad i\neq i' .\label{eq:BNB-cov}
\end{align}
$M$ has the law of the number of white balls drawn before the $n-$th black ball in the urn of Theorem~\ref{thm:polya}(iv).
\end{theorem}
{\it Proof.}
Given $J=j$, $w(T)=\fq^{y+j}$ and $M$ has law \eqref{eq:J-law-q} with $(x,y)$ replaced by $(y+j,n)$, so $\PP(M=m|J=j)=(\fq^{y+j};\fq)_{n}\,\ZB{n}{m}\,\fq^{(y+j)m}$. With $(\fq^{y};\fq)_{j}(\fq^{y+j};\fq)_{n}=(\fq^{y};\fq)_{n}(\fq^{y+n};\fq)_{j}$,
\begin{align*}
\PP(J=j,\,M=m)&=\frac{(\fq^{x};\fq)_{\infty}}{(\fq^{x+y};\fq)_{\infty}}\,\frac{(\fq^{y};\fq)_{j}}{(\fq;\fq)_{j}}\,\fq^{jx}\,(\fq^{y+j};\fq)_{n}\,\ZB{n}{m}\,\fq^{(y+j)m}\\
&=\ZB{n}{m}\,\fq^{ym}\,(\fq^{y};\fq)_{n}\,\frac{(\fq^{x};\fq)_{\infty}}{(\fq^{x+y};\fq)_{\infty}}\,\frac{(\fq^{y+n};\fq)_{j}}{(\fq;\fq)_{j}}\,\fq^{j(x+m)} .
\end{align*}
Summation over $j$ by Lemma~\ref{lem:binomial}, with $b=\fq^{y+n}$ and $w=\fq^{x+m}$, gives
\begin{align*}
\PP(M=m)&=\ZB{n}{m}\,\fq^{ym}\,(\fq^{y};\fq)_{n}\,\frac{(\fq^{x};\fq)_{\infty}}{(\fq^{x+y};\fq)_{\infty}}\,\frac{(\fq^{x+y+n+m};\fq)_{\infty}}{(\fq^{x+m};\fq)_{\infty}}\\
&=\ZB{n}{m}\,\fq^{ym}\,\frac{(\fq^{x};\fq)_{m}\,(\fq^{y};\fq)_{n}}{(\fq^{x+y};\fq)_{n+m}},
\end{align*}
which is \eqref{eq:BNB-q}; the quotient of the last two formulas is \eqref{eq:J-law-q} with $(x,y)$ replaced by $(x+m,y+n)$, which is \eqref{eq:BNB-bayes}. For \eqref{eq:BNB-R}, \eqref{eq:conv-poch} gives for the exponent of $\phi_{1}$
\begin{align*}
&-m(n-1)-\Big(m(x-1)+\binom{m}{2}\Big)-\Big(n(y-1)+\binom{n}{2}\Big)+(n+m)(x+y-1)+\binom{n+m}{2}-ym\\
&\qquad=-mn+m+(my+nx)+nm-ym\\
&\qquad=nx+m,
\end{align*}
where the term $-ym$ comes from $\fq^{ym}=\phi_{2}^{ym}\phi_{1}^{-ym}$, and $\binom{n+m}{2}-\binom{n}{2}-\binom{m}{2}=nm$. Relation \eqref{eq:BNB-config} follows from \eqref{eq:BE-uniform}, which does not depend on the fugacity. The quotient of two consecutive values of \eqref{eq:BNB-R} is
\begin{align*}
\frac{\PP(M=m+1)}{\PP(M=m)}&=\frac{\pn{n+m}}{\pn{m+1}}\,\phi_{1}\phi_{2}^{y}\,\frac{\pn{x+m}}{\pn{x+y+n+m}} .
\end{align*}
Given $T$, the $\eta_{i}$ are independent with means $\nu_{i}(w)=w\fq^{i}/(1-w\fq^{i})$, strictly increasing in $w$ and bounded for $0<w\leq\fq^{y}<1$; the symmetrization argument in the proof of \eqref{eq:FD-cov} gives \eqref{eq:BNB-cov}. Finally, in the urn, the event ``$m$ white balls before the $n-$th black one'' means that the first $n+m-1$ draws contain $m$ white balls and that the next one is black, with weights $(x+m,y+n-1)$; its probability is
\begin{align*}
&\pi_{n+m-1;x,y}(m)\,\frac{\phi_{1}^{x+m}\,\pn{y+n-1}}{\pn{x+y+n+m-1}}\\
&\qquad=\Rbin{n+m-1}{m}\,\phi_{1}^{x(n-1)}\phi_{2}^{ym}\,\frac{\Pch{\pn{x}}{m}\,\Pch{\pn{y}}{n-1}}{\Pch{\pn{x+y}}{n+m-1}}\cdot\frac{\phi_{1}^{x+m}\,\pn{y+n-1}}{\pn{x+y+n+m-1}}\\
&\qquad=\Rbin{n+m-1}{m}\,\phi_{1}^{nx+m}\,\phi_{2}^{ym}\,\frac{\Pch{\pn{x}}{m}\,\Pch{\pn{y}}{n}}{\Pch{\pn{x+y}}{n+m}} .
\end{align*}
\hfill\(\Box\)

The law \eqref{eq:BNB-R} is the $\mathcal{R}(p,q)-$deformed analogue of the beta-negative binomial law. Unlike the deformed inverse P\'olya law of \cite{PI}, it is not defective, because infinitely many black balls are drawn (Theorem~\ref{thm:polya}(v)). The same urn thus contains both gases: observed during $n$ draws, it describes $n$ fermionic levels; observed until the $n-$th black ball, it describes $n$ bosonic levels.

\begin{theorem}[Duality and common limit]\label{thm:BF-common}
Suppose $\Hphi$, $x,x',y>0$ and $n\in\mathbb{N}$, where $N$ is the number of fermions of Theorem~\ref{thm:FD-urn} and $M$ the number of bosons of Theorem~\ref{thm:BE-super}, on $n$ levels, denoted $N_{n}$ and $M_{n}$ in \eqref{eq:BF-time}. Then
\begin{align}
\PP(N=0)&=\PP(M=0)=\phi_{1}^{nx}\,\frac{\Pch{\pn{y}}{n}}{\Pch{\pn{x+y}}{n}},\label{eq:common-vacuum}\\
\PP(M_{n}\leq m)&=\PP(N_{n+m}\leq m),\qquad m\in\mathbb{N}\cup\{0\},\label{eq:BF-time}\\
\PP(n-N=j)&=\pi^{*}_{n;y,x}(j)=\PP\big(J_{x',y}=j\,\big|\,J_{x',y}+J_{x'+y,x}=n\big),\qquad 0\leq j\leq n,\label{eq:hole-share}\\
\lim_{n\to\infty}\PP(N=k)&=\lim_{n\to\infty}\PP(M=k)=\PP\big(J_{y,x}=k\big),\qquad k\in\mathbb{N}\cup\{0\} .\label{eq:common-limit}
\end{align}
\end{theorem}
{\it Proof.}
\eqref{eq:common-vacuum} is \eqref{eq:FD-extreme} and \eqref{eq:BNB-R} at $m=0$: in the urn, both events mean that the first $n$ balls drawn are black. More generally, the event $\{M_{n}\leq m\}$ means that the $n-$th black ball appears at the latest at the $(n+m)-$th draw, that is, that the first $n+m$ draws contain at least $n$ black balls, hence at most $m$ white balls; by Theorems~\ref{thm:FD-urn} and~\ref{thm:BE-super} this is \eqref{eq:BF-time}. For \eqref{eq:hole-share}, $N$ has law $\pi_{n;x,y}$, and the relation $\pi^{*}_{m;y,y'}(m-i)=\pi_{m;y',y}(i)$ from the proof of Theorem~\ref{thm:BE-share}, with $m=n$ and $y'=x$, gives
\begin{align*}
\PP(n-N=j)&=\pi_{n;x,y}(n-j)\\
&=\pi^{*}_{n;y,x}(j)\\
&=\PP\big(J_{x',y}=j\,\big|\,J_{x',y}+J_{x'+y,x}=n\big),
\end{align*}
the last equality being \eqref{eq:BE-share} with $(x,y,y',m)$ replaced by $(x',y,x,n)$. For the bosonic limit, \eqref{eq:BNB-q} gives
\begin{align*}
\lim_{n\to\infty}\PP(M=k)&=\lim_{n\to\infty}\frac{(\fq;\fq)_{n+k-1}}{(\fq;\fq)_{k}\,(\fq;\fq)_{n-1}}\,\fq^{yk}\,\frac{(\fq^{x};\fq)_{k}\,(\fq^{y};\fq)_{n}}{(\fq^{x+y};\fq)_{n+k}}\\
&=\frac{1}{(\fq;\fq)_{k}}\,\fq^{yk}\,\frac{(\fq^{x};\fq)_{k}\,(\fq^{y};\fq)_{\infty}}{(\fq^{x+y};\fq)_{\infty}}\\
&=\PP\big(J_{y,x}=k\big),
\end{align*}
and the fermionic limit is \eqref{eq:FD-infty}. \hfill\(\Box\)

Equality \eqref{eq:hole-share} expresses the holes of a Fermi gas with random fugacity as the bosons in the first of two blocks of sizes $y$ and $x$ sharing $n$ particles; \eqref{eq:common-limit} shows that, on infinitely many levels, the two superstatistics are no longer distinguished by the total number of particles, but only by the configuration of the levels. All these identities involve only the two deformed beta laws and the addition formula of the deformed numbers; their behaviour under the gauged hypothesis is established in Theorem~\ref{thm:stat-gauge}.

\subsection{Hypergeometric series of the two gases}\label{subsec:hyp-A}

The laws of the particle numbers are quotients of deformed factorials. Their generating functions are therefore deformed hypergeometric series, and the known properties of these series become statements about the gases. The article \cite{PI} related the beta function of the first kind to such a series by an Euler integral. We write all series in vertical representation: the numerator parameters on the first line, the denominator parameters on the second, and a bar before the variable.

\begin{definition}[Hypergeometric series in vertical representation]\label{def:hyp-A}
Suppose $\Hphi$, and let $r\in\mathbb{N}$, $r'\in\mathbb{N}\cup\{0\}$ and $w\in\mathbb{C}$. When the series converge and the denominators do not vanish, set
\begin{align}
\qhyp{r}{r'}{\alpha_{1},\ldots,\alpha_{r}}{\gamma_{1},\ldots,\gamma_{r'}}{w}&:=\sum_{k\geq0}\frac{(\alpha_{1};\fq)_{k}\cdots(\alpha_{r};\fq)_{k}}{(\gamma_{1};\fq)_{k}\cdots(\gamma_{r'};\fq)_{k}}\,\Big((-1)^{k}\fq^{\binom{k}{2}}\Big)^{1+r'-r}\,\frac{w^{k}}{(\fq;\fq)_{k}},\label{eq:hA-def1}\\
\Rhyp{r}{r-1}{a_{1},\ldots,a_{r}}{c_{1},\ldots,c_{r-1}}{w}&:=\sum_{k\geq0}\frac{\Pch{\pn{a_{1}}}{k}\cdots\Pch{\pn{a_{r}}}{k}}{\Pch{\pn{c_{1}}}{k}\cdots\Pch{\pn{c_{r-1}}}{k}}\,\frac{w^{k}}{\pf{k}},\label{eq:hA-def2}\\
\bhyp{2}{2}{\alpha_{1},\alpha_{2}}{\gamma_{1},\gamma_{2}}{w}&:=\sum_{l\in\mathbb{Z}}\frac{(\alpha_{1};\fq)_{l}\,(\alpha_{2};\fq)_{l}}{(\gamma_{1};\fq)_{l}\,(\gamma_{2};\fq)_{l}}\,w^{l} .\label{eq:hA-def3}
\end{align}
An empty line is denoted by a dash.
\end{definition}

The series \eqref{eq:hA-def1} and \eqref{eq:hA-def3} are those of \cite{GasperRahman, KoekoekLeskySwarttouw2010}, and \eqref{eq:hA-def2} is, for $r=2$, the series of \cite{PI}; two-parameter series of the same nature were studied in \cite{BurbanKlimyk1994}.

\begin{lemma}[Conversion]\label{lem:hyp-conv}
Suppose $\Hphi$. Then, under the conditions of Definition~\ref{def:hyp-A},
\begin{align}
\Rhyp{r}{r-1}{a_{1},\ldots,a_{r}}{c_{1},\ldots,c_{r-1}}{w}&=\qhyp{r}{r-1}{\fq^{a_{1}},\ldots,\fq^{a_{r}}}{\fq^{c_{1}},\ldots,\fq^{c_{r-1}}}{\phi_{1}^{\,\sum_{i}a_{i}-\sum_{i}c_{i}-1}\,w} .\label{eq:hA-conv}
\end{align}
Moreover, for $n\in\mathbb{N}$, $0\leq k\leq n$ and $\alpha\neq0$ such that $(\alpha;\fq)_{n}\neq0$,
\begin{align}
\qbin{n}{k}&=\frac{(\fq^{-n};\fq)_{k}}{(\fq;\fq)_{k}}\,(-1)^{k}\,\fq^{nk-\binom{k}{2}},\qquad
(\alpha;\fq)_{n-k}=\frac{(\alpha;\fq)_{n}}{(\fq^{1-n}/\alpha;\fq)_{k}}\,\Big(-\frac{\fq}{\alpha}\Big)^{k}\fq^{\binom{k}{2}-nk} .\label{eq:hA-rev}
\end{align}
\end{lemma}
{\it Proof.}
By \eqref{eq:conv-poch}, $\Pch{\pn{a}}{k}=\phi_{1}^{k(a-1)+\binom{k}{2}}(\fq^{a};\fq)_{k}/(1-\fq)^{k}$, and $\pf{k}=\Pch{\pn{1}}{k}$. The general term of \eqref{eq:hA-def2} contains $r$ factorials in the numerator and $r$ in the denominator, so that the factors $\phi_{1}^{\binom{k}{2}}$ and $(1-\fq)^{k}$ cancel and the exponent of $\phi_{1}$ is
\begin{align*}
\sum_{i=1}^{r}k(a_{i}-1)-\sum_{i=1}^{r-1}k(c_{i}-1)-k(1-1)&=k\sum_{i=1}^{r}a_{i}-kr-k\sum_{i=1}^{r-1}c_{i}+k(r-1)\\
&=k\Big(\sum_{i=1}^{r}a_{i}-\sum_{i=1}^{r-1}c_{i}-1\Big).
\end{align*}
For \eqref{eq:hA-rev},
\begin{align*}
(\fq^{-n};\fq)_{k}&=\prod_{i=0}^{k-1}\big(1-\fq^{i-n}\big)
=\prod_{i=0}^{k-1}\big(-\fq^{i-n}\big)\big(1-\fq^{n-i}\big)
=(-1)^{k}\fq^{\binom{k}{2}-nk}\,\frac{(\fq;\fq)_{n}}{(\fq;\fq)_{n-k}},\\
\frac{(\alpha;\fq)_{n}}{(\alpha;\fq)_{n-k}}&=\prod_{i=0}^{k-1}\big(1-\alpha\fq^{n-1-i}\big)
=\prod_{i=0}^{k-1}\big(-\alpha\fq^{n-1-i}\big)\Big(1-\frac{\fq^{1-n+i}}{\alpha}\Big)\\
&=(-\alpha)^{k}\,\fq^{(n-1)k-\binom{k}{2}}\,\Big(\frac{\fq^{1-n}}{\alpha};\fq\Big)_{k} .
\end{align*}
\hfill\(\Box\)

\begin{theorem}[Generating functions of the particle numbers]\label{thm:hyp-gas}
Suppose $\Hphi$, $x,y>0$, $s=x+y$, $n\in\mathbb{N}$ and $t\in\mathbb{C}$, with $|t|<\fq^{-y}$ for \eqref{eq:hA-B}; $N$ is the number of fermions of Theorem~\ref{thm:FD-urn} and $M$ the number of bosons of Theorem~\ref{thm:BE-super}, on $n$ levels. Then
\begin{align}
\EE\big[t^{N}\big]&=\phi_{1}^{nx}\,\frac{\Pch{\pn{y}}{n}}{\Pch{\pn{s}}{n}}\;\Rhyp{2}{1}{-n,\,x}{1-n-y}{\phi_{1}^{1-s}\phi_{2}\,t},\label{eq:hA-F}\\
\EE\big[t^{n-N}\big]&=\phi_{2}^{ny}\,\frac{\Pch{\pn{x}}{n}}{\Pch{\pn{s}}{n}}\;\Rhyp{2}{1}{-n,\,y}{1-n-x}{\phi_{1}\phi_{2}^{1-s}\,t},\label{eq:hA-H}\\
\EE\big[t^{M}\big]&=\phi_{1}^{nx}\,\frac{\Pch{\pn{y}}{n}}{\Pch{\pn{s}}{n}}\;\Rhyp{2}{1}{n,\,x}{s+n}{\phi_{1}\phi_{2}^{y}\,t} .\label{eq:hA-B}
\end{align}
At $t=1$, one obtains the Chu-Vandermonde and Gauss summations
\begin{align}
\Rhyp{2}{1}{-n,\,x}{1-n-y}{\phi_{1}^{1-s}\phi_{2}}&=\phi_{1}^{-nx}\,\frac{\Pch{\pn{s}}{n}}{\Pch{\pn{y}}{n}}=\Rhyp{2}{1}{n,\,x}{s+n}{\phi_{1}\phi_{2}^{y}} .\label{eq:hA-one}
\end{align}
\end{theorem}
{\it Proof.}
Set $C_{n}:=(\fq^{y};\fq)_{n}/(\fq^{s};\fq)_{n}$. By \eqref{eq:conv-poch}, $C_{n}=\phi_{1}^{n(s-y)}\Pch{\pn{y}}{n}/\Pch{\pn{s}}{n}=\phi_{1}^{nx}\Pch{\pn{y}}{n}/\Pch{\pn{s}}{n}$. With \eqref{eq:polya-q} and \eqref{eq:hA-rev} for $\alpha=\fq^{y}$,
\begin{align*}
\pi_{n;x,y}(k)&=\frac{(\fq^{-n};\fq)_{k}}{(\fq;\fq)_{k}}(-1)^{k}\fq^{nk-\binom{k}{2}}\;\fq^{yk}\,\frac{(\fq^{x};\fq)_{k}}{(\fq^{s};\fq)_{n}}\;\frac{(\fq^{y};\fq)_{n}}{(\fq^{1-n-y};\fq)_{k}}\,(-1)^{k}\fq^{k(1-y)+\binom{k}{2}-nk}\\
&=C_{n}\,\frac{(\fq^{-n};\fq)_{k}\,(\fq^{x};\fq)_{k}}{(\fq^{1-n-y};\fq)_{k}\,(\fq;\fq)_{k}}\;\fq^{\,nk-\binom{k}{2}+yk+k-yk+\binom{k}{2}-nk}\\
&=C_{n}\,\frac{(\fq^{-n};\fq)_{k}\,(\fq^{x};\fq)_{k}}{(\fq^{1-n-y};\fq)_{k}\,(\fq;\fq)_{k}}\;\fq^{k},
\end{align*}
where $(\fq^{1-n-y};\fq)_{k}\neq0$ for $k\leq n$, since $1-n-y+i\leq-y<0$ if $i\leq n-1$. Multiply by $t^{k}$ and sum; Lemma~\ref{lem:hyp-conv}, where $\sum_{i}a_{i}-\sum_{i}c_{i}-1=(x-n)-(1-n-y)-1=s-2$, gives
\begin{align*}
\EE\big[t^{N}\big]&=C_{n}\;\qhyp{2}{1}{\fq^{-n},\,\fq^{x}}{\fq^{1-n-y}}{\fq t}
=C_{n}\;\Rhyp{2}{1}{-n,\,x}{1-n-y}{\phi_{1}^{2-s}\fq\,t},\qquad \phi_{1}^{2-s}\fq=\phi_{1}^{1-s}\phi_{2},
\end{align*}
which is \eqref{eq:hA-F}. For \eqref{eq:hA-H}, apply \eqref{eq:hA-rev} to $\alpha=\fq^{x}$:
\begin{align*}
\pi_{n;x,y}(n-k)&=\qbin{n}{k}\,\fq^{y(n-k)}\,\frac{(\fq^{x};\fq)_{n-k}\,(\fq^{y};\fq)_{k}}{(\fq^{s};\fq)_{n}}\\
&=\fq^{ny}\,\frac{(\fq^{x};\fq)_{n}}{(\fq^{s};\fq)_{n}}\,\frac{(\fq^{-n};\fq)_{k}\,(\fq^{y};\fq)_{k}}{(\fq^{1-n-x};\fq)_{k}\,(\fq;\fq)_{k}}\;\fq^{\,nk-\binom{k}{2}-yk+k-xk+\binom{k}{2}-nk}\\
&=\fq^{ny}\,\frac{(\fq^{x};\fq)_{n}}{(\fq^{s};\fq)_{n}}\,\frac{(\fq^{-n};\fq)_{k}\,(\fq^{y};\fq)_{k}}{(\fq^{1-n-x};\fq)_{k}\,(\fq;\fq)_{k}}\;\fq^{(1-s)k},
\end{align*}
with $\fq^{ny}(\fq^{x};\fq)_{n}/(\fq^{s};\fq)_{n}=\fq^{ny}\phi_{1}^{ny}\Pch{\pn{x}}{n}/\Pch{\pn{s}}{n}=\phi_{2}^{ny}\Pch{\pn{x}}{n}/\Pch{\pn{s}}{n}$ and $\phi_{1}^{2-s}\fq^{1-s}=\phi_{1}\phi_{2}^{1-s}$. For the bosons, $\qbins{n+m-1}{m}=(\fq^{n};\fq)_{m}/(\fq;\fq)_{m}$ and $(\fq^{s};\fq)_{n+m}=(\fq^{s};\fq)_{n}(\fq^{s+n};\fq)_{m}$ in \eqref{eq:BNB-q} give
\begin{align*}
\EE\big[t^{M}\big]&=\sum_{m\geq0}\frac{(\fq^{n};\fq)_{m}}{(\fq;\fq)_{m}}\,\fq^{ym}\,\frac{(\fq^{x};\fq)_{m}\,(\fq^{y};\fq)_{n}}{(\fq^{s};\fq)_{n}\,(\fq^{s+n};\fq)_{m}}\,t^{m}\\
&=C_{n}\;\qhyp{2}{1}{\fq^{n},\,\fq^{x}}{\fq^{s+n}}{\fq^{y}t}\\
&=C_{n}\;\Rhyp{2}{1}{n,\,x}{s+n}{\phi_{1}^{1+y}\fq^{y}\,t},\qquad \phi_{1}^{1+y}\fq^{y}=\phi_{1}\phi_{2}^{y},
\end{align*}
since $n+x-(s+n)-1=-y-1$. Finally, \eqref{eq:hA-one} expresses that the two laws have total mass $1$; the second equality is the deformed Gauss summation \cite{PI} with $a=n$, $b=x$, $c=s+n$. \hfill\(\Box\)

The normalization of the two gases is thus a classical summation: Chu-Vandermonde for the fermions, where exclusion makes the series finite, and Gauss for the bosons. Replacing $-n$ by $n$ in the first parameter passes from one gas to the other.

\begin{theorem}[Transformations by averaging over the fugacity]\label{thm:hyp-heine}
Suppose $\Hphi$, $x,y>0$, $s=x+y$, $n\in\mathbb{N}$, $|t|<\fq^{-y}$ for \eqref{eq:hA-heine}, $t\geq0$ for \eqref{eq:hA-psi}, $|v|<1$ for \eqref{eq:hA-avB} and $v\in\mathbb{C}$ for \eqref{eq:hA-avF}, and $J=J_{x,y}$. Then
\begin{align}
\EE\big[t^{M}\big]&=\frac{(\fq^{x};\fq)_{\infty}\,(\fq^{y};\fq)_{n}}{(\fq^{s};\fq)_{\infty}\,(t\fq^{y};\fq)_{n}}\;\qhyp{2}{1}{\fq^{y+n},\,t\fq^{y}}{t\fq^{y+n}}{\fq^{x}},\label{eq:hA-heine}\\
\EE\big[t^{N}\big]&=\frac{(-t\fq^{s};\fq)_{n}}{\psi_{x,y}\,(-\fq^{s};\fq)_{n}}\;\bhyp{2}{2}{-1,\,-t\fq^{s+n}}{-\fq^{s+n},\,-t\fq^{s}}{\fq^{x}},\label{eq:hA-psi}\\
\EE\bigg[\frac{1}{(v\fq^{J};\fq)_{n}}\bigg]&=\Rhyp{2}{1}{n,\,x}{s}{\phi_{1}^{1+y-n}\,v},\label{eq:hA-avB}\\
\EE\big[(-v\fq^{J};\fq)_{n}\big]&=\Rhyp{2}{1}{-n,\,x}{s}{-\phi_{1}^{1+y}\phi_{2}^{n}\,v} .\label{eq:hA-avF}
\end{align}
\end{theorem}
{\it Proof.}
Given $J=j$, $M$ is the number of bosons on $n$ levels at fugacity $\fq^{y+j}$, so that $\EE[t^{M}|J=j]=(\fq^{y+j};\fq)_{n}/(t\fq^{y+j};\fq)_{n}$. With
\begin{align*}
(\fq^{y};\fq)_{j}\,(\fq^{y+j};\fq)_{n}&=(\fq^{y};\fq)_{n}\,(\fq^{y+n};\fq)_{j},\qquad
\frac{1}{(t\fq^{y+j};\fq)_{n}}=\frac{(t\fq^{y};\fq)_{j}}{(t\fq^{y};\fq)_{n}\,(t\fq^{y+n};\fq)_{j}},
\end{align*}
law \eqref{eq:J-law-q} gives
\begin{align*}
\EE\big[t^{M}\big]&=\frac{(\fq^{x};\fq)_{\infty}}{(\fq^{s};\fq)_{\infty}}\sum_{j\geq0}\frac{(\fq^{y};\fq)_{j}}{(\fq;\fq)_{j}}\,\fq^{jx}\,\frac{(\fq^{y+j};\fq)_{n}}{(t\fq^{y+j};\fq)_{n}}\\
&=\frac{(\fq^{x};\fq)_{\infty}\,(\fq^{y};\fq)_{n}}{(\fq^{s};\fq)_{\infty}\,(t\fq^{y};\fq)_{n}}\sum_{j\geq0}\frac{(\fq^{y+n};\fq)_{j}\,(t\fq^{y};\fq)_{j}}{(\fq;\fq)_{j}\,(t\fq^{y+n};\fq)_{j}}\,\fq^{jx} .
\end{align*}
Similarly, given $L=l$, the $\xi_{i}$ are independent with fugacity $\zeta=\fq^{s+l}$, and $\EE[t^{N}|L=l]=(-t\fq^{s+l};\fq)_{n}/(-\fq^{s+l};\fq)_{n}$. Since $(-u\fq^{l};\fq)_{n}=(-u;\fq)_{n}(-u\fq^{n};\fq)_{l}/(-u;\fq)_{l}$ for $l\in\mathbb{Z}$, Theorem~\ref{thm:L-law} gives
\begin{align*}
\EE\big[t^{N}\big]&=\frac{1}{\psi_{x,y}}\sum_{l\in\mathbb{Z}}\frac{(-1;\fq)_{l}\,\fq^{lx}}{(-\fq^{s};\fq)_{l}}\cdot\frac{(-t\fq^{s};\fq)_{n}\,(-t\fq^{s+n};\fq)_{l}\,(-\fq^{s};\fq)_{l}}{(-t\fq^{s};\fq)_{l}\,(-\fq^{s};\fq)_{n}\,(-\fq^{s+n};\fq)_{l}}\\
&=\frac{(-t\fq^{s};\fq)_{n}}{\psi_{x,y}\,(-\fq^{s};\fq)_{n}}\sum_{l\in\mathbb{Z}}\frac{(-1;\fq)_{l}\,(-t\fq^{s+n};\fq)_{l}}{(-\fq^{s+n};\fq)_{l}\,(-t\fq^{s};\fq)_{l}}\,\fq^{lx} .
\end{align*}
By \eqref{eq:J-pgf} with $s$ replaced by $\fq^{k}$, $\EE[\fq^{kJ}]=(\fq^{x};\fq)_{k}/(\fq^{x+y};\fq)_{k}$. Lemma~\ref{lem:binomial} for $1/(v\fq^{J};\fq)_{n}$, where $|v|<1$ ensures absolute convergence, and the Gauss formula for $(-v\fq^{J};\fq)_{n}$ give
\begin{align*}
\EE\bigg[\frac{1}{(v\fq^{J};\fq)_{n}}\bigg]&=\sum_{k\geq0}\frac{(\fq^{n};\fq)_{k}}{(\fq;\fq)_{k}}\,v^{k}\,\EE\big[\fq^{kJ}\big]=\sum_{k\geq0}\frac{(\fq^{n};\fq)_{k}\,(\fq^{x};\fq)_{k}}{(\fq^{s};\fq)_{k}\,(\fq;\fq)_{k}}\,v^{k}
=\qhyp{2}{1}{\fq^{n},\,\fq^{x}}{\fq^{s}}{v},\\
\EE\big[(-v\fq^{J};\fq)_{n}\big]&=\sum_{k=0}^{n}\qbin{n}{k}\fq^{\binom{k}{2}}v^{k}\,\EE\big[\fq^{kJ}\big]
=\sum_{k=0}^{n}\frac{(\fq^{-n};\fq)_{k}\,(\fq^{x};\fq)_{k}}{(\fq^{s};\fq)_{k}\,(\fq;\fq)_{k}}\,(-\fq^{n}v)^{k}\\
&=\qhyp{2}{1}{\fq^{-n},\,\fq^{x}}{\fq^{s}}{-\fq^{n}v} .
\end{align*}
Lemma~\ref{lem:hyp-conv} concludes, with exponents $n+x-s-1=n-y-1$ and $-n+x-s-1=-n-y-1$, and $\phi_{1}^{1+y+n}\fq^{n}=\phi_{1}^{1+y}\phi_{2}^{n}$. \hfill\(\Box\)

The equality of \eqref{eq:hA-B} and \eqref{eq:hA-heine} is Heine's transformation \cite{AndrewsAskeyRoy1999, GasperRahman}. It receives here a probabilistic proof: both sides count the same bosons, one by the total law, the other by conditioning on the fugacity. The equality of \eqref{eq:hA-F} and \eqref{eq:hA-psi} is its fermionic counterpart, in which a finite series equals a bilateral one. Relations \eqref{eq:hA-avB} and \eqref{eq:hA-avF} give the grand partition functions of the two gases averaged over the same fugacity; the first is, in another form, the deformed Euler integral of \cite{PI}.

\begin{theorem}[Difference equations, moments and tail]\label{thm:hyp-diff}
Suppose $\Hphi$, $x,y>0$, $s=x+y$, $n,r\in\mathbb{N}$ and $j\in\mathbb{N}\cup\{0\}$. Write $\mathsf{T}f(t):=f(\fq t)$, $G_{N}(t):=\EE[t^{N}]$, $t\in\mathbb{C}$, and $G_{M}(t):=\EE[t^{M}]$, $|t|<\fq^{-y}$. Then
\begin{align}
(1-\mathsf{T})\,(1-\fq^{-n-y}\,\mathsf{T})\,G_{N}(t)&=\fq\,t\,(1-\fq^{-n}\,\mathsf{T})\,(1-\fq^{x}\,\mathsf{T})\,G_{N}(t),\label{eq:hA-dN}\\
(1-\mathsf{T})\,(1-\fq^{s+n-1}\,\mathsf{T})\,G_{M}(t)&=\fq^{y}\,t\,(1-\fq^{n}\,\mathsf{T})\,(1-\fq^{x}\,\mathsf{T})\,G_{M}(t),\label{eq:hA-dM}\\
\EE\big[\fq^{-rM}\,[M]_{r,\fq}\big]&=\phi_{1}^{-r(n+x-1)-\binom{r}{2}}\,\phi_{2}^{\,r(y-r)}\,\frac{\Pch{\pn{n}}{r}\,\Pch{\pn{x}}{r}}{\Pch{\pn{y-r}}{r}},\qquad r<y,\label{eq:hA-mom}\\
\PP(J_{x,y}\geq j)&=\frac{\phi_{1}^{\frac{(y-1)(y-2)}{2}}\,\fq^{jx}}{\pn{x}\,\BR(x,y)}\;\Rhyp{2}{1}{1-y,\,x}{x+1}{\phi_{1}\phi_{2}^{y}\,\fq^{j}} .\label{eq:hA-tail}
\end{align}
\end{theorem}
{\it Proof.}
Let $f(t)=\sum_{k\geq0}c_{k}t^{k}$ with $c_{k}=\frac{(\alpha;\fq)_{k}(\alpha';\fq)_{k}}{(\gamma;\fq)_{k}(\fq;\fq)_{k}}\,u^{k}$. Since $\mathsf{T}t^{k}=\fq^{k}t^{k}$,
\begin{align*}
(1-\mathsf{T})\Big(1-\frac{\gamma}{\fq}\mathsf{T}\Big)f(t)&=\sum_{k\geq1}(1-\fq^{k})(1-\gamma\fq^{k-1})\,c_{k}\,t^{k}\\
&=\sum_{k\geq1}u\,(1-\alpha\fq^{k-1})(1-\alpha'\fq^{k-1})\,c_{k-1}\,t^{k}\\
&=u\,t\sum_{k\geq0}(1-\alpha\fq^{k})(1-\alpha'\fq^{k})\,c_{k}\,t^{k}\\
&=u\,t\,(1-\alpha\mathsf{T})(1-\alpha'\mathsf{T})f(t) .
\end{align*}
Take $(\alpha,\alpha',\gamma,u)=(\fq^{-n},\fq^{x},\fq^{1-n-y},\fq)$ for $G_{N}$, the relation between $c_{k-1}$ and $c_{k}$ being used for $1\leq k\leq n$ and both sides being zero for $k=n+1$ because $1-\fq^{-n}\fq^{n}=0$, and $(\fq^{n},\fq^{x},\fq^{s+n},\fq^{y})$ for $G_{M}$. For \eqref{eq:hA-mom}, set $m=r+i$. Then $[m]_{r,\fq}=(\fq;\fq)_{m}/((1-\fq)^{r}(\fq;\fq)_{i})$ and
\begin{align*}
\EE\big[\fq^{-rM}[M]_{r,\fq}\big]&=C_{n}\sum_{i\geq0}\frac{(\fq^{n};\fq)_{r+i}\,(\fq^{x};\fq)_{r+i}}{(1-\fq)^{r}\,(\fq;\fq)_{i}\,(\fq^{s+n};\fq)_{r+i}}\,\fq^{(y-r)(r+i)}\\
&=C_{n}\,\frac{\fq^{r(y-r)}(\fq^{n};\fq)_{r}(\fq^{x};\fq)_{r}}{(1-\fq)^{r}(\fq^{s+n};\fq)_{r}}\;\qhyp{2}{1}{\fq^{n+r},\,\fq^{x+r}}{\fq^{s+n+r}}{\fq^{y-r}}\\
&=\frac{(\fq^{y};\fq)_{n}}{(\fq^{s};\fq)_{n}}\,\frac{\fq^{r(y-r)}(\fq^{n};\fq)_{r}(\fq^{x};\fq)_{r}}{(1-\fq)^{r}(\fq^{s+n};\fq)_{r}}\cdot\frac{(\fq^{s};\fq)_{\infty}\,(\fq^{y+n};\fq)_{\infty}}{(\fq^{s+n+r};\fq)_{\infty}\,(\fq^{y-r};\fq)_{\infty}}\\
&=\frac{\fq^{r(y-r)}(\fq^{n};\fq)_{r}(\fq^{x};\fq)_{r}}{(1-\fq)^{r}}\cdot\frac{(\fq^{y};\fq)_{\infty}}{(\fq^{y-r};\fq)_{\infty}}
=\frac{\fq^{r(y-r)}(\fq^{n};\fq)_{r}(\fq^{x};\fq)_{r}}{(1-\fq)^{r}(\fq^{y-r};\fq)_{r}},
\end{align*}
by the Gauss summation \cite{GasperRahman}, whose variable is $\fq^{(s+n+r)-(n+r)-(x+r)}=\fq^{y-r}$ and which converges for $r<y$. By \eqref{eq:conv-poch}, the exponent of $\phi_{1}$ is
\begin{align*}
&-r(n-1)-\binom{r}{2}-r(x-1)-\binom{r}{2}+r(y-r-1)+\binom{r}{2}-r(y-r)=-r(n+x-1)-\binom{r}{2} .
\end{align*}
Finally, $T=\fq^{J}/\phi_{1}$, and $\{J\geq j\}=\{T\leq\fq^{j}/\phi_{1}\}$: the nodes of the deformed integral on $[0,\fq^{j}]$ are the $\fq^{j+k}/\phi_{1}$, $k\geq0$, hence
\begin{align*}
\PP(J\geq j)&=\frac{1}{\BR(x,y)}\int_{0}^{\fq^{j}}t^{x-1}(1\ominus\phi_{2}t)^{y-1}_{\mathcal{R}(p,q)}\,\dR t,
\end{align*}
and the numerator is the incomplete beta function of \cite{PI} at $u=\fq^{j}$. \hfill\(\Box\)

For $y=n\in\mathbb{N}$, $J_{x,n}$ is the total number of bosons at fixed chemical potential (Proposition~\ref{prop:BE-FD}). The series \eqref{eq:hA-tail} then stops at rank $n-1$, and the probability of observing at least $j$ bosons is $\fq^{jx}$ times a polynomial of degree $n-1$ in $\fq^{j}$. Equation \eqref{eq:hA-dM} is the functional form of recurrence \eqref{eq:BNB-rec}. The moment \eqref{eq:hA-mom} is finite only for $r<y$: the weight $\fq^{-rM}$ compensates the decay of the law of $M$ when $r$ reaches $y$.

\section{Deformed conditional probabilities, expectations and covariances}\label{sec:cond}

\emph{The two gases with random fugacity define processes indexed by the levels. We compute the conditional laws of these processes (prediction, estimation of the fugacity, retrodiction), and then their covariances. Throughout the section, the fermionic occupation numbers $\xi_{i}$ are those of Theorem~\ref{thm:FD-urn}, the bosonic numbers $\eta_{i}$ those of Theorem~\ref{thm:BE-super}, $k_{n}=\sum_{i=0}^{n-1}\xi_{i}$, $M_{n}=\sum_{i=0}^{n-1}\eta_{i}$, $\mathcal{F}_{n}=\sigma(\xi_{0},\xi_{1},\ldots,\xi_{n-1})$ and $\mathcal{G}_{n}=\sigma(\eta_{0},\eta_{1},\ldots,\eta_{n-1})$.}

\subsection{Conditional probabilities and expectations}\label{subsec:cond}

\begin{theorem}[Deformed Bayes laws]\label{thm:bayes-beta}
Suppose $\Hphi$, $x,y>0$, $n\in\mathbb{N}$, $0\leq k\leq n$, $u=n-k$ and $m\in\mathbb{N}\cup\{0\}$. Then
\begin{align}
\PP(k_{n}=k)&=\phi_{1}^{\,k(1-y)-u(y+k)-\frac{u(u-3)}{2}}\,\phi_{2}^{\,yk}\,\Rbin{n}{k}\,\frac{\BR(x+k,y+u)}{\BR(x,y)}\label{eq:bayes1}\\
&=\phi_{1}^{\,u(x+y)+k+\binom{u}{2}}\,\phi_{2}^{\,k(x+y)+\binom{k}{2}}\,\Rbin{n}{k}\,\frac{\BB(x+k,y+u)}{\BB(x,y)},\label{eq:bayes2}\\
\PP(M_{n}=m)&=\phi_{1}^{\,m(2-y)-ny-mn-\frac{n(n-3)}{2}}\,\phi_{2}^{\,ym}\,\Rbin{n+m-1}{m}\,\frac{\BR(x+m,y+n)}{\BR(x,y)} .\label{eq:bayes3}
\end{align}
\end{theorem}
{\it Proof.}
By Theorem~\ref{thm:FD-urn}, $k_{n}$ has law $\pi_{n;x,y}$. With \eqref{eq:polya} and \eqref{eq:II-shift1},
\begin{align*}
\PP(k_{n}=k)&=\Rbin{n}{k}\,\phi_{1}^{xu}\,\phi_{2}^{yk}\,\frac{\Pch{\pn{x}}{k}\,\Pch{\pn{y}}{u}}{\Pch{\pn{x+y}}{n}}\\
&=\Rbin{n}{k}\,\phi_{1}^{xu}\,\phi_{2}^{yk}\,\phi_{1}^{-k(y-1)-u(x+y)-ku-\frac{u(u-3)}{2}}\,\frac{\BR(x+k,y+u)}{\BR(x,y)}\\
&=\Rbin{n}{k}\,\phi_{1}^{k(1-y)-u(y+k)-\frac{u(u-3)}{2}}\,\phi_{2}^{yk}\,\frac{\BR(x+k,y+u)}{\BR(x,y)} .
\end{align*}
Similarly, \eqref{eq:II-shift2} gives
\begin{align*}
\PP(k_{n}=k)&=\Rbin{n}{k}\,\phi_{1}^{xu}\,\phi_{2}^{yk}\,\phi_{1}^{k+uy+\frac{u(u-1)}{2}}\,\phi_{2}^{kx+\frac{k(k-1)}{2}}\,\frac{\BB(x+k,y+u)}{\BB(x,y)}\\
&=\Rbin{n}{k}\,\phi_{1}^{u(x+y)+k+\binom{u}{2}}\,\phi_{2}^{k(x+y)+\binom{k}{2}}\,\frac{\BB(x+k,y+u)}{\BB(x,y)} .
\end{align*}
Finally, \eqref{eq:BNB-R} and \eqref{eq:II-shift1} with $(k,u)$ replaced by $(m,n)$ give
\begin{align*}
\PP(M_{n}=m)&=\Rbin{n+m-1}{m}\,\phi_{1}^{nx+m}\,\phi_{2}^{ym}\,\frac{\Pch{\pn{x}}{m}\,\Pch{\pn{y}}{n}}{\Pch{\pn{x+y}}{n+m}}\\
&=\Rbin{n+m-1}{m}\,\phi_{1}^{nx+m-m(y-1)-n(x+y)-mn-\frac{n(n-3)}{2}}\,\phi_{2}^{ym}\,\frac{\BR(x+m,y+n)}{\BR(x,y)}\\
&=\Rbin{n+m-1}{m}\,\phi_{1}^{m(2-y)-ny-mn-\frac{n(n-3)}{2}}\,\phi_{2}^{ym}\,\frac{\BR(x+m,y+n)}{\BR(x,y)} .
\end{align*}
\hfill\(\Box\)

Observing $k$ particles and $u$ holes thus amounts to shifting the arguments of the beta function from $(x,y)$ to $(x+k,y+u)$: as in the classical case, the beta law is self-conjugate, and both kinds play this role simultaneously.

\begin{theorem}[Prediction of the Fermi gas]\label{thm:predict-F}
Suppose $\Hphi$, $x,y>0$, $n,m\in\mathbb{N}$, $e'\in\{0,1\}^{m}$, $k'=\sum_{i}e'_{i}$ and $0\leq r\leq m$. Then
\begin{align}
\PP\big((\xi_{n+i})_{0\leq i<m}=e'\,\big|\,\mathcal{F}_{n}\big)&=\fq^{\mathrm{inv}(e')}\,\frac{\pi_{m;\,x+k_{n},\,y+n-k_{n}}(k')}{\qbins{m}{k'}},\label{eq:pred-config}\\
\PP\big(k_{n+m}=k_{n}+r\,\big|\,\mathcal{F}_{n}\big)&=\pi_{m;\,x+k_{n},\,y+n-k_{n}}(r),\label{eq:pred-num}\\
\EE\big([k_{n+m}-k_{n}]_{\fq}\,\big|\,\mathcal{F}_{n}\big)&=\phi_{2}^{\,y+n-k_{n}}\,\phi_{1}^{1-m}\,\frac{\pn{m}\,\pn{x+k_{n}}}{\pn{x+y+n}},\label{eq:pred-mean}\\
\EE\big([k_{n+m}]_{\fq}\,\big|\,\mathcal{F}_{n}\big)&=[k_{n}]_{\fq}+\phi_{2}^{\,y+n}\,\phi_{1}^{1-m-k_{n}}\,\frac{\pn{m}\,\pn{x+k_{n}}}{\pn{x+y+n}} .\label{eq:pred-mean2}
\end{align}
\end{theorem}
{\it Proof.}
Let $e\in\{0,1\}^{n}$ have $k$ components equal to $1$, and let $ee'$ be the concatenation. The pairs counted by $\mathrm{inv}(ee')$ are those of $e$, those of $e'$, and the $(n-k)k'$ pairs formed by a $0$ of $e$ and a $1$ of $e'$:
\begin{align}
\mathrm{inv}(ee')&=\mathrm{inv}(e)+\mathrm{inv}(e')+(n-k)\,k' .\label{eq:inv-concat}
\end{align}
By \eqref{eq:urn-seq} and \eqref{eq:polya-q}, $\PP(\xi=e)=\fq^{\mathrm{inv}(e)+yk}\,\frac{(\fq^{x};\fq)_{k}(\fq^{y};\fq)_{n-k}}{(\fq^{x+y};\fq)_{n}}$, so
\begin{align*}
\frac{\PP\big((\xi_{i})_{i<n+m}=ee'\big)}{\PP\big((\xi_{i})_{i<n}=e\big)}
&=\fq^{\mathrm{inv}(e')+(n-k)k'+yk'}\;\frac{(\fq^{x};\fq)_{k+k'}}{(\fq^{x};\fq)_{k}}\,\frac{(\fq^{y};\fq)_{n+m-k-k'}}{(\fq^{y};\fq)_{n-k}}\,\frac{(\fq^{x+y};\fq)_{n}}{(\fq^{x+y};\fq)_{n+m}}\\
&=\fq^{\mathrm{inv}(e')}\;\fq^{(y+n-k)k'}\,\frac{(\fq^{x+k};\fq)_{k'}\,(\fq^{y+n-k};\fq)_{m-k'}}{(\fq^{x+y+n};\fq)_{m}}\\
&=\fq^{\mathrm{inv}(e')}\,\frac{\pi_{m;x+k,y+n-k}(k')}{\qbins{m}{k'}} .
\end{align*}
Summation over the $e'$ with $r$ components equal to $1$, by \eqref{eq:inversions}, gives \eqref{eq:pred-num}, and the second relation of \eqref{eq:polya-q} gives \eqref{eq:pred-mean}. Finally $[k+r]_{\fq}=[k]_{\fq}+\fq^{k}[r]_{\fq}$, and
\begin{align*}
\fq^{k_{n}}\,\phi_{2}^{y+n-k_{n}}\,\phi_{1}^{1-m}&=\phi_{2}^{k_{n}}\phi_{1}^{-k_{n}}\,\phi_{2}^{y+n-k_{n}}\,\phi_{1}^{1-m}=\phi_{2}^{y+n}\,\phi_{1}^{1-m-k_{n}} .
\end{align*}
\hfill\(\Box\)

The process $(k_{n})$ is therefore a Markov chain whose memory reduces to the pair $(k_{n},n-k_{n})$ of the numbers of particles and holes: after $n$ levels, the remaining gas is a gas of the same nature, with parameters $(x+k_{n},y+n-k_{n})$.

\begin{theorem}[Estimation of the fugacity and residual information]\label{thm:martingale}
Suppose $\Hphi$ and $x,y>0$. Realize $(\xi_{i})_{i\geq0}$ as the mixture of Theorem~\ref{thm:polya}(ii), with $w=w(T)=\fq^{y+J}$ and $T$ with law $\mu^{(1)}_{x,y}$, and let $K_{\infty}=\lim_{n}k_{n}$. Then, for $n,r\in\mathbb{N}$ and $j\in\mathbb{N}\cup\{0\}$,
\begin{align}
\PP(J=j\,|\,\mathcal{F}_{n})&=\PP\big(J_{x+k,\,y+n-k}=j\big)\big|_{k=k_{n}},\label{eq:post-J}\\
\EE\big[T^{r}\,|\,\mathcal{F}_{n}\big]&=\phi_{1}^{\,r(y+n-k_{n}-1)}\,\frac{\Pch{\pn{x+k_{n}}}{r}}{\Pch{\pn{x+y+n}}{r}},\label{eq:post-T}\\
W_{n}:=\EE\big[w\,|\,\mathcal{F}_{n}\big]&=\phi_{2}^{y}\,\phi_{1}^{\,n-k_{n}}\,\frac{\pn{x+k_{n}}}{\pn{x+y+n}},\label{eq:mart}\\
\lim_{n\to\infty}W_{n}&=\fq^{y}\,\big(1-\fq^{x+K_{\infty}}\big)\qquad\text{a.s. and in}\ L^{1},\label{eq:mart-lim}\\
\PP(J=j\,|\,\mathcal{F}_{\infty})&=(\fq^{x+K_{\infty}};\fq)_{\infty}\,\frac{\fq^{j(x+K_{\infty})}}{(\fq;\fq)_{j}},\label{eq:post-inf}\\
\mathrm{Var}\big[w\,|\,\mathcal{F}_{\infty}\big]&=(1-\fq)\,\fq^{2y+x+K_{\infty}}\,\big(1-\fq^{x+K_{\infty}}\big)>0 .\label{eq:var-inf}
\end{align}
\end{theorem}
{\it Proof.}
Given $J=j$, a sequence $e$ with $k$ components equal to $1$ has probability $\fq^{(y+j)k}\,\fq^{\mathrm{inv}(e)}(\fq^{y+j};\fq)_{n-k}$. With \eqref{eq:J-law-q} and $(\fq^{y};\fq)_{j}(\fq^{y+j};\fq)_{n-k}=(\fq^{y};\fq)_{n-k}(\fq^{y+n-k};\fq)_{j}$,
\begin{align*}
\PP(J=j,\,\xi=e)&=\frac{(\fq^{x};\fq)_{\infty}}{(\fq^{x+y};\fq)_{\infty}}\,\frac{(\fq^{y};\fq)_{j}}{(\fq;\fq)_{j}}\,\fq^{jx}\;\fq^{(y+j)k+\mathrm{inv}(e)}\,(\fq^{y+j};\fq)_{n-k}\\
&=\frac{(\fq^{x};\fq)_{\infty}\,(\fq^{y};\fq)_{n-k}}{(\fq^{x+y};\fq)_{\infty}}\,\fq^{yk+\mathrm{inv}(e)}\;\frac{(\fq^{y+n-k};\fq)_{j}}{(\fq;\fq)_{j}}\,\fq^{j(x+k)} .
\end{align*}
Only the last two factors depend on $j$, which gives \eqref{eq:post-J}; \eqref{eq:post-T} is \eqref{eq:moments1} for the parameters $(x+k_{n},y+n-k_{n})$, and, since $w=\phi_{2}\fq^{y-1}T=\phi_{2}^{y}\phi_{1}^{1-y}T$,
\begin{align*}
W_{n}&=\phi_{2}^{y}\,\phi_{1}^{1-y}\,\phi_{1}^{y+n-k_{n}-1}\,\frac{\pn{x+k_{n}}}{\pn{x+y+n}}=\phi_{2}^{y}\,\phi_{1}^{n-k_{n}}\,\frac{\pn{x+k_{n}}}{\pn{x+y+n}}\\
&=\fq^{y}\,\frac{1-\fq^{x+k_{n}}}{1-\fq^{x+y+n}} .
\end{align*}
The sequence $(W_{n})$ is a bounded martingale, with limit $\EE[w|\mathcal{F}_{\infty}]$ a.s. and in $L^{1}$. Since $K_{\infty}<\infty$ a.s. (Theorem~\ref{thm:polya}(v)), $k_{n}=K_{\infty}$ from some rank on, whence \eqref{eq:mart-lim}. Similarly, $\PP(J=j|\mathcal{F}_{n})$ is a bounded martingale, and
\begin{align*}
\PP\big(J_{x+k,y+n-k}=j\big)&=\frac{(\fq^{x+k};\fq)_{\infty}}{(\fq^{x+y+n};\fq)_{\infty}}\,\frac{(\fq^{y+n-k};\fq)_{j}}{(\fq;\fq)_{j}}\,\fq^{j(x+k)}\underset{n\to\infty}{\longrightarrow}(\fq^{x+k};\fq)_{\infty}\,\frac{\fq^{j(x+k)}}{(\fq;\fq)_{j}} .
\end{align*}
With $X=x+K_{\infty}$, the first two moments of $\fq^{J}$ under \eqref{eq:post-inf} are $1-\fq^{X}$ and $(1-\fq^{X})(1-\fq^{X+1})$, limits of $(\fq^{X};\fq)_{r}/(\fq^{x+y+n};\fq)_{r}$, so
\begin{align*}
\mathrm{Var}[w|\mathcal{F}_{\infty}]&=\fq^{2y}\Big((1-\fq^{X})(1-\fq^{X+1})-(1-\fq^{X})^{2}\Big)\\
&=\fq^{2y}\,(1-\fq^{X})\,\big(\fq^{X}-\fq^{X+1}\big)\\
&=(1-\fq)\,\fq^{2y+X}\,(1-\fq^{X}).
\end{align*}
\hfill\(\Box\)

This theorem marks a break with the classical case. For the ordinary P\'olya urn, the empirical frequency asymptotically reveals the mixing parameter; here, since the total number of particles is finite, observing all the levels leaves an uncertainty on the fugacity, whose exact measure is given by \eqref{eq:var-inf}. The residual law \eqref{eq:post-inf} is the deformed Euler law of \cite{PI}.

\begin{theorem}[Prediction of the Bose gas]\label{thm:predict-B}
Suppose $\Hphi$, $x,y>0$, $n\in\mathbb{N}$, $f\in\mathbb{N}\cup\{0\}$ and $r\in\mathbb{N}$. Then
\begin{align}
\PP(\eta_{n}=f\,|\,\mathcal{G}_{n})&=\phi_{1}^{\,x+M_{n}+f}\,\phi_{2}^{\,(y+n)f}\,\frac{\Pch{\pn{x+M_{n}}}{f}\,\pn{y+n}}{\Pch{\pn{x+y+n+M_{n}}}{f+1}},\label{eq:pred-B}\\
\PP(\eta_{n}\geq r\,|\,\mathcal{G}_{n})&=\phi_{2}^{\,(y+n)r}\,\frac{\Pch{\pn{x+M_{n}}}{r}}{\Pch{\pn{x+y+n+M_{n}}}{r}},\label{eq:pred-B-tail}\\
\EE[\eta_{n}\,|\,\mathcal{G}_{n}]&=\sum_{r\geq1}\phi_{2}^{\,(y+n)r}\,\frac{\Pch{\pn{x+M_{n}}}{r}}{\Pch{\pn{x+y+n+M_{n}}}{r}},\label{eq:pred-B-mean}\\
\EE\big[T^{r}\,|\,\mathcal{G}_{n}\big]&=\phi_{1}^{\,r(y+n-1)}\,\frac{\Pch{\pn{x+M_{n}}}{r}}{\Pch{\pn{x+y+n+M_{n}}}{r}} .\label{eq:post-T-B}
\end{align}
\end{theorem}
{\it Proof.}
The conditional law of $\eta$ given $M_{n}$ does not depend on $T$, so $J$ given $\mathcal{G}_{n}$ has the same law as $J$ given $M_{n}$, which is that of $J_{X,Y}$ with $X=x+M_{n}$, $Y=y+n$ by \eqref{eq:BNB-bayes}; \eqref{eq:post-T-B} is \eqref{eq:moments1}. Given $J=j$, $\eta_{n}$ is geometric with ratio $w\fq^{n}=\fq^{Y+j}$, so
\begin{align*}
\PP(\eta_{n}\geq r|\mathcal{G}_{n})&=\EE\big[\fq^{r(Y+J_{X,Y})}\big]\\
&=\fq^{rY}\,\frac{(\fq^{X};\fq)_{r}}{(\fq^{X+Y};\fq)_{r}}\\
&=\phi_{2}^{rY}\,\phi_{1}^{-rY}\,\phi_{1}^{rY}\,\frac{\Pch{\pn{X}}{r}}{\Pch{\pn{X+Y}}{r}},
\end{align*}
which is \eqref{eq:pred-B-tail}, whose sum over $r$ is \eqref{eq:pred-B-mean}. By difference, with $\Pch{\pn{X}}{f+1}=\Pch{\pn{X}}{f}\pn{X+f}$,
\begin{align*}
\PP(\eta_{n}=f|\mathcal{G}_{n})&=\phi_{2}^{Yf}\,\frac{\Pch{\pn{X}}{f}}{\Pch{\pn{X+Y}}{f+1}}\Big(\pn{X+Y+f}-\phi_{2}^{Y}\,\pn{X+f}\Big)\\
&=\phi_{2}^{Yf}\,\frac{\Pch{\pn{X}}{f}}{\Pch{\pn{X+Y}}{f+1}}\;\phi_{1}^{X+f}\,\pn{Y},
\end{align*}
by the addition formula $\pn{Y+(X+f)}=\phi_{1}^{X+f}\pn{Y}+\phi_{2}^{Y}\pn{X+f}$. \hfill\(\Box\)

\begin{theorem}[Retrodiction]\label{thm:retro}
Suppose $\Hphi$, $x,y>0$, $n,m\in\mathbb{N}$, $0\leq k\leq n+m$ and $\max(0,k-m)\leq j\leq\min(n,k)$. Then
\begin{align}
\PP(k_{n}=j\,|\,k_{n+m}=k)&=\frac{\fq^{(n-j)(k-j)}\,\qbins{n}{j}\,\qbins{m}{k-j}}{\qbins{n+m}{k}}
=\phi_{1}^{\,j(m-k+j)}\,\phi_{2}^{\,(n-j)(k-j)}\,\frac{\Rbins{n}{j}\,\Rbins{m}{k-j}}{\Rbins{n+m}{k}},\label{eq:retro}\\
\EE\big([k_{n}]_{\fq}\,\big|\,k_{n+m}=k\big)&=\phi_{1}^{\,m+1-k}\,\frac{\pn{n}\,\pn{k}}{\pn{n+m}},\label{eq:retro-mean}
\end{align}
and these laws depend neither on $x$ nor on $y$; they also hold for the Fermi gas at fixed fugacity $\zeta$.
\end{theorem}
{\it Proof.}
Given $k_{n+m}=k$, a configuration $ee'$ has probability $\fq^{\mathrm{inv}(ee')}/\qbins{n+m}{k}$ (\eqref{eq:urn-seq}, or \eqref{eq:FD-uniform} at fixed fugacity). With \eqref{eq:inv-concat} and \eqref{eq:inversions},
\begin{align*}
\PP(k_{n}=j|k_{n+m}=k)&=\frac{\fq^{(n-j)(k-j)}}{\qbins{n+m}{k}}\sum_{e:\ \sum e_{i}=j}\fq^{\mathrm{inv}(e)}\sum_{e':\ \sum e'_{i}=k-j}\fq^{\mathrm{inv}(e')}\\
&=\frac{\fq^{(n-j)(k-j)}\,\qbins{n}{j}\,\qbins{m}{k-j}}{\qbins{n+m}{k}} .
\end{align*}
The exponent of $\phi_{1}$ in the second form is, by \eqref{eq:conv-binom},
\begin{align*}
&-(n-j)(k-j)-j(n-j)-(k-j)(m-k+j)+k(n+m-k)\\
&\qquad=-(k-j)(n+m-k)-j(n-j)+k(n+m-k)\\
&\qquad=j(n+m-k)-j(n-j)\\
&\qquad=j(m-k+j).
\end{align*}
For the expectation, $[j]_{\fq}\qbins{n}{j}=[n]_{\fq}\qbins{n-1}{j-1}$ and $(n-j)(k-j)=\big((n-1)-(j-1)\big)\big((k-1)-(j-1)\big)$, so
\begin{align*}
\EE\big([k_{n}]_{\fq}|k_{n+m}=k\big)&=\frac{[n]_{\fq}}{\qbins{n+m}{k}}\sum_{j}\fq^{((n-1)-(j-1))((k-1)-(j-1))}\,\qbin{n-1}{j-1}\,\qbin{m}{k-j}\\
&=[n]_{\fq}\,\frac{\qbins{n+m-1}{k-1}}{\qbins{n+m}{k}}\\
&=\frac{[n]_{\fq}\,[k]_{\fq}}{[n+m]_{\fq}}\\
&=\phi_{1}^{(1-n)+(1-k)-(1-n-m)}\,\frac{\pn{n}\,\pn{k}}{\pn{n+m}} .
\end{align*}
\hfill\(\Box\)

The law \eqref{eq:retro} is a deformed hypergeometric law. In \cite{PB}, it is the spectrum of the reduced density matrix of a spin chain, and here it is the source of the conditional entropy.

\begin{theorem}[Prediction and retrodiction in hypergeometric representation]\label{thm:hyp-cond}
Suppose $\Hphi$, $x,y>0$, $n,m\in\mathbb{N}$ and $t\in\mathbb{C}$, and set $G_{n;x,y}(t):=\EE[t^{k_{n}}]$. Then
\begin{align}
G_{n+m;x,y}(t)&=\sum_{k=0}^{n}\pi_{n;x,y}(k)\,t^{k}\,G_{m;\,x+k,\,y+n-k}(t),\label{eq:hA-add}\\
\EE\big[t^{k_{n+m}-k_{n}}\,\big|\,k_{n}=k\big]&=\phi_{1}^{m(x+k)}\,\frac{\Pch{\pn{y+n-k}}{m}}{\Pch{\pn{x+y+n}}{m}}\;\Rhyp{2}{1}{-m,\,x+k}{1-m-n-y+k}{\phi_{1}^{1-x-y-n}\phi_{2}\,t},\label{eq:hA-pred}\\
\EE\big[t^{k_{n}}\,\big|\,k_{n+m}=k\big]&=\phi_{2}^{nk}\,\frac{\Rbins{m}{k}}{\Rbins{n+m}{k}}\;\Rhyp{2}{1}{-n,\,-k}{m-k+1}{\phi_{1}^{n+m+1}\phi_{2}\,t},\qquad 0\leq k\leq m .\label{eq:hA-retro}
\end{align}
\end{theorem}
{\it Proof.}
By Theorem~\ref{thm:predict-F}, given $k_{n}=k$, the number of particles on the next $m$ levels has law $\pi_{m;x+k,y+n-k}$. Formula \eqref{eq:hA-pred} is therefore \eqref{eq:hA-F} with $(n,x,y)$ replaced by $(m,x+k,y+n-k)$, and \eqref{eq:hA-add} is the law of total probability. For \eqref{eq:hA-retro}, with $k\leq m$ and $0\leq j\leq k$,
\begin{align*}
\qbin{m}{k-j}&=\frac{(\fq;\fq)_{m}}{(\fq;\fq)_{k-j}\,(\fq;\fq)_{m-k+j}}
=\qbin{m}{k}\,\frac{(\fq;\fq)_{k}}{(\fq;\fq)_{k-j}}\cdot\frac{1}{(\fq^{m-k+1};\fq)_{j}}\\
&=\qbin{m}{k}\,\frac{(-1)^{j}\,\fq^{kj-\binom{j}{2}}\,(\fq^{-k};\fq)_{j}}{(\fq^{m-k+1};\fq)_{j}},
\end{align*}
and \eqref{eq:retro} becomes
\begin{align*}
\PP(k_{n}=j\,|\,k_{n+m}=k)&=\frac{\qbins{m}{k}}{\qbins{n+m}{k}}\,\frac{(\fq^{-n};\fq)_{j}\,(\fq^{-k};\fq)_{j}}{(\fq;\fq)_{j}\,(\fq^{m-k+1};\fq)_{j}}\;\fq^{(n-j)(k-j)+nj-\binom{j}{2}+kj-\binom{j}{2}}\\
&=\frac{\qbins{m}{k}}{\qbins{n+m}{k}}\,\frac{(\fq^{-n};\fq)_{j}\,(\fq^{-k};\fq)_{j}}{(\fq;\fq)_{j}\,(\fq^{m-k+1};\fq)_{j}}\;\fq^{nk+j^{2}-j(j-1)}\\
&=\fq^{nk}\,\frac{\qbins{m}{k}}{\qbins{n+m}{k}}\,\frac{(\fq^{-n};\fq)_{j}\,(\fq^{-k};\fq)_{j}}{(\fq;\fq)_{j}\,(\fq^{m-k+1};\fq)_{j}}\;\fq^{j} .
\end{align*}
By \eqref{eq:conv-binom}, $\qbins{m}{k}/\qbins{n+m}{k}=\phi_{1}^{-k(m-k)+k(n+m-k)}\Rbins{m}{k}/\Rbins{n+m}{k}=\phi_{1}^{nk}\Rbins{m}{k}/\Rbins{n+m}{k}$. Lemma~\ref{lem:hyp-conv}, with $-n-k-(m-k+1)-1=-n-m-2$ and $\phi_{1}^{n+m+2}\fq=\phi_{1}^{n+m+1}\phi_{2}$, gives \eqref{eq:hA-retro}. \hfill\(\Box\)

Relation \eqref{eq:hA-add} is an addition formula for finite ${}_{2}\phi_{1}$ series. It says that a gas of $n+m$ levels is read in two steps, the parameters of the second block being the weights left by the first. The series \eqref{eq:hA-retro}, for its part, contains neither $x$ nor $y$: its parameters $-n$ and $-k$ are symmetric, as are the roles of the number of levels and of the number of particles.

\subsection{Deformed covariances}\label{subsec:cov}

The occupations $\xi_{i}$ are not exchangeable, and their ordinary covariances have no simple closed form. A weighting by the number of particles already present makes them fully computable.

\begin{definition}[Weighted occupations]\label{def:weighted}
Suppose $\Hphi$ and $x,y>0$. The weighted occupation of the level $i\geq0$ is
\begin{align}
\varepsilon_{i}&:=\fq^{k_{i}}\,\xi_{i}=[k_{i+1}]_{\fq}-[k_{i}]_{\fq},\qquad\text{so that}\qquad [k_{n}]_{\fq}=\sum_{i=0}^{n-1}\varepsilon_{i} .\label{eq:def-eps}
\end{align}
\end{definition}

\begin{theorem}[Correlations of all orders]\label{thm:cov-eps}
Suppose $\Hphi$, $x,y>0$, $r\in\mathbb{N}$ and $0\leq i_{1}<i_{2}<\cdots<i_{r}$. Then, with $w=w(T)$ as in Theorem~\ref{thm:martingale},
\begin{align}
\EE\Big[\prod_{a=1}^{r}\varepsilon_{i_{a}}\,\Big|\,w\Big]&=\fq^{\sum_{a}i_{a}}\,w^{r},\label{eq:eps-cond}\\
\EE\Big[\prod_{a=1}^{r}\varepsilon_{i_{a}}\Big]&=\phi_{2}^{\,ry+\sum_{a}i_{a}}\,\phi_{1}^{-\sum_{a}i_{a}}\,\frac{\Pch{\pn{x}}{r}}{\Pch{\pn{x+y}}{r}} .\label{eq:eps-all}
\end{align}
In particular, for $i\neq j$ and $n,m\in\mathbb{N}$,
\begin{align}
\mathrm{Var}[w]&=\phi_{2}^{\,2y}\,\frac{(\phi_{1}\phi_{2})^{x}\,\pn{x}\,\pn{y}}{\pn{x+y}^{2}\,\pn{x+y+1}},\label{eq:var-w}\\
\mathrm{Cov}(\varepsilon_{i},\varepsilon_{j})&=\fq^{i+j}\,\mathrm{Var}[w]>0,\label{eq:cov-eps}\\
\mathrm{Var}[\varepsilon_{i}]&=\fq^{i}\,\EE[w]-\fq^{i}(1-\fq^{i})\,\EE[w^{2}]-\fq^{2i}\,\EE[w]^{2},\label{eq:var-eps}\\
\mathrm{Cov}\big([k_{n}]_{\fq},\,[k_{n+m}]_{\fq}-[k_{n}]_{\fq}\big)&=\fq^{n}\,[n]_{\fq}\,[m]_{\fq}\,\mathrm{Var}[w],\label{eq:cov-block}\\
\mathrm{Cov}\big(w,\,[k_{n}]_{\fq}\big)&=[n]_{\fq}\,\mathrm{Var}[w].\label{eq:cov-w}
\end{align}
\end{theorem}
{\it Proof.}
Given $w$ and $\mathcal{F}_{i}$, the success probability at level $i$ is $w$ multiplied by $\fq$ to the power of the number of failures $i-k_{i}$. Hence
\begin{align*}
\EE[\varepsilon_{i}\,|\,w,\mathcal{F}_{i}]&=\fq^{k_{i}}\,\PP(\xi_{i}=1\,|\,w,\mathcal{F}_{i})\\
&=\fq^{k_{i}}\,w\,\fq^{i-k_{i}}\\
&=w\,\fq^{i},
\end{align*}
which no longer depends on $\mathcal{F}_{i}$. Conditioning successively on $\mathcal{F}_{i_{r}},\mathcal{F}_{i_{r-1}},\ldots,\mathcal{F}_{i_{1}}$, since $\varepsilon_{i_{a}}$ is $\mathcal{F}_{i_{r}}-$measurable for $a<r$,
\begin{align*}
\EE\Big[\prod_{a=1}^{r}\varepsilon_{i_{a}}\Big|w\Big]&=\EE\Big[\prod_{a=1}^{r-1}\varepsilon_{i_{a}}\;\EE\big[\varepsilon_{i_{r}}|w,\mathcal{F}_{i_{r}}\big]\Big|w\Big]\\
&=w\,\fq^{i_{r}}\,\EE\Big[\prod_{a=1}^{r-1}\varepsilon_{i_{a}}\Big|w\Big]\\
&=w^{r}\,\fq^{\sum_{a=1}^{r}i_{a}} .
\end{align*}
By \eqref{eq:moments1} and $w=\phi_{2}^{y}\phi_{1}^{1-y}T$,
\begin{align*}
\EE[w^{r}]&=\phi_{2}^{ry}\,\phi_{1}^{r(1-y)}\,\phi_{1}^{r(y-1)}\,\frac{\Pch{\pn{x}}{r}}{\Pch{\pn{x+y}}{r}}=\phi_{2}^{ry}\,\frac{\Pch{\pn{x}}{r}}{\Pch{\pn{x+y}}{r}},
\end{align*}
whence \eqref{eq:eps-all}. For the variance of $w$,
\begin{align*}
\mathrm{Var}[w]&=\phi_{2}^{2y}\,\frac{\pn{x}}{\pn{x+y}}\Big(\frac{\pn{x+1}}{\pn{x+y+1}}-\frac{\pn{x}}{\pn{x+y}}\Big)\\
&=\phi_{2}^{2y}\,\frac{\pn{x}\,\big(\pn{x+1}\,\pn{x+y}-\pn{x}\,\pn{x+y+1}\big)}{\pn{x+y}^{2}\,\pn{x+y+1}}\\
&=\phi_{2}^{2y}\,\frac{\pn{x}\,(\phi_{1}\phi_{2})^{x}\,\pn{y}}{\pn{x+y}^{2}\,\pn{x+y+1}},
\end{align*}
by the deformed Tur\'an identity
\begin{align}
\pn{a+1}\,\pn{a+b}-\pn{a}\,\pn{a+b+1}&=(\phi_{1}\phi_{2})^{a}\,\pn{b},\qquad a,b\in\mathbb{C},\label{eq:turan}
\end{align}
by \cite{PI}. For $i<j$,
\begin{align*}
\mathrm{Cov}(\varepsilon_{i},\varepsilon_{j})&=\fq^{i+j}\,\EE[w^{2}]-\fq^{i}\,\EE[w]\cdot\fq^{j}\,\EE[w]=\fq^{i+j}\,\mathrm{Var}[w].
\end{align*}
For the square, $\varepsilon_{i}^{2}=\fq^{k_{i}}\varepsilon_{i}$ and $\fq^{k_{i}}=1-(1-\fq)[k_{i}]_{\fq}$ give
\begin{align*}
\EE[\varepsilon_{i}^{2}|w]&=\EE\big[\fq^{k_{i}}\,\EE[\varepsilon_{i}|w,\mathcal{F}_{i}]\,\big|\,w\big]\\
&=w\,\fq^{i}\Big(1-(1-\fq)\sum_{l=0}^{i-1}\EE[\varepsilon_{l}|w]\Big)\\
&=w\,\fq^{i}\Big(1-(1-\fq)\,w\,[i]_{\fq}\Big)\\
&=w\,\fq^{i}-w^{2}\,\fq^{i}(1-\fq^{i}),
\end{align*}
whence \eqref{eq:var-eps}. Finally, \eqref{eq:cov-block} and \eqref{eq:cov-w} are obtained by summation:
\begin{align*}
\sum_{i=0}^{n-1}\,\sum_{j=n}^{n+m-1}\fq^{i+j}\,\mathrm{Var}[w]&=[n]_{\fq}\;\fq^{n}[m]_{\fq}\,\mathrm{Var}[w],\\
\mathrm{Cov}\big(w,[k_{n}]_{\fq}\big)&=\EE\big[w\cdot w[n]_{\fq}\big]-\EE[w]\,\EE\big[w[n]_{\fq}\big]=[n]_{\fq}\,\mathrm{Var}[w].
\end{align*}
\hfill\(\Box\)

Two facts deserve emphasis. Conditionally on $w$, the weighted occupations are uncorrelated at every order without being independent; and all their correlations are those of a single variable, the fugacity, carried by the Boltzmann factor $\fq^{i+j}=e^{-\beta\delta(i+j)}$. The variance \eqref{eq:var-w} alone therefore measures the correlation of the gas.

The ``diagonal plus rank one'' structure of these covariances makes it possible to invert the matrix explicitly and to estimate the fugacity optimally.

\begin{theorem}[Covariance matrix and optimal estimator]\label{thm:cov-matrix}
Suppose $\Hphi$, $x,y>0$, $n\in\mathbb{N}$, and write $\Sigma_{n}=\big(\mathrm{Cov}(\varepsilon_{i},\varepsilon_{j})\big)_{0\leq i,j\leq n-1}$, $V:=\mathrm{Var}[w]$ and $U:=\EE[w(1-w)]$. Then
\begin{align}
U&=\phi_{2}^{y}\,\frac{\pn{x}}{\pn{x+y}}\Big(1-\phi_{2}^{y}\,\frac{\pn{x+1}}{\pn{x+y+1}}\Big)=\phi_{1}^{\,x+1}\,\phi_{2}^{\,y}\,\frac{\pn{x}\,\pn{y}}{\pn{x+y}\,\pn{x+y+1}},\label{eq:U}\\
(\Sigma_{n})_{ij}&=U\,\fq^{i}\,\delta_{ij}+V\,\fq^{i+j},\qquad \frac{V}{U}=\frac{\phi_{2}^{\,x+y}}{\phi_{1}\,\pn{x+y}},\label{eq:Sigma}\\
\det\Sigma_{n}&=U^{n}\,\fq^{\binom{n}{2}}\Big(1+\frac{V}{U}\,[n]_{\fq}\Big)=U^{n}\,\fq^{\binom{n}{2}}\,\phi_{1}^{-n}\,\frac{\pn{x+y+n}}{\pn{x+y}},\label{eq:detSigma}\\
(\Sigma_{n}^{-1})_{ij}&=\frac{\fq^{-i}\,\delta_{ij}}{U}-\frac{V}{U\,(U+V[n]_{\fq})},\label{eq:invSigma}\\
\EE[w\,|\,\mathcal{F}_{n}]&=\EE[w]+\frac{V}{U+V[n]_{\fq}}\,\sum_{i=0}^{n-1}\big(\varepsilon_{i}-\EE[\varepsilon_{i}]\big).\label{eq:best}
\end{align}
\end{theorem}
{\it Proof.}
By the addition formula, $\pn{x+y+1}=\pn{y+(x+1)}=\phi_{1}^{x+1}\pn{y}+\phi_{2}^{y}\pn{x+1}$, so
\begin{align*}
U&=\EE[w]-\EE[w^{2}]\\
&=\phi_{2}^{y}\,\frac{\pn{x}}{\pn{x+y}}-\phi_{2}^{2y}\,\frac{\pn{x}\,\pn{x+1}}{\pn{x+y}\,\pn{x+y+1}}\\
&=\phi_{2}^{y}\,\frac{\pn{x}\,\big(\pn{x+y+1}-\phi_{2}^{y}\,\pn{x+1}\big)}{\pn{x+y}\,\pn{x+y+1}}\\
&=\phi_{2}^{y}\,\frac{\pn{x}\,\phi_{1}^{x+1}\,\pn{y}}{\pn{x+y}\,\pn{x+y+1}} .
\end{align*}
For $i\neq j$, \eqref{eq:Sigma} is \eqref{eq:cov-eps}. For $i=j$, \eqref{eq:var-eps} gives
\begin{align*}
\mathrm{Var}[\varepsilon_{i}]-\fq^{2i}\,V&=\fq^{i}\,\EE[w]-\fq^{i}(1-\fq^{i})\,\EE[w^{2}]-\fq^{2i}\,\EE[w]^{2}-\fq^{2i}\,\EE[w^{2}]+\fq^{2i}\,\EE[w]^{2}\\
&=\fq^{i}\,\EE[w]-\fq^{i}\,\EE[w^{2}]\\
&=\fq^{i}\,U,
\end{align*}
and the quotient of \eqref{eq:var-w} by \eqref{eq:U} is
\begin{align*}
\frac{V}{U}&=\frac{\phi_{2}^{2y}(\phi_{1}\phi_{2})^{x}\,\pn{x}\pn{y}}{\pn{x+y}^{2}\,\pn{x+y+1}}\cdot\frac{\pn{x+y}\,\pn{x+y+1}}{\phi_{1}^{x+1}\phi_{2}^{y}\,\pn{x}\pn{y}}=\frac{\phi_{2}^{x+y}}{\phi_{1}\,\pn{x+y}} .
\end{align*}
Write $\Sigma_{n}=U\,D+V\,\mathbf{v}\mathbf{v}^{\mathsf{T}}$ with $D=\mathrm{diag}(\fq^{i})$ and $\mathbf{v}=(\fq^{i})_{i}$. Then $\mathbf{v}^{\mathsf{T}}D^{-1}\mathbf{v}=\sum_{i}\fq^{i}=[n]_{\fq}$ and $D^{-1}\mathbf{v}=\mathbf{1}$, the vector with all components equal to $1$. The determinant lemma and the Sherman-Morrison formula give
\begin{align*}
\det\Sigma_{n}&=\det(UD)\,\Big(1+\frac{V}{U}\,\mathbf{v}^{\mathsf{T}}D^{-1}\mathbf{v}\Big)=U^{n}\,\fq^{\binom{n}{2}}\Big(1+\frac{V}{U}\,[n]_{\fq}\Big),\\
\Sigma_{n}^{-1}&=\frac{1}{U}\,D^{-1}-\frac{V}{U^{2}}\cdot\frac{D^{-1}\mathbf{v}\mathbf{v}^{\mathsf{T}}D^{-1}}{1+\frac{V}{U}[n]_{\fq}}=\frac{1}{U}\,D^{-1}-\frac{V}{U(U+V[n]_{\fq})}\,\mathbf{1}\mathbf{1}^{\mathsf{T}},
\end{align*}
and, with $[n]_{\fq}=\phi_{1}^{1-n}\pn{n}$ and the addition formula $\pn{x+y+n}=\phi_{1}^{n}\pn{x+y}+\phi_{2}^{x+y}\pn{n}$,
\begin{align*}
1+\frac{V}{U}\,[n]_{\fq}&=1+\frac{\phi_{2}^{x+y}\,\phi_{1}^{-n}\,\pn{n}}{\pn{x+y}}=\phi_{1}^{-n}\,\frac{\phi_{1}^{n}\pn{x+y}+\phi_{2}^{x+y}\pn{n}}{\pn{x+y}}=\phi_{1}^{-n}\,\frac{\pn{x+y+n}}{\pn{x+y}} .
\end{align*}
Finally, $W_{n}=\fq^{y}(1-\fq^{x+k_{n}})/(1-\fq^{x+y+n})$ is an affine function of $[k_{n}]_{\fq}=\sum_{i}\varepsilon_{i}$, since $\fq^{k_{n}}=1-(1-\fq)[k_{n}]_{\fq}$. The conditional expectation, the best approximation of $w$ in $L^{2}(\mathcal{F}_{n})$, is therefore also the best affine approximation in the $\varepsilon_{i}$, whose coefficient vector is $\Sigma_{n}^{-1}\big(\mathrm{Cov}(w,\varepsilon_{i})\big)_{i}=V\,\Sigma_{n}^{-1}\mathbf{v}$, with
\begin{align*}
V\,\Sigma_{n}^{-1}\mathbf{v}&=\frac{V}{U}\,\mathbf{1}-\frac{V^{2}\,[n]_{\fq}}{U(U+V[n]_{\fq})}\,\mathbf{1}=\frac{V}{U+V[n]_{\fq}}\,\mathbf{1} .
\end{align*}
\hfill\(\Box\)

The optimal estimator thus gives the same weight to all the weighted occupations, although their variances decrease geometrically. The next theorem says what share of the fugacity fluctuation this estimate reveals.

\begin{theorem}[Variance decomposition and conditional covariance]\label{thm:var-dec}
Suppose $\Hphi$, $x,y>0$, $n\in\mathbb{N}$ and $n\leq i<j$. Then
\begin{align}
\mathrm{Var}\big([k_{n}]_{\fq}\big)&=\fq^{-x-y}\,[n]_{\fq}\,[x+y+n]_{\fq}\,\mathrm{Var}[w]\nn\\
&=\phi_{1}^{\,2-2n}\,\phi_{2}^{\,y-x}\,\frac{(\phi_{1}\phi_{2})^{x}\,\pn{n}\,\pn{x+y+n}\,\pn{x}\,\pn{y}}{\pn{x+y}^{2}\,\pn{x+y+1}},\label{eq:var-kn}\\
\frac{\mathrm{Var}[W_{n}]}{\mathrm{Var}[w]}&=\frac{\fq^{x+y}\,(1-\fq^{n})}{1-\fq^{x+y+n}}=\phi_{2}^{\,x+y}\,\frac{\pn{n}}{\pn{x+y+n}}\underset{n\to\infty}{\longrightarrow}\fq^{x+y},\label{eq:revealed}\\
\frac{\EE\big[\mathrm{Var}[w\,|\,\mathcal{F}_{n}]\big]}{\mathrm{Var}[w]}&=\frac{1-\fq^{x+y}}{1-\fq^{x+y+n}}=\phi_{1}^{\,n}\,\frac{\pn{x+y}}{\pn{x+y+n}}\underset{n\to\infty}{\longrightarrow}1-\fq^{x+y},\label{eq:hidden}\\
\mathrm{Cov}(\varepsilon_{i},\varepsilon_{j}\,|\,\mathcal{F}_{n})&=\fq^{i+j}\,\mathrm{Var}[w\,|\,\mathcal{F}_{n}]\nn\\
&=\fq^{i+j}\,\phi_{1}^{\,2(n-k_{n})}\,\phi_{2}^{\,2y}\,\frac{(\phi_{1}\phi_{2})^{x+k_{n}}\,\pn{x+k_{n}}\,\pn{y+n-k_{n}}}{\pn{x+y+n}^{2}\,\pn{x+y+n+1}} .\label{eq:cov-cond}
\end{align}
\end{theorem}
{\it Proof.}
By \eqref{eq:best}, $W_{n}-\EE[w]=\frac{V}{U+V[n]_{\fq}}\big([k_{n}]_{\fq}-\EE[k_{n}]_{\fq}\big)$. Since $W_{n}=\EE[w|\mathcal{F}_{n}]$, one has $\mathrm{Cov}(w,W_{n})=\mathrm{Var}[W_{n}]$, and \eqref{eq:cov-w} gives
\begin{align*}
\mathrm{Var}[W_{n}]&=\frac{V}{U+V[n]_{\fq}}\,\mathrm{Cov}\big(w,[k_{n}]_{\fq}\big)\\
&=\frac{V}{U+V[n]_{\fq}}\;[n]_{\fq}\,V\\
&=V\,\frac{\frac{V}{U}[n]_{\fq}}{1+\frac{V}{U}[n]_{\fq}} .
\end{align*}
Now $\frac VU=\frac{\phi_{2}^{x+y}}{\phi_{1}\pn{x+y}}=\frac{\fq^{x+y}(1-\fq)}{1-\fq^{x+y}}$, so $\frac VU[n]_{\fq}=\frac{\fq^{x+y}(1-\fq^{n})}{1-\fq^{x+y}}$ and $1+\frac VU[n]_{\fq}=\frac{1-\fq^{x+y+n}}{1-\fq^{x+y}}$, whence \eqref{eq:revealed}. The decomposition $\mathrm{Var}[w]=\mathrm{Var}[W_{n}]+\EE[\mathrm{Var}[w|\mathcal{F}_{n}]]$ gives \eqref{eq:hidden}. For \eqref{eq:var-kn},
\begin{align*}
\mathrm{Var}\big([k_{n}]_{\fq}\big)&=\Big(\frac{U+V[n]_{\fq}}{V}\Big)^{2}\,\mathrm{Var}[W_{n}]\\
&=\frac{U+V[n]_{\fq}}{V}\,[n]_{\fq}\,V\\
&=\frac UV\cdot\frac{1-\fq^{x+y+n}}{1-\fq^{x+y}}\,[n]_{\fq}\,V\\
&=\fq^{-x-y}\,[x+y+n]_{\fq}\,[n]_{\fq}\,V,
\end{align*}
and the conversion uses $[n]_{\fq}[x+y+n]_{\fq}=\phi_{1}^{2-2n-x-y}\pn{n}\pn{x+y+n}$ and \eqref{eq:var-w}. Finally, for $n\leq i<j$, the computation of \eqref{eq:eps-cond} given $\mathcal{F}_{n}$ and $w$ gives $\EE[\varepsilon_{i}\varepsilon_{j}|w,\mathcal{F}_{n}]=\fq^{i+j}w^{2}$ and $\EE[\varepsilon_{i}|w,\mathcal{F}_{n}]=\fq^{i}w$, whence the first equality of \eqref{eq:cov-cond}. Given $\mathcal{F}_{n}$, $w=\fq^{y+J}$ with $J$ distributed as $J_{x+k_{n},y+n-k_{n}}$, so $w=\fq^{-(n-k_{n})}w'$, where $w'$ is the variable $w$ for the shifted parameters, and \eqref{eq:var-w} applies to $w'$:
\begin{align*}
\fq^{-2(n-k_{n})}\,\phi_{2}^{2(y+n-k_{n})}&=\phi_{1}^{2(n-k_{n})}\,\phi_{2}^{2y} .
\end{align*}
\hfill\(\Box\)

A fraction $\fq^{x+y}$ of the variance of the fugacity, and no more, can be learned by observing the gas. In the classical limit $\fq\to1$ this fraction tends to $1$; at low temperature, $\fq\to0$, the gas reveals almost nothing. This is the quantitative form of the residual uncertainty of Theorem~\ref{thm:martingale}.

\begin{theorem}[Covariances of the deformed beta variables]\label{thm:cov-beta}
Suppose $\Hphi$, $x,y>0$, $r,s\in\mathbb{N}$, $u>-x$, $T$ with law $\mu^{(1)}_{x,y}$ and index $J$, and $T'$ with law $\mu^{(2)}_{x,y}$. Then
\begin{align}
\mathrm{Cov}(T^{r},T^{s})&=\frac{\BR(x+r+s,y)}{\BR(x,y)}-\frac{\BR(x+r,y)\,\BR(x+s,y)}{\BR(x,y)^{2}}\nn\\
&=\phi_{1}^{(r+s)(y-1)}\,\frac{\Pch{\pn{x}}{r}}{\Pch{\pn{x+y}}{r}}\Big(\frac{\Pch{\pn{x+r}}{s}}{\Pch{\pn{x+y+r}}{s}}-\frac{\Pch{\pn{x}}{s}}{\Pch{\pn{x+y}}{s}}\Big)>0,\label{eq:cov-T}\\
\mathrm{Cov}(J,T^{u})&=\EE[T^{u}]\,\big(\EE[J_{x+u,y}]-\EE[J_{x,y}]\big)=\log\fq\;\EE[T^{u}]\int_{0}^{u}\mathrm{Var}[J_{x+v,y}]\,dv,\label{eq:cov-JT}\\
\mathrm{Cov}(T'^{\,r},T'^{\,s})&=\frac{\BB(x+r+s,y-r-s)}{\BB(x,y)}-\frac{\BB(x+r,y-r)\,\BB(x+s,y-s)}{\BB(x,y)^{2}},\ \ r+s<y .\label{eq:cov-Tp}
\end{align}
\end{theorem}
{\it Proof.}
The first forms are \eqref{eq:moments1} and the identity $t^{r}\cdot t^{x-1}/(1\oplus\phi_{1}t)^{x+y}=t^{x+r-1}/(1\oplus\phi_{1}t)^{(x+r)+(y-r)}$ in the definition of $\BB$. For \eqref{eq:cov-T}, $\Pch{\pn{x}}{r+s}=\Pch{\pn{x}}{r}\Pch{\pn{x+r}}{s}$ gives the second form; positivity follows because $a\mapsto\pn{a}/\pn{a+y}=\phi_{1}^{-y}(1-\fq^{a})/(1-\fq^{a+y})$ is strictly increasing, since
\begin{align*}
\frac{1-\fq^{a}}{1-\fq^{a+y}}&=\fq^{-y}-\frac{\fq^{-y}-1}{1-\fq^{a+y}},
\end{align*}
and $1-\fq^{a+y}$ increases with $a$. For \eqref{eq:cov-JT}, the change of chemical potential \eqref{eq:tilt} gives
\begin{align*}
\EE[J\,T^{u}]&=\sum_{j\geq0}j\,\EE\big[T^{u}\,\mathbf{1}_{\{J=j\}}\big]\\
&=\EE[T^{u}]\sum_{j\geq0}j\,\PP(J_{x+u,y}=j)\\
&=\EE[T^{u}]\,\EE[J_{x+u,y}],
\end{align*}
and \eqref{eq:shift-mean} gives the integral. \hfill\(\Box\)

\begin{theorem}[Fluctuation and response]\label{thm:cov-grand}
Suppose $\Hphi$ and $n\geq2$. For the Bose gas of Theorem~\ref{thm:BE-thermo} ($x>0$) and the Fermi gas of Theorem~\ref{thm:FD-thermo} ($\zeta>0$), with $\nu_{i}=\EE[\eta_{i}]$ and $\rho_{i}=\EE[\xi_{i}]$,
\begin{align}
\mathrm{Cov}(J,\mathcal{U})&=\sum_{i=0}^{n-1}i\,\nu_{i}(1+\nu_{i})=\frac{1}{\log\fq}\,\frac{\partial}{\partial x}\EE[\mathcal{U}],\label{eq:resp-B}\\
\mathrm{Cov}(N,\mathcal{U})&=\sum_{i=0}^{n-1}i\,\rho_{i}(1-\rho_{i})=\zeta\,\frac{\partial}{\partial\zeta}\EE[\mathcal{U}],\label{eq:resp-F}\\
0<\mathrm{Cov}(J,\mathcal{U})^{2}&<\mathrm{Var}[J]\,\mathrm{Var}[\mathcal{U}],\qquad 0<\mathrm{Cov}(N,\mathcal{U})^{2}<\mathrm{Var}[N]\,\mathrm{Var}[\mathcal{U}],\label{eq:resp-CS}\\
\EE[\eta_{i}\eta_{i'}\,|\,J=j]&=\sum_{r,s\geq1,\ r+s\leq j}\fq^{ir+i's}\,\frac{\ZB{n}{j-r-s}}{\ZB{n}{j}},\qquad i\neq i',\label{eq:cov-can}\\
\sum_{i'\neq i}\mathrm{Cov}(\eta_{i},\eta_{i'}\,|\,J)&=-\mathrm{Var}[\eta_{i}\,|\,J],\qquad
\sum_{i'\neq i}\mathrm{Cov}(\xi_{i},\xi_{i'}\,|\,N)=-\mathrm{Var}[\xi_{i}\,|\,N].\label{eq:cov-sum}
\end{align}
\end{theorem}
{\it Proof.}
The occupations being independent, $\mathrm{Cov}(J,\mathcal{U})=\sum_{i}i\,\mathrm{Var}[\eta_{i}]$, and, with $u_{i}=\fq^{x+i}$, $\mathrm{Var}[\eta_{i}]=u_{i}/(1-u_{i})^{2}=\nu_{i}(1+\nu_{i})$. Moreover
\begin{align*}
\frac{\partial\nu_{i}}{\partial x}&=\frac{\partial u_{i}}{\partial x}\,\frac{d}{du_{i}}\Big(\frac{u_{i}}{1-u_{i}}\Big)=\log\fq\;\frac{u_{i}}{(1-u_{i})^{2}}=\log\fq\;\nu_{i}(1+\nu_{i}),\\
\zeta\,\frac{\partial\rho_{i}}{\partial\zeta}&=\zeta\,\frac{\fq^{i}}{(1+\zeta\fq^{i})^{2}}=\rho_{i}(1-\rho_{i}),
\end{align*}
whence \eqref{eq:resp-B} and \eqref{eq:resp-F} by summation against $i$. The Cauchy-Schwarz inequality is strict because $\mathcal{U}$ is not an affine function of $J$ (respectively of $N$) as soon as $n\geq2$. For \eqref{eq:cov-can}, $\eta_{i}\eta_{i'}=\sum_{r,s\geq1}\mathbf{1}_{\{\eta_{i}\geq r,\,\eta_{i'}\geq s\}}$, and the bijection in the proof of Theorem~\ref{thm:canonical}, which removes $r$ particles from level $i$ and $s$ from level $i'$, gives
\begin{align*}
\PP(\eta_{i}\geq r,\ \eta_{i'}\geq s\,|\,J=j)&=\fq^{ir+i's}\,\frac{\ZB{n}{j-r-s}}{\ZB{n}{j}} .
\end{align*}
Finally, given $J$, the sum $\sum_{i'}\eta_{i'}$ is constant, so $0=\mathrm{Cov}(\eta_{i},\sum_{i'}\eta_{i'}|J)=\mathrm{Var}[\eta_{i}|J]+\sum_{i'\neq i}\mathrm{Cov}(\eta_{i},\eta_{i'}|J)$, and similarly for $\xi$ given $N$. \hfill\(\Box\)

\begin{theorem}[Total covariance of the superstatistics]\label{thm:cov-super}
Suppose $\Hphi$, $x,y>0$, $n\in\mathbb{N}$ and $0\leq i<i'\leq n-1$. Then, with $s_{0}=x+y$,
\begin{align}
\mathrm{Cov}(\eta_{i},\eta_{i'})&=\sum_{r,s\geq1}\phi_{2}^{(r+s)y+ir+i's}\,\phi_{1}^{-ir-i's}\Big(\frac{\Pch{\pn{x}}{r+s}}{\Pch{\pn{s_{0}}}{r+s}}-\frac{\Pch{\pn{x}}{r}\,\Pch{\pn{x}}{s}}{\Pch{\pn{s_{0}}}{r}\,\Pch{\pn{s_{0}}}{s}}\Big)>0,\label{eq:cov-superB}\\
\mathrm{Var}[k_{n}]&=\EE\big[\mathrm{Var}[k_{n}|\zeta]\big]+\mathrm{Var}\big[\EE[k_{n}|\zeta]\big]=\sum_{i=0}^{n-1}\EE[\xi_{i}]-\sum_{i=0}^{n-1}\EE\big[\rho_{i}(\zeta)^{2}\big]+\mathrm{Var}\Big[\sum_{i=0}^{n-1}\rho_{i}(\zeta)\Big],\label{eq:var-superF}
\end{align}
where $\zeta=\zeta(T')$ and $\rho_{i}(\zeta)=\zeta\fq^{i}/(1+\zeta\fq^{i})$.
\end{theorem}
{\it Proof.}
Given $w$, $\eta_{i}$ and $\eta_{i'}$ are independent and $\PP(\eta_{i}\geq r|w)=(w\fq^{i})^{r}$. Hence
\begin{align*}
\EE[\eta_{i}\eta_{i'}]&=\sum_{r,s\geq1}\EE\big[(w\fq^{i})^{r}(w\fq^{i'})^{s}\big]=\sum_{r,s\geq1}\fq^{ir+i's}\,\EE[w^{r+s}],\\
\EE[\eta_{i}]\,\EE[\eta_{i'}]&=\sum_{r,s\geq1}\fq^{ir+i's}\,\EE[w^{r}]\,\EE[w^{s}],
\end{align*}
the series converging since $0<w\leq\fq^{y}<1$, and $\EE[w^{r}]=\phi_{2}^{ry}\Pch{\pn{x}}{r}/\Pch{\pn{s_{0}}}{r}$. Each term is strictly positive by \eqref{eq:cov-T}. Relation \eqref{eq:var-superF} is the total variance formula, with $\mathrm{Var}[k_{n}|\zeta]=\sum_{i}\rho_{i}(\zeta)(1-\rho_{i}(\zeta))$ and $\EE[\rho_{i}(\zeta)]=\EE[\xi_{i}]$. \hfill\(\Box\)

At fixed total number, the levels are negatively correlated on average \eqref{eq:cov-sum}; at fixed fugacity, they are independent; at random fugacity, they are positively correlated \eqref{eq:cov-superB}, \eqref{eq:FD-cov}. The sign of the covariance therefore identifies the statistical ensemble.

\subsection{The fugacity-particle pair: two coupled modes}\label{subsec:pair}

Theorem~\ref{thm:martingale} leaves two integer variables face to face: the index $J$, which carries the fugacity $w=\fq^{y+J}$, and the total number $K_{\infty}$ of particles. Their joint law has a remarkable symmetric form, whose partition function is the deformed beta function. We introduce this structure because it gives all the covariances and all the conditional entropies in closed form.

\begin{definition}[Pair of coupled modes]\label{def:pair}
Suppose $\Hphi$ and $x,y>0$. The pair of coupled modes with parameters $(x,y)$ is the pair $(J,K)$ with values in $(\mathbb{N}\cup\{0\})^{2}$, with partition function and law
\begin{align}
\Zp(x,y)&:=\sum_{j,k\geq0}\frac{\fq^{jx+ky+jk}}{(\fq;\fq)_{j}\,(\fq;\fq)_{k}},\qquad
\PP(J=j,K=k):=\frac{1}{\Zp(x,y)}\,\frac{\fq^{jx+ky+jk}}{(\fq;\fq)_{j}\,(\fq;\fq)_{k}} .\label{eq:pair-law}
\end{align}
\end{definition}

The reduced energy of a configuration is $xJ+yK+JK$: two bosonic modes, whose chemical potentials are set by $x$ and $y$, repel each other through the term $JK$. The weight $1/(\fq;\fq)_{j}=\sum_{r\geq0}\#\{\text{partitions of }r\text{ into at most }j\text{ parts}\}\,\fq^{r}$ counts the internal excitations of $j$ bosons.

\begin{theorem}[The beta function as partition function of two coupled modes]\label{thm:pair}
Suppose $\Hphi$, $x,y>0$, $u>-x$, $v>-y$ and $j,k\in\mathbb{N}\cup\{0\}$. Then
\begin{align}
\Zp(x,y)&=\frac{(\fq^{x+y};\fq)_{\infty}}{(\fq^{x};\fq)_{\infty}\,(\fq^{y};\fq)_{\infty}}
=\frac{\phi_{1}^{\,x-1-\frac{(y-1)(y-2)}{2}}}{(1-\fq)\,(\fq;\fq)_{\infty}}\;\BR(x,y),\label{eq:pair-Z}\\
\frac{\fq^{jx+ky+jk}}{(\fq;\fq)_{j}(\fq;\fq)_{k}}&=\frac{\phi_{1}^{\binom{j+1}{2}+\binom{k+1}{2}-jx-ky-jk}\,\phi_{2}^{\,jx+ky+jk}}{(\phi_{1}-\phi_{2})^{j+k}\,\pf{j}\,\pf{k}},\label{eq:pair-weight}\\
\EE\big[\fq^{uJ+vK}\big]&=\frac{\Zp(x+u,y+v)}{\Zp(x,y)}=\frac{\Bq(x+u,y+v)}{\Bq(x,y)},\label{eq:pair-mellin}\\
\PP(J=j\,|\,K=k)&=(\fq^{x+k};\fq)_{\infty}\,\frac{\fq^{j(x+k)}}{(\fq;\fq)_{j}},\qquad
\PP(K=k\,|\,J=j)=(\fq^{y+j};\fq)_{\infty}\,\frac{\fq^{k(y+j)}}{(\fq;\fq)_{k}} .\label{eq:pair-cond}
\end{align}
Moreover $J$ has the law of the index $J_{x,y}$, $K$ that of the index $J_{y,x}$, and $(J,K)$ has the law of the pair $(J,K_{\infty})$ of Theorem~\ref{thm:martingale}.
\end{theorem}
{\it Proof.}
The sum over $k$ is \eqref{eq:II-qbinom} with $b=0$ and $w=\fq^{y+j}$, and the one over $j$ is \eqref{eq:II-qbinom} with $b=\fq^{y}$ and $w=\fq^{x}$:
\begin{align*}
\Zp(x,y)&=\sum_{j\geq0}\frac{\fq^{jx}}{(\fq;\fq)_{j}}\sum_{k\geq0}\frac{\fq^{k(y+j)}}{(\fq;\fq)_{k}}\\
&=\sum_{j\geq0}\frac{\fq^{jx}}{(\fq;\fq)_{j}}\,\frac{1}{(\fq^{y+j};\fq)_{\infty}}\\
&=\frac{1}{(\fq^{y};\fq)_{\infty}}\sum_{j\geq0}\frac{(\fq^{y};\fq)_{j}}{(\fq;\fq)_{j}}\,\fq^{jx}\\
&=\frac{1}{(\fq^{y};\fq)_{\infty}}\,\frac{(\fq^{x+y};\fq)_{\infty}}{(\fq^{x};\fq)_{\infty}} .
\end{align*}
By \eqref{eq:Jackson-gamma},
\begin{align*}
\Bq(x,y)&=\frac{(\fq;\fq)_{\infty}(1-\fq)^{1-x}}{(\fq^{x};\fq)_{\infty}}\cdot\frac{(\fq;\fq)_{\infty}(1-\fq)^{1-y}}{(\fq^{y};\fq)_{\infty}}\cdot\frac{(\fq^{x+y};\fq)_{\infty}}{(\fq;\fq)_{\infty}(1-\fq)^{1-x-y}}\\
&=(1-\fq)\,(\fq;\fq)_{\infty}\,\Zp(x,y),
\end{align*}
and \eqref{eq:beta1-gamma} gives the second form of \eqref{eq:pair-Z}. For \eqref{eq:pair-weight}, $(\fq;\fq)_{j}=\phi_{1}^{-\binom{j}{2}}(1-\fq)^{j}\pf{j}=\phi_{1}^{-\binom{j}{2}-j}(\phi_{1}-\phi_{2})^{j}\pf{j}$ and $\binom{j}{2}+j=\binom{j+1}{2}$. Multiplying the weight by $\fq^{uj+vk}$ replaces $(x,y)$ by $(x+u,y+v)$, whence \eqref{eq:pair-mellin}. The marginal laws are
\begin{align*}
\PP(J=j)&=\frac{1}{\Zp(x,y)}\,\frac{\fq^{jx}}{(\fq;\fq)_{j}\,(\fq^{y+j};\fq)_{\infty}}\\
&=\frac{(\fq^{x};\fq)_{\infty}\,(\fq^{y};\fq)_{\infty}}{(\fq^{x+y};\fq)_{\infty}}\,\frac{\fq^{jx}\,(\fq^{y};\fq)_{j}}{(\fq;\fq)_{j}\,(\fq^{y};\fq)_{\infty}}\\
&=\frac{(\fq^{x};\fq)_{\infty}}{(\fq^{x+y};\fq)_{\infty}}\,\frac{(\fq^{y};\fq)_{j}}{(\fq;\fq)_{j}}\,\fq^{jx},
\end{align*}
which is \eqref{eq:J-law-q}, and, by symmetry, that of $K$ is the law of $J_{y,x}$. The quotient of \eqref{eq:pair-law} by $\PP(J=j)$ is the second law in \eqref{eq:pair-cond}, and the first is obtained in the same way. Finally, in the mixture of Theorem~\ref{thm:martingale}, given $J=j$, one has $w=\fq^{y+j}$ and $k_{n}$ has law $b^{(1)}_{n,w}$; hence
\begin{align*}
\PP(K_{\infty}=k\,|\,J=j)&=\lim_{n\to\infty}\qbin{n}{k}\,w^{k}\,(w;\fq)_{n-k}\\
&=\frac{w^{k}\,(w;\fq)_{\infty}}{(\fq;\fq)_{k}}\\
&=(\fq^{y+j};\fq)_{\infty}\,\frac{\fq^{k(y+j)}}{(\fq;\fq)_{k}},
\end{align*}
so that $(J,K_{\infty})$ and $(J,K)$ have the same marginal law in $J$ and the same conditional law. \hfill\(\Box\)

The symmetry $\Bq(x,y)=\Bq(y,x)$ thus acquires a probabilistic meaning: it exchanges the fugacity and the number of particles. The non-commutativity of $\BR$ is due only to the factor $\phi_{1}^{x-1-(y-1)(y-2)/2}$ in \eqref{eq:pair-Z}, that is, to the unit of measurement of the two modes.

\begin{theorem}[Covariance of the pair]\label{thm:pair-cov}
Suppose $\Hphi$ and $x,y>0$, and put, for $a>0$, $\nu(a):=\frac{\fq^{a}}{1-\fq^{a}}$ and $\varpi(a):=\frac{\fq^{a}}{(1-\fq^{a})^{2}}=\nu(a)(1+\nu(a))$. Then
\begin{align}
\EE[J]&=\sum_{i\geq0}\big(\nu(x+i)-\nu(x+y+i)\big),\qquad \EE[K]=\sum_{i\geq0}\big(\nu(y+i)-\nu(x+y+i)\big),\label{eq:pair-mean}\\
\mathrm{Var}[J]&=\sum_{i\geq0}\big(\varpi(x+i)-\varpi(x+y+i)\big),\qquad \mathrm{Var}[K]=\sum_{i\geq0}\big(\varpi(y+i)-\varpi(x+y+i)\big),\label{eq:pair-var}\\
\mathrm{Cov}(J,K)&=-\sum_{i\geq0}\varpi(x+y+i)=-\sum_{i\geq0}\frac{(\phi_{1}\phi_{2})^{x+y+i}}{(\phi_{1}-\phi_{2})^{2}\,\pn{x+y+i}^{2}}<0,\label{eq:pair-cov}\\
&=\frac{1}{(\log\fq)^{2}}\,\frac{\partial^{2}}{\partial x\,\partial y}\log\Bq(x,y),\label{eq:pair-cov-beta}\\
\EE[J\,|\,K]&=\sum_{i\geq0}\nu(x+K+i),\qquad \mathrm{Var}[J\,|\,K]=\sum_{i\geq0}\varpi(x+K+i),\label{eq:pair-condmean}\\
\mathrm{Var}[J+K]&=\sum_{i\geq0}\big(\varpi(x+i)+\varpi(y+i)-4\,\varpi(x+y+i)\big),\label{eq:pair-sum}\\
\mathrm{Cov}\big(\fq^{J},\fq^{K}\big)&=-\,\fq^{x+y}\,(1-\fq)\,\frac{(1-\fq^{x})(1-\fq^{y})}{(1-\fq^{x+y})^{2}\,(1-\fq^{x+y+1})} .\label{eq:pair-expcov}
\end{align}
\end{theorem}
{\it Proof.}
Put $F(x,y)=\log\Zp(x,y)$. The series converge uniformly on compact subsets of $(0,\infty)^{2}$ and can be differentiated term by term; since $\partial_{x}\fq^{jx}=j\log\fq\;\fq^{jx}$,
\begin{align*}
\frac{\partial F}{\partial x}&=\log\fq\;\EE[J],\qquad \frac{\partial F}{\partial y}=\log\fq\;\EE[K],\\
\frac{\partial^{2}F}{\partial x^{2}}&=(\log\fq)^{2}\,\mathrm{Var}[J],\qquad \frac{\partial^{2}F}{\partial x\,\partial y}=(\log\fq)^{2}\,\mathrm{Cov}(J,K) .
\end{align*}
On the other hand, \eqref{eq:pair-Z} gives $F(x,y)=\sum_{i\geq0}\big(\log(1-\fq^{x+y+i})-\log(1-\fq^{x+i})-\log(1-\fq^{y+i})\big)$, and
\begin{align*}
\frac{d}{da}\log(1-\fq^{a})&=-\log\fq\;\frac{\fq^{a}}{1-\fq^{a}}=-\log\fq\;\nu(a),\\
\frac{d}{da}\nu(a)&=\log\fq\;\frac{\fq^{a}(1-\fq^{a})+\fq^{2a}}{(1-\fq^{a})^{2}}=\log\fq\;\varpi(a),
\end{align*}
whence \eqref{eq:pair-mean} and \eqref{eq:pair-var} by differentiation, and
\begin{align*}
\frac{\partial^{2}F}{\partial x\,\partial y}&=\sum_{i\geq0}\frac{d^{2}}{ds^{2}}\log(1-\fq^{s+i})\Big|_{s=x+y}\\
&=-(\log\fq)^{2}\sum_{i\geq0}\varpi(x+y+i).
\end{align*}
The form in deformed numbers uses $\varpi(a)=\frac{(\phi_{1}\phi_{2})^{a}}{(\phi_{1}^{a}-\phi_{2}^{a})^{2}}$, and \eqref{eq:pair-cov-beta} holds because $\Bq$ and $\Zp$ have a constant quotient. Given $K=k$, the partition function of $J$ is $1/(\fq^{x+k};\fq)_{\infty}$, and the same differentiation gives \eqref{eq:pair-condmean}. Relation \eqref{eq:pair-sum} is $\mathrm{Var}[J]+\mathrm{Var}[K]+2\,\mathrm{Cov}(J,K)$. Finally, \eqref{eq:pair-mellin} gives
\begin{align*}
\EE[\fq^{J}]&=\frac{1-\fq^{x}}{1-\fq^{x+y}},\qquad \EE[\fq^{K}]=\frac{1-\fq^{y}}{1-\fq^{x+y}},\qquad
\EE[\fq^{J+K}]=\frac{(1-\fq^{x})(1-\fq^{y})}{(1-\fq^{x+y})(1-\fq^{x+y+1})},\\
\mathrm{Cov}(\fq^{J},\fq^{K})&=\frac{(1-\fq^{x})(1-\fq^{y})}{1-\fq^{x+y}}\Big(\frac{1}{1-\fq^{x+y+1}}-\frac{1}{1-\fq^{x+y}}\Big)\\
&=\frac{(1-\fq^{x})(1-\fq^{y})}{1-\fq^{x+y}}\cdot\frac{\fq^{x+y+1}-\fq^{x+y}}{(1-\fq^{x+y})(1-\fq^{x+y+1})}\\
&=-\,\fq^{x+y}(1-\fq)\,\frac{(1-\fq^{x})(1-\fq^{y})}{(1-\fq^{x+y})^{2}(1-\fq^{x+y+1})} .
\end{align*}
\hfill\(\Box\)

The covariance \eqref{eq:pair-cov} is, up to sign, the variance of the total number of bosons on infinitely many levels at chemical potential $\mathcal{E}_{0}-(x+y)\delta$. It is negative because a high index $J$ means a low fugacity, hence few particles. It vanishes in the limit $x+y\to\infty$, where the two modes decouple.

\begin{theorem}[Joint factorial moments and contiguity relations]\label{thm:pair-fact}
Suppose $\Hphi$, $x,y>0$ and $r,l\in\mathbb{N}\cup\{0\}$. Then
\begin{align}
\EE\big([J]_{r,\fq}\,[K]_{l,\fq}\big)&=\frac{\fq^{rx+ly+rl}}{(1-\fq)^{r+l}}\,\frac{\Zp(x+l,y+r)}{\Zp(x,y)}=\frac{\phi_{1}^{\,r+l}\,\phi_{2}^{\,rx+ly+rl}}{(\phi_{1}-\phi_{2})^{r+l}}\,\frac{\Pch{\pn{x}}{l}\,\Pch{\pn{y}}{r}}{\Pch{\pn{x+y}}{r+l}},\label{eq:pair-fact}\\
\Zp(x,y)&=\Zp(x+1,y)+\fq^{x}\,\Zp(x,y+1)=\Zp(x,y+1)+\fq^{y}\,\Zp(x+1,y),\label{eq:contig}\\
\mathrm{Cov}\big([J]_{\fq},[K]_{\fq}\big)&=-\frac{\phi_{1}^{2}\,(\phi_{1}\phi_{2})^{x+y}}{(\phi_{1}-\phi_{2})^{2}}\cdot\frac{\pn{x}\,\pn{y}}{\pn{x+y}^{2}\,\pn{x+y+1}} .\label{eq:pair-qcov}
\end{align}
\end{theorem}
{\it Proof.}
Since $(\fq;\fq)_{j}=(\fq;\fq)_{j-r}\,(1-\fq)^{r}\,[j]_{r,\fq}$, the weight becomes, after the changes $j=j'+r$, $k=k'+l$,
\begin{align*}
\Zp(x,y)\,\EE\big([J]_{r,\fq}[K]_{l,\fq}\big)&=\frac{1}{(1-\fq)^{r+l}}\sum_{j\geq r,\ k\geq l}\frac{\fq^{jx+ky+jk}}{(\fq;\fq)_{j-r}(\fq;\fq)_{k-l}}\\
&=\frac{1}{(1-\fq)^{r+l}}\sum_{j',k'\geq0}\frac{\fq^{(j'+r)x+(k'+l)y+(j'+r)(k'+l)}}{(\fq;\fq)_{j'}(\fq;\fq)_{k'}}\\
&=\frac{\fq^{rx+ly+rl}}{(1-\fq)^{r+l}}\sum_{j',k'\geq0}\frac{\fq^{j'(x+l)+k'(y+r)+j'k'}}{(\fq;\fq)_{j'}(\fq;\fq)_{k'}}\\
&=\frac{\fq^{rx+ly+rl}}{(1-\fq)^{r+l}}\,\Zp(x+l,y+r).
\end{align*}
By \eqref{eq:pair-Z}, $\frac{\Zp(x+l,y+r)}{\Zp(x,y)}=\frac{(\fq^{x};\fq)_{l}(\fq^{y};\fq)_{r}}{(\fq^{x+y};\fq)_{r+l}}$, and \eqref{eq:conv-poch} gives for the exponent of $\phi_{1}$
\begin{align*}
-l(x-1)-\binom{l}{2}-r(y-1)-\binom{r}{2}+(r+l)(x+y-1)+\binom{r+l}{2}&=ly+rx+rl,
\end{align*}
which compensates that of $\fq^{rx+ly+rl}$. For \eqref{eq:contig}, one applies the first equality of \eqref{eq:pair-fact} with $(r,l)=(1,0)$ and $(0,1)$:
\begin{align*}
\Zp(x,y)-\Zp(x+1,y)&=\Zp(x,y)\,\EE[1-\fq^{J}]=(1-\fq)\,\Zp(x,y)\,\EE\big([J]_{\fq}\big)=\fq^{x}\,\Zp(x,y+1),
\end{align*}
and similarly on exchanging the roles. Finally, $[J]_{\fq}=(1-\fq^{J})/(1-\fq)$ gives $\mathrm{Cov}([J]_{\fq},[K]_{\fq})=(1-\fq)^{-2}\,\mathrm{Cov}(\fq^{J},\fq^{K})$, and \eqref{eq:pair-expcov} reads, with $1-\fq^{a}=\phi_{1}^{-a}(\phi_{1}-\phi_{2})\pn{a}$,
\begin{align*}
&-\frac{\fq^{x+y}}{1-\fq}\cdot\frac{(1-\fq^{x})(1-\fq^{y})}{(1-\fq^{x+y})^{2}(1-\fq^{x+y+1})}\\
&\qquad=-\frac{\phi_{1}^{1-x-y}\,\phi_{2}^{x+y}}{\phi_{1}-\phi_{2}}\cdot\frac{\phi_{1}^{-x-y}}{\phi_{1}^{-3(x+y)-1}\,(\phi_{1}-\phi_{2})}\cdot\frac{\pn{x}\,\pn{y}}{\pn{x+y}^{2}\,\pn{x+y+1}}\\
&\qquad=-\frac{\phi_{1}^{2}\,(\phi_{1}\phi_{2})^{x+y}}{(\phi_{1}-\phi_{2})^{2}}\cdot\frac{\pn{x}\,\pn{y}}{\pn{x+y}^{2}\,\pn{x+y+1}} .
\end{align*}
\hfill\(\Box\)

Relation \eqref{eq:contig} is a Pascal rule for the partition function: removing a particle from the first mode shifts the chemical potential of the second by one unit. It remains to understand the classical limit.

\begin{theorem}[Classical limit of the pair]\label{thm:pair-classical}
Let $x,y>0$ be fixed and $\fq\to1^{-}$. Then, $B$ denoting a variable with the classical beta law of parameters $(x,y)$,
\begin{align}
\big(\fq^{J},\fq^{K}\big)&\overset{\mathcal{L}}{\longrightarrow}(B,\,1-B),\qquad \fq^{J}+\fq^{K}\overset{\PP}{\longrightarrow}1,\label{eq:pair-limit}\\
\EE\big[(\fq^{J}+\fq^{K}-1)^{2}\big]&=\frac{(1-\fq^{x})(1-\fq^{y})\,\big(1-\fq+\fq(1-\fq^{x})(1-\fq^{y})\big)}{(1-\fq^{x+y})(1-\fq^{x+y+1})},\qquad 0<\fq<1 .\label{eq:pair-defect}
\end{align}
\end{theorem}
{\it Proof.}
For $u,v\in\mathbb{N}\cup\{0\}$, \eqref{eq:pair-mellin} and the convergence $\Gq\to\Gamma$ \cite{GasperRahman} give
\begin{align*}
\EE\big[\fq^{uJ}\,\fq^{vK}\big]&=\frac{\Bq(x+u,y+v)}{\Bq(x,y)}\underset{\fq\to1^{-}}{\longrightarrow}\frac{\Gamma(x+u)\Gamma(y+v)\Gamma(x+y)}{\Gamma(x+y+u+v)\Gamma(x)\Gamma(y)}=\EE\big[B^{u}(1-B)^{v}\big].
\end{align*}
The variables taking values in $[0,1]^{2}$, convergence of all joint moments implies convergence in law. For \eqref{eq:pair-defect}, put $a=\fq^{x}$, $b=\fq^{y}$, $s=ab$. The moments of order at most two are
\begin{align*}
\EE[\fq^{J}]&=\frac{1-a}{1-s},\quad \EE[\fq^{2J}]=\frac{(1-a)(1-a\fq)}{(1-s)(1-s\fq)},\quad \EE[\fq^{K}]=\frac{1-b}{1-s},\quad \EE[\fq^{2K}]=\frac{(1-b)(1-b\fq)}{(1-s)(1-s\fq)},\\
\EE[\fq^{J+K}]&=\frac{(1-a)(1-b)}{(1-s)(1-s\fq)} .
\end{align*}
Reducing to the denominator $(1-s)(1-s\fq)$, the expansion of $(\fq^{J}+\fq^{K}-1)^{2}$ has numerator
\begin{align*}
&(1-a)(1-a\fq)+(1-b)(1-b\fq)+(1-s)(1-s\fq)+2(1-a)(1-b)\\
&\qquad-2(1-a)(1-s\fq)-2(1-b)(1-s\fq)\\
&\qquad=(1-a)\big((1-a\fq)-(1-s\fq)\big)+(1-b)\big((1-b\fq)-(1-s\fq)\big)+2(1-a)(1-b)\\
&\qquad\quad+(1-s\fq)\big((1-s)-(1-a)-(1-b)\big)\\
&\qquad=-a\fq(1-a)(1-b)-b\fq(1-b)(1-a)+2(1-a)(1-b)-(1-s\fq)(1-a)(1-b)\\
&\qquad=(1-a)(1-b)\big(1-a\fq-b\fq+ab\fq\big)\\
&\qquad=(1-a)(1-b)\big((1-\fq)+\fq(1-a)(1-b)\big),
\end{align*}
since $(1-s)-(1-a)-(1-b)=-(1-a)(1-b)$. \hfill\(\Box\)

Classically, the frequencies of black and white balls add up to one: the two modes coincide. Deformation separates them into two integer variables, whose constraint $\fq^{J}+\fq^{K}=1$ is satisfied only up to a fluctuation of order $(1-\fq)^{1/2}$.

\section{Entropy and conditional entropy}\label{sec:entropy}

\emph{We compute the entropies of the deformed beta laws and of the two gases, their conditional entropies and mutual informations. The last subsection replaces the ordinary derivative by the deformed derivative in the very definition of entropy; the composition rule obtained is the addition formula of the deformed numbers. The Shannon entropies $S[X]=-\sum_{x}\PP(X=x)\log\PP(X=x)$, the conditional entropies $S[X|Y]=\sum_{y}\PP(Y=y)\,S[X|Y=y]$ and the mutual informations $I(X;Y)=S[X]-S[X|Y]$ use the natural logarithm \cite{CoverThomas2006, Shannon1948}, and $\beta\delta=\log(1/\fq)$.}

\subsection{Entropies of the deformed beta laws and of the two gases}\label{subsec:ent-beta}

Put, for $y,s>0$, $j\in\mathbb{N}\cup\{0\}$ and $l\in\mathbb{Z}$,
\begin{align}
\kappa_{y}(j)&:=\log\frac{(\fq^{y};\fq)_{j}}{(\fq;\fq)_{j}},\qquad \lambda_{s}(l):=\log\frac{(-1;\fq)_{l}}{(-\fq^{s};\fq)_{l}},\label{eq:def-kappa}
\end{align}
the logarithms of the degeneracies of the two deformed beta laws. For $a\in\mathbb{R}$, let $\varrho(a):=\frac{\fq^{a}}{1+\fq^{a}}$ be the Fermi occupation; $\nu(a)$, $\varpi(a)$ are defined in Theorem~\ref{thm:pair-cov}.

\begin{theorem}[Entropy of the beta indices]\label{thm:ent-index}
Suppose $\Hphi$, $x,y>0$ and $s=x+y$. Then
\begin{align}
S[J_{x,y}]&=\log\XB{y}{x}+\beta\delta\,x\,\EE[J_{x,y}]-\EE\big[\kappa_{y}(J_{x,y})\big]\label{eq:ent-J}\\
&=\log\frac{\phi_{1}^{\,x+y-1}\,\BR(x,y)}{(\phi_{1}-\phi_{2})^{y}\,\GR(y)}+\beta\delta\,x\sum_{i\geq0}\big(\nu(x+i)-\nu(x+y+i)\big)-\EE\big[\kappa_{y}(J_{x,y})\big],\label{eq:ent-J-beta}\\
S[L_{x,y}]&=\log\psi_{x,y}+\beta\delta\,x\,\EE[L_{x,y}]-\EE\big[\lambda_{s}(L_{x,y})\big],\label{eq:ent-L}\\
\EE[L_{x,y}]&=\sum_{i\geq0}\big(\varrho(x+i)-\varrho(1-x+i)+\nu(x+i)-\nu(y+i)\big),\label{eq:mean-L}\\
\mathrm{Var}[L_{x,y}]&=\sum_{i\geq0}\big(\varrho(x+i)(1-\varrho(x+i))+\varrho(1-x+i)(1-\varrho(1-x+i))+\varpi(x+i)+\varpi(y+i)\big),\label{eq:var-L}\\
\frac{\partial}{\partial x}S[J_{x,y}]&=-(\beta\delta)^{2}\,x\,\mathrm{Var}[J_{x,y}]+\beta\delta\,\mathrm{Cov}\big(J_{x,y},\kappa_{y}(J_{x,y})\big),\label{eq:dent-J}
\end{align}
and $x\mapsto S[J_{x,y}]$ is strictly decreasing if $0<y\leq1$.
\end{theorem}
{\it Proof.}
By \eqref{eq:J-law-q}, $\log\PP(J=j)=-\log\XB{y}{x}+\kappa_{y}(j)+jx\log\fq$, so
\begin{align*}
S[J]&=-\EE\big[\log\PP(J=j)|_{j=J}\big]\\
&=\log\XB{y}{x}-\EE[\kappa_{y}(J)]-x\log\fq\;\EE[J]\\
&=\log\XB{y}{x}+\beta\delta\,x\,\EE[J]-\EE[\kappa_{y}(J)],
\end{align*}
and \eqref{eq:beta-XB}, \eqref{eq:pair-mean} give \eqref{eq:ent-J-beta}. Similarly, $\log\PP(L=l)=-\log\psi_{x,y}+\lambda_{s}(l)+lx\log\fq$, whence \eqref{eq:ent-L}. At fixed $s$, the normalization $\psi_{x,s-x}=\sum_{l}e^{\lambda_{s}(l)}\fq^{lx}$ can be differentiated term by term, and \eqref{eq:psi-xy} gives
\begin{align*}
\log\fq\;\EE[L]&=\frac{\partial}{\partial x}\log\psi_{x,s-x}\\
&=\sum_{i\geq0}\frac{\partial}{\partial x}\Big(\log(1+\fq^{x+i})+\log(1+\fq^{1-x+i})-\log(1-\fq^{x+i})-\log(1-\fq^{s-x+i})\Big)\\
&=\log\fq\sum_{i\geq0}\Big(\varrho(x+i)-\varrho(1-x+i)+\nu(x+i)-\nu(s-x+i)\Big).
\end{align*}
A second differentiation, with $\varrho'(a)=\log\fq\,\varrho(a)(1-\varrho(a))$ and $\nu'(a)=\log\fq\,\varpi(a)$, gives $(\log\fq)^{2}\,\mathrm{Var}[L]$ and \eqref{eq:var-L}. For \eqref{eq:dent-J}, if $g(J)$ and $Jg(J)$ are integrable, differentiating $\EE[g(J_{x,y})]=\XB{y}{x}^{-1}\sum_{j}g(j)e^{\kappa_{y}(j)}\fq^{jx}$ gives
\begin{align*}
\frac{\partial}{\partial x}\EE[g(J)]&=\log\fq\,\big(\EE[J\,g(J)]-\EE[J]\,\EE[g(J)]\big)=-\beta\delta\,\mathrm{Cov}(J,g(J)),
\end{align*}
and this is applied to $g(j)=j$ and to $g=\kappa_{y}$, with $\frac{\partial}{\partial x}\log\XB{y}{x}=-\beta\delta\,\EE[J]$:
\begin{align*}
\frac{\partial}{\partial x}S[J]&=-\beta\delta\,\EE[J]+\beta\delta\,\EE[J]+\beta\delta\,x\,\big(-\beta\delta\,\mathrm{Var}[J]\big)+\beta\delta\,\mathrm{Cov}(J,\kappa_{y}(J)).
\end{align*}
Finally, $\kappa_{y}(j+1)-\kappa_{y}(j)=\log\frac{1-\fq^{y+j}}{1-\fq^{1+j}}\leq0$ if $y\leq1$; then $\mathrm{Cov}(J,\kappa_{y}(J))\leq0$, and $\mathrm{Var}[J]>0$. \hfill\(\Box\)

Formula \eqref{eq:mean-L} is striking: the index of the beta law of the second kind has the mean and the variance of a superposition of two Bose gases and two Fermi gases with infinitely many levels. The theta factors $(-\fq^{x},-\fq^{1-x};\fq)_{\infty}$ of $\psi_{x,y}$ are the fermionic partition functions, and the factors $(\fq^{x},\fq^{y};\fq)_{\infty}^{-1}$ the bosonic ones.

\begin{theorem}[Relative entropy and variational principle]\label{thm:bregman}
Suppose $\Hphi$, $x,x',y,y'>0$, and write $D(P\|Q)=\sum P\log(P/Q)$. Then
\begin{align}
D\big(\mu^{(1)}_{x,y}\,\big\|\,\mu^{(1)}_{x',y}\big)&=\log\frac{\BR(x',y)}{\BR(x,y)}-(x'-x)\,\frac{\partial}{\partial x}\log\BR(x,y)\nn\\
&=(\beta\delta)^{2}\int_{x}^{x'}(x'-v)\,\mathrm{Var}[J_{v,y}]\,dv,\label{eq:breg1}\\
D\big(\mu^{(2)}_{x,y}\,\big\|\,\mu^{(2)}_{x',y'}\big)&=\log\frac{\BB(x',y')}{\BB(x,y)}-(x'-x)\,\frac{\partial}{\partial u}\log\BB(x+u,y-u)\Big|_{u=0}\nn\\
&=(\beta\delta)^{2}\int_{x}^{x'}(x'-v)\,\mathrm{Var}[L_{v,x+y-v}]\,dv,\qquad x'+y'=x+y .\label{eq:breg2}
\end{align}
Moreover, for every law $P$ on $\mathbb{N}\cup\{0\}$ with mean $\sum_{j}jP(j)=\EE[J_{x,y}]$,
\begin{align}
S[P]+\sum_{j\geq0}P(j)\,\kappa_{y}(j)&\leq S[J_{x,y}]+\EE[\kappa_{y}(J_{x,y})]=\log\XB{y}{x}+\beta\delta\,x\,\EE[J_{x,y}],\label{eq:maxent}
\end{align}
with equality if and only if $P$ is the law of $J_{x,y}$.
\end{theorem}
{\it Proof.}
Put $F(x)=\log\XB{y}{x}$. The two laws $\mu^{(1)}_{x,y}$ and $\mu^{(1)}_{x',y}$ are carried by the same nodes, and
\begin{align*}
D\big(\mu^{(1)}_{x,y}\|\mu^{(1)}_{x',y}\big)&=\EE\Big[\log\frac{\PP(J_{x,y}=j)}{\PP(J_{x',y}=j)}\Big|_{j=J_{x,y}}\Big]\\
&=F(x')-F(x)+(x-x')\log\fq\;\EE[J_{x,y}]\\
&=F(x')-F(x)-(x'-x)\,F'(x),
\end{align*}
since $F'(x)=\log\fq\,\EE[J_{x,y}]$. By \eqref{eq:beta-XB}, $\log\BR(x,y)=F(x)-x\log\phi_{1}+\text{constant}$, and the terms affine in $x$ disappear from the combination, whence the first form of \eqref{eq:breg1}. Taylor's formula with integral remainder and $F''(v)=(\beta\delta)^{2}\mathrm{Var}[J_{v,y}]$ give the second. The proof of \eqref{eq:breg2} is identical, with $\log\psi_{x,s-x}$ in place of $F$: at fixed $s=x+y$, \eqref{eq:beta2-series} shows that $\log\BB(x,s-x)-\log\psi_{x,s-x}$ is affine in $x$. Finally, for $Q$ the law of $J_{x,y}$ and $\EE_{P}[j]=\EE[J_{x,y}]$,
\begin{align*}
0\leq D(P\|Q)&=-S[P]-\sum_{j}P(j)\,\log Q(j)\\
&=-S[P]-\sum_{j}P(j)\big(-F(x)+\kappa_{y}(j)-\beta\delta\,xj\big)\\
&=-S[P]-\sum_{j}P(j)\,\kappa_{y}(j)+F(x)+\beta\delta\,x\,\EE[J_{x,y}],
\end{align*}
with equality if and only if $P=Q$; \eqref{eq:ent-J} identifies the upper bound. \hfill\(\Box\)

The deformed beta function is thus a thermodynamic potential in the sense of Jaynes \cite{Jaynes1957}: its logarithmic convexity \cite{PI} measures the informational distance between two chemical potentials, and the gauge $\phi_{1}^{1-x}$ does not contribute.

\begin{theorem}[Fisher information and estimation bounds]\label{thm:fisher}
Suppose $\Hphi$ and $x,y>0$. The Fisher information on $x$ carried by one observation with law $\mu^{(1)}_{x,y}$ ($y$ fixed), respectively $\mu^{(2)}_{x,s-x}$ ($s=x+y$ fixed), is
\begin{align}
\mathcal{I}^{(1)}(x,y)&=(\beta\delta)^{2}\,\mathrm{Var}[J_{x,y}]=\frac{\partial^{2}}{\partial x^{2}}\log\BR(x,y),\label{eq:fisher1}\\
\mathcal{I}^{(2)}(x,y)&=(\beta\delta)^{2}\,\mathrm{Var}[L_{x,y}]=\frac{\partial^{2}}{\partial u^{2}}\log\BB(x+u,y-u)\Big|_{u=0},\label{eq:fisher2}\\
\mathcal{I}^{(2)}(x,y)-\mathcal{I}^{(1)}(x,y)&=(\beta\delta)^{2}\sum_{i\geq0}\Big(\varrho(x+i)(1-\varrho(x+i))+\varrho(1-x+i)(1-\varrho(1-x+i))\nn\\
&\qquad\qquad\qquad+\varpi(y+i)+\varpi(x+y+i)\Big)>0,\label{eq:fisher3}
\end{align}
and every unbiased estimator $\widehat{x}(J)$ of $x$ with finite variance satisfies $\mathrm{Var}[\widehat{x}(J)]\geq1/\mathcal{I}^{(1)}(x,y)$. For the Bose gas with $n$ levels, observing all the occupations brings no more information on $x$ than observing $J$.
\end{theorem}
{\it Proof.}
The score is $\frac{\partial}{\partial x}\log\PP(J_{x,y}=j)=\log\fq\,(j-\EE[J_{x,y}])$, with variance $(\log\fq)^{2}\mathrm{Var}[J_{x,y}]$, and \eqref{eq:J-dlog} gives \eqref{eq:fisher1}. For the second kind, the score is $\log\fq\,(l-\EE[L_{x,y}])$, and the second derivative of $\log\BB(x,s-x)$ is that of $\log\psi_{x,s-x}$. The difference \eqref{eq:fisher3} is that of \eqref{eq:var-L} and \eqref{eq:pair-var}. The bound is that of Cram\'er and Rao: differentiating $\EE[\widehat{x}(J_{x,y})]=x$,
\begin{align*}
1&=\log\fq\;\mathrm{Cov}\big(\widehat{x}(J),J\big),\\
1&\leq(\log\fq)^{2}\,\mathrm{Var}[\widehat{x}(J)]\,\mathrm{Var}[J]=\mathrm{Var}[\widehat{x}(J)]\;\mathcal{I}^{(1)}(x,y).
\end{align*}
For the gas, $\log\PP(\eta=f)=-\log\XB{n}{x}+\log\fq\,(x\sum_{i}f_{i}+\sum_{i}if_{i})$ has the same score as derivative in $x$. \hfill\(\Box\)

\begin{theorem}[Entropy at the condensation threshold]\label{thm:ent-cond}
Suppose $\Hphi$ and $y>0$. Then
\begin{align}
S[J_{x,y}]&=\log\frac{1}{\beta\delta\,x}+1+o(1),\qquad x\to0^{+},\label{eq:ent-cond}\\
S[J_{x,1}]&=-\log(1-\fq^{x})+\beta\delta\,x\,\nu(x)=\frac{h(\fq^{x})}{1-\fq^{x}},\qquad x>0,\label{eq:ent-geo}\\
\lim_{x\to+\infty}S[J_{x,y}]&=0 .\label{eq:ent-inf}
\end{align}
\end{theorem}
{\it Proof.}
By \eqref{eq:ent-J}, three terms must be studied. As $x\to0^{+}$, $1-\fq^{x}=\beta\delta\,x\,(1+o(1))$ and
\begin{align*}
\log\XB{y}{x}&=-\log(1-\fq^{x})+\log\frac{(\fq^{x+y};\fq)_{\infty}}{(\fq^{x+1};\fq)_{\infty}}=-\log(\beta\delta\,x)+\log\frac{(\fq^{y};\fq)_{\infty}}{(\fq;\fq)_{\infty}}+o(1),\\
\beta\delta\,x\,\EE[J_{x,y}]&=\beta\delta\,x\,\Big(\nu(x)+\sum_{i\geq1}\nu(x+i)-\sum_{i\geq0}\nu(x+y+i)\Big)=\beta\delta\,x\,\nu(x)+O(x)=1+o(1).
\end{align*}
The function $\kappa_{y}$ is bounded on $\mathbb{N}\cup\{0\}$ and $\kappa_{y}(j)\to\log\frac{(\fq^{y};\fq)_{\infty}}{(\fq;\fq)_{\infty}}$ as $j\to\infty$, while $J_{x,y}\to\infty$ in probability by \eqref{eq:cond-exp}; hence $\EE[\kappa_{y}(J_{x,y})]\to\log\frac{(\fq^{y};\fq)_{\infty}}{(\fq;\fq)_{\infty}}$, which compensates the constant of the first term. For $y=1$, $\kappa_{1}=0$, and, with $u=\fq^{x}$,
\begin{align*}
S[J_{x,1}]&=-\log(1-u)-\frac{u\log u}{1-u}=\frac{-(1-u)\log(1-u)-u\log u}{1-u} .
\end{align*}
As $x\to\infty$, $\XB{y}{x}\to1$, $x\,\EE[J_{x,y}]\to0$ and $\EE[|\kappa_{y}(J_{x,y})|]\leq\sup|\kappa_{y}|\,\PP(J_{x,y}\geq1)\to0$. \hfill\(\Box\)

At the condensation threshold, the entropy of the number of bosons therefore diverges like $\log(1/x)$ with a universal constant, independent of the number $y$ of levels: only the ground level matters.

\begin{theorem}[Conditional entropies of the two gases]\label{thm:cond-ent}
Suppose $\Hphi$, $x,y>0$, $n\in\mathbb{N}$, $0\leq k\leq n$ and $m\in\mathbb{N}\cup\{0\}$, and put
\begin{align}
\iota_{n,k}&:=\sum_{r=1}^{k}\big(r\,\nu(r)-(n-k+r)\,\nu(n-k+r)\big)=\frac{1}{\phi_{1}-\phi_{2}}\sum_{r=1}^{k}\Big(\frac{r\,\phi_{2}^{r}}{\pn{r}}-\frac{(n-k+r)\,\phi_{2}^{\,n-k+r}}{\pn{n-k+r}}\Big).\label{eq:def-iota}
\end{align}
Then, $\xi$ being the Fermi gas of Theorem~\ref{thm:FD-urn} and $\eta$ the Bose gas of Theorem~\ref{thm:BE-super},
\begin{align}
\EE[\mathrm{inv}(\xi)\,|\,k_{n}=k]&=\iota_{n,k},\qquad \EE\Big[\sum_{i=0}^{n-1}i\,\eta_{i}\,\Big|\,M_{n}=m\Big]=\iota_{n+m-1,m},\label{eq:mean-inv}\\
S[\xi\,|\,k_{n}=k]&=\log\qbin{n}{k}+\beta\delta\,\iota_{n,k}=\log\Rbin{n}{k}-k(n-k)\log\phi_{1}+\beta\delta\,\iota_{n,k},\label{eq:cent-F}\\
S[\eta\,|\,M_{n}=m]&=\log\qbin{n+m-1}{m}+\beta\delta\,\iota_{n+m-1,m},\label{eq:cent-B}\\
S[\xi]&=S[k_{n}]+\sum_{k=0}^{n}\pi_{n;x,y}(k)\Big(\log\qbin{n}{k}+\beta\delta\,\iota_{n,k}\Big),\label{eq:chain-F}\\
S[\eta]&=S[M_{n}]+\sum_{m\geq0}\PP(M_{n}=m)\Big(\log\qbin{n+m-1}{m}+\beta\delta\,\iota_{n+m-1,m}\Big),\label{eq:chain-B}\\
S[\xi]&=\sum_{i=0}^{n-1}\EE\Big[h\Big(\phi_{2}^{\,y+i-k_{i}}\,\frac{\pn{x+k_{i}}}{\pn{x+y+i}}\Big)\Big],\qquad h(p):=-p\log p-(1-p)\log(1-p).\label{eq:chain-level}
\end{align}
Moreover, $S[\xi\,|\,k_{n}=k]\leq\log\binom{n}{k}$ and $S[\eta\,|\,M_{n}=m]\leq\log\binom{n+m-1}{m}$, with equality in the limit $\fq\to1^{-}$.
\end{theorem}
{\it Proof.}
Since $\sum_{e:\sum_{i}e_{i}=k}\fq^{\mathrm{inv}(e)}=\qbins{n}{k}$ and $\PP(\xi=e|k_{n}=k)=\fq^{\mathrm{inv}(e)}/\qbins{n}{k}$, the mean of $\mathrm{inv}$ is a logarithmic derivative:
\begin{align*}
\EE[\mathrm{inv}(\xi)|k_{n}=k]&=\fq\,\frac{d}{d\fq}\log\qbin{n}{k}\\
&=\sum_{r=1}^{k}\fq\,\frac{d}{d\fq}\Big(\log(1-\fq^{n-k+r})-\log(1-\fq^{r})\Big)\\
&=\sum_{r=1}^{k}\Big(-\frac{(n-k+r)\,\fq^{n-k+r}}{1-\fq^{n-k+r}}+\frac{r\,\fq^{r}}{1-\fq^{r}}\Big)=\iota_{n,k},
\end{align*}
and $\nu(r)=\phi_{2}^{r}/((\phi_{1}-\phi_{2})\pn{r})$ gives the second form of \eqref{eq:def-iota}. For bosons, the generating function is $\ZB{n}{m}=\qbins{n+m-1}{m}$, and the same computation applies with $(n,k)$ replaced by $(n+m-1,m)$. The conditional entropies are
\begin{align*}
S[\xi|k_{n}=k]&=\EE\Big[\log\qbin{n}{k}-\mathrm{inv}(\xi)\log\fq\,\Big|\,k_{n}=k\Big]=\log\qbin{n}{k}+\beta\delta\,\iota_{n,k},
\end{align*}
and similarly for $\eta$. Since $k_{n}$ is a function of $\xi$, the chain rule $S[\xi]=S[k_{n}]+S[\xi|k_{n}]$ gives \eqref{eq:chain-F}, and likewise \eqref{eq:chain-B}. The chain rule applied level by level gives $S[\xi]=\sum_{i}S[\xi_{i}|\xi_{0},\ldots,\xi_{i-1}]$, and \eqref{eq:FD-fill} gives \eqref{eq:chain-level}. The upper bounds express that the entropy of a law on a finite set is at most the logarithm of its cardinality; Corollary~\ref{cor:uniform} gives the limiting case. \hfill\(\Box\)

The conditional entropy \eqref{eq:cent-F} depends neither on $x$ nor on $y$. It consists of a combinatorial term, the logarithm of a deformed binomial coefficient, and an energetic term, $\beta\delta$ times the mean excitation energy above the ground state with $k$ particles.

We now measure what the gas reveals of its fugacity. For $X>0$, put
\begin{align}
\mathfrak{e}(X)&:=-\log(\fq^{X};\fq)_{\infty}+\beta\delta\,X\sum_{i\geq0}\nu(X+i)+(\fq^{X};\fq)_{\infty}\sum_{j\geq0}\frac{\fq^{jX}}{(\fq;\fq)_{j}}\,\log(\fq;\fq)_{j},\label{eq:def-eX}
\end{align}
the entropy of the deformed Euler law $j\mapsto(\fq^{X};\fq)_{\infty}\fq^{jX}/(\fq;\fq)_{j}$.

\begin{theorem}[Entropies of the fugacity-particle pair]\label{thm:pair-ent}
Suppose $\Hphi$, $x,y>0$, and let $(J,K)$ have law \eqref{eq:pair-law}. Then
\begin{align}
S[J,K]&=\log\Zp(x,y)+\beta\delta\,\big(x\,\EE[J]+y\,\EE[K]+\EE[J]\,\EE[K]+\mathrm{Cov}(J,K)\big)+\EE\big[\log(\fq;\fq)_{J}(\fq;\fq)_{K}\big],\label{eq:pair-S}\\
S[J\,|\,K]&=\EE\big[\mathfrak{e}(x+K)\big]>0,\qquad S[K\,|\,J]=\EE\big[\mathfrak{e}(y+J)\big]>0,\label{eq:pair-condS}\\
I(J;K)&=\log(\fq^{x+y};\fq)_{\infty}-\beta\delta\,\EE[JK]-\EE\big[\log(\fq^{y};\fq)_{J}\big]-\EE\big[\log(\fq^{x};\fq)_{K}\big]>0,\label{eq:pair-I}\\
S[J\,|\,\mathcal{F}_{n}]&\underset{n\to\infty}{\longrightarrow}S[J\,|\,K],\qquad I(J;\xi)=I(J;k_{n})\underset{n\to\infty}{\longrightarrow}I(J;K),\label{eq:residual}
\end{align}
where $\xi$, $k_{n}$, $\mathcal{F}_{n}$ and $J$ are those of Theorem~\ref{thm:martingale}.
\end{theorem}
{\it Proof.}
The logarithm of \eqref{eq:pair-law} is $-\log\Zp-\beta\delta(jx+ky+jk)-\log(\fq;\fq)_{j}-\log(\fq;\fq)_{k}$; taking minus the expectation, with $\EE[JK]=\EE[J]\EE[K]+\mathrm{Cov}(J,K)$, one gets \eqref{eq:pair-S}. By \eqref{eq:pair-cond}, given $K=k$, $J$ has the Euler law with parameter $X=x+k$, of mean $\sum_{i}\nu(X+i)$, and
\begin{align*}
S[J|K=k]&=-\log(\fq^{X};\fq)_{\infty}+\beta\delta\,X\,\EE[J|K=k]+\EE\big[\log(\fq;\fq)_{J}|K=k\big]=\mathfrak{e}(x+k),
\end{align*}
strictly positive since the law charges several integers. For the mutual information, \eqref{eq:J-law-q} for the parameters $(x,y)$ and $(y,x)$ gives
\begin{align*}
\frac{\PP(J=j,K=k)}{\PP(J=j)\,\PP(K=k)}&=\frac{(\fq^{x},\fq^{y};\fq)_{\infty}}{(\fq^{x+y};\fq)_{\infty}}\cdot\frac{(\fq^{x+y};\fq)_{\infty}^{2}}{(\fq^{x},\fq^{y};\fq)_{\infty}}\cdot\frac{\fq^{jx+ky+jk}}{(\fq;\fq)_{j}(\fq;\fq)_{k}}\cdot\frac{(\fq;\fq)_{j}(\fq;\fq)_{k}}{(\fq^{y};\fq)_{j}\,\fq^{jx}\,(\fq^{x};\fq)_{k}\,\fq^{ky}}\\
&=\frac{(\fq^{x+y};\fq)_{\infty}\,\fq^{jk}}{(\fq^{y};\fq)_{j}\,(\fq^{x};\fq)_{k}},
\end{align*}
and the expectation of the logarithm is \eqref{eq:pair-I}; it is strictly positive because $\mathrm{Cov}(J,K)\neq0$ excludes independence. Finally, by \eqref{eq:post-J}, the law of $J$ given $\mathcal{F}_{n}$ depends only on $k_{n}$, so $I(J;\xi)=I(J;k_{n})$, and since $\mathcal{F}_{n}\subset\mathcal{F}_{\infty}$ and the law of $J$ given $\mathcal{F}_{\infty}$ is that given $K_{\infty}$ by \eqref{eq:post-inf}, $I(J;k_{n})\leq I(J;K_{\infty})$. Conversely, $I(J;k_{n})=D(\PP_{(J,k_{n})}\|\PP_{J}\otimes\PP_{k_{n}})$, $(J,k_{n})\to(J,K_{\infty})$ in law, and relative entropy is lower semicontinuous: $\liminf_{n}I(J;k_{n})\geq I(J;K_{\infty})$. Since $S[J]<\infty$, one concludes by $S[J|\mathcal{F}_{n}]=S[J]-I(J;k_{n})$. \hfill\(\Box\)

The residual entropy $S[J|K]$ is the information on the fugacity that no observer of the gas can acquire, even by observing all the levels. In the classical P\'olya urn, this quantity has no counterpart: there the observed frequency determines the parameter. Here it is the entropy of a Bose gas with infinitely many levels, whose chemical potential is set by the number of fermions observed.

\subsection{$\mathcal{R}(p,q)-$deformed entropy}\label{subsec:ent-deformed}

The Shannon entropy is minus the derivative at $t=1$ of $t\mapsto\sum_{i}p_{i}^{t}$. Abe \cite{Abe1997} observed that Jackson's derivative similarly gives the Tsallis entropy \cite{Tsallis1988}. The $\mathcal{R}(p,q)-$deformed derivative therefore provides an entropy attached to the structure function. This derivative is the operator \cite{HounkBuk, Mahouton_Kyemba_Rpq_calculs}
\begin{align*}
\partial_{\mathcal{R}(p,q)}&:=\partial_{p,q}\,\frac{p-q}{P-Q}\,\mathcal{R}(P,Q)=\frac{p-q}{p^{P}-q^{Q}}\,\mathcal{R}\big(p^{P},q^{Q}\big)\,\partial_{p,q},\qquad
\partial_{p,q}f(t):=\frac{f(pt)-f(qt)}{(p-q)\,t},
\end{align*}
where $P$ and $Q$ denote here the dilations $Pf(t)=f(pt)$ and $Qf(t)=f(qt)$, with $p^{P}:=pP$ and $q^{Q}:=qQ$. It maps $t^{k}$ to $\mathcal{R}(p^{k},q^{k})\,t^{k-1}$ and annihilates constants. Under $\Hphi$, it reads
\begin{align}
\partial_{\mathcal{R}(p,q)}f(t)&=\frac{f(\phi_{1}t)-f(\phi_{2}t)}{(\phi_{1}-\phi_{2})\,t},\label{eq:def-deriv}
\end{align}
a formula which serves as the definition for every function $f$ defined at $\phi_{1}t$ and $\phi_{2}t$.

\begin{definition}[Deformed entropy and deformed conditional entropy]\label{def:def-entropy}
Suppose $\Hphi$. For a law $P=(p_{i})$ on a countable set, $a>0$ and a joint law $(P_{i}(l)\,p_{i})$ of $(X,Y)$, with $\PP(X=i)=p_{i}$ and $\PP(Y=l|X=i)=P_{i}(l)$, put, whenever these series converge,
\begin{align}
\MM_{a}[P]&:=\sum_{i:\ p_{i}>0}p_{i}^{a},\qquad
\SR[P]:=-\partial_{\mathcal{R}(p,q)}\MM_{t}[P]\Big|_{t=1}=\frac{\MM_{\phi_{2}}[P]-\MM_{\phi_{1}}[P]}{\phi_{1}-\phi_{2}},\label{eq:def-SR}\\
\SR[Y|X]&:=\sum_{i}p_{i}^{\phi_{2}}\,\SR[Y|X=i],\qquad \sigma_{\mathcal{R}(p,q)}(u):=\frac{u^{\phi_{2}}-u^{\phi_{1}}}{\phi_{1}-\phi_{2}},\quad 0\leq u\leq1 .\label{eq:def-SRc}
\end{align}
\end{definition}

\begin{theorem}[Properties of the deformed entropy]\label{thm:SR}
Suppose $\Hphi$, $W\in\mathbb{N}$, and let $X,Y$ be two discrete variables with finite sums $\MM_{\phi_{1}},\MM_{\phi_{2}}$. Then
\begin{align}
\SR[X]&\geq0,\qquad\text{with equality if and only if $X$ is constant,}\label{eq:SR-pos}\\
\SR[X,Y]&=\SR[Y|X]+\sum_{i}\MM_{\phi_{1}}[Y|X=i]\;\sigma_{\mathcal{R}(p,q)}(p_{i}),\label{eq:SR-chain}\\
\SR[X,Y]&=\MM_{\phi_{1}}[Y]\,\SR[X]+\MM_{\phi_{2}}[X]\,\SR[Y]\qquad\text{if $X$ and $Y$ are independent,}\label{eq:SR-add}\\
\SR\big[\tfrac1W,\ldots,\tfrac1W\big]&=\frac{W^{1-\phi_{2}}-W^{1-\phi_{1}}}{\phi_{1}-\phi_{2}},\label{eq:SR-unif}\\
\SR[X]&=\frac{\MM_{\phi_{2}}[X]-1}{1-\phi_{2}}\quad(\phi_{1}=1),\qquad \lim_{\phi_{1},\phi_{2}\to1}\SR[X]=S[X],\label{eq:SR-lim}
\end{align}
the limit being taken for a fixed law of $X$ with finite support. Moreover, $P\mapsto\SR[P]$ is concave if $\phi_{2}\leq1\leq\phi_{1}$.
\end{theorem}
{\it Proof.}
For $0<u<1$ and $\phi_{1}>\phi_{2}>0$, $u^{\phi_{1}}<u^{\phi_{2}}$, so $\sigma_{\mathcal{R}(p,q)}(u)>0$, while $\sigma_{\mathcal{R}(p,q)}(0)=\sigma_{\mathcal{R}(p,q)}(1)=0$; since $\SR[X]=\sum_{i}\sigma_{\mathcal{R}(p,q)}(p_{i})$, \eqref{eq:SR-pos} follows. For \eqref{eq:SR-chain},
\begin{align*}
(\phi_{1}-\phi_{2})\,\SR[X,Y]&=\sum_{i,l}\Big(\big(p_{i}P_{i}(l)\big)^{\phi_{2}}-\big(p_{i}P_{i}(l)\big)^{\phi_{1}}\Big)\\
&=\sum_{i}\Big(p_{i}^{\phi_{2}}\,\MM_{\phi_{2}}[Y|X=i]-p_{i}^{\phi_{1}}\,\MM_{\phi_{1}}[Y|X=i]\Big)\\
&=\sum_{i}p_{i}^{\phi_{2}}\Big(\MM_{\phi_{2}}[Y|X=i]-\MM_{\phi_{1}}[Y|X=i]\Big)\\
&\qquad+\sum_{i}\big(p_{i}^{\phi_{2}}-p_{i}^{\phi_{1}}\big)\,\MM_{\phi_{1}}[Y|X=i],
\end{align*}
and one divides by $\phi_{1}-\phi_{2}$. If $X$ and $Y$ are independent, $\MM_{a}[Y|X=i]=\MM_{a}[Y]$, $\SR[Y|X]=\MM_{\phi_{2}}[X]\,\SR[Y]$, and \eqref{eq:SR-chain} becomes \eqref{eq:SR-add}. Relation \eqref{eq:SR-unif} comes from $\MM_{a}=W\cdot W^{-a}$. For $\phi_{1}=1$, $\MM_{1}[X]=1$. For the limit, with $p_{i}^{a}=p_{i}\,e^{(a-1)\log p_{i}}$ and the mean value theorem,
\begin{align*}
\sigma_{\mathcal{R}(p,q)}(p_{i})&=-\frac{p_{i}^{\phi_{1}}-p_{i}^{\phi_{2}}}{\phi_{1}-\phi_{2}}=-p_{i}^{a_{i}}\log p_{i},\qquad \phi_{2}<a_{i}<\phi_{1},
\end{align*}
which tends to $-p_{i}\log p_{i}$. Finally, $u\mapsto u^{\phi_{2}}$ is concave if $\phi_{2}\leq1$ and $u\mapsto-u^{\phi_{1}}$ is concave if $\phi_{1}\geq1$. \hfill\(\Box\)

Compared with the addition formula $\pn{a+b}=\phi_{1}^{b}\,\pn{a}+\phi_{2}^{a}\,\pn{b}$, rule \eqref{eq:SR-add} has exactly the same form, with $\phi_{1}^{b}$ replaced by $\MM_{\phi_{1}}[Y]$ and $\phi_{2}^{a}$ by $\MM_{\phi_{2}}[X]$: the deformed entropy composes like the deformed numbers. As a function of two indices, $\SR$ is the entropy of Borges and Roditi \cite{BorgesRoditi1998}, whose indices are here the two deformation functions. For the gases it can be computed in closed form, because raising a Boltzmann weight to the power $a$ amounts to replacing $\beta$ by $a\beta$.

\begin{theorem}[Deformed entropy of several independent systems]\label{thm:SR-multi}
Suppose $\Hphi$, $n\in\mathbb{N}$, and let $X_{0},X_{1},\ldots,X_{n-1}$ be independent discrete variables with finite sums $\MM_{\phi_{1}},\MM_{\phi_{2}}$. Then
\begin{align}
\SR[X_{0},X_{1},\ldots,X_{n-1}]&=\sum_{i=0}^{n-1}\Big(\prod_{l<i}\MM_{\phi_{2}}[X_{l}]\Big)\,\SR[X_{i}]\,\Big(\prod_{l>i}\MM_{\phi_{1}}[X_{l}]\Big),\label{eq:SR-coproduct}\\
\SR[X_{0},X_{1},\ldots,X_{n-1}]&=\SR[X_{0}]\;\frac{M_{1}^{\,n}-M_{2}^{\,n}}{M_{1}-M_{2}},\qquad M_{a}:=\MM_{\phi_{a}}[X_{0}],\label{eq:SR-number}
\end{align}
relation \eqref{eq:SR-number} assuming the $X_{i}$ identically distributed and not constant.
\end{theorem}
{\it Proof.}
The sums $\MM_{a}$ are multiplicative. With $u_{i}=\MM_{\phi_{2}}[X_{i}]$ and $v_{i}=\MM_{\phi_{1}}[X_{i}]$, one has the telescoping sum
\begin{align*}
\prod_{i=0}^{n-1}u_{i}-\prod_{i=0}^{n-1}v_{i}&=\sum_{i=0}^{n-1}\Big(\prod_{l\leq i}u_{l}\prod_{l>i}v_{l}-\prod_{l<i}u_{l}\prod_{l\geq i}v_{l}\Big)\\
&=\sum_{i=0}^{n-1}\Big(\prod_{l<i}u_{l}\Big)\,(u_{i}-v_{i})\,\Big(\prod_{l>i}v_{l}\Big),
\end{align*}
and division by $\phi_{1}-\phi_{2}$ gives \eqref{eq:SR-coproduct}. If the laws are equal, $\sum_{i=0}^{n-1}M_{2}^{i}M_{1}^{n-1-i}=\frac{M_{1}^{n}-M_{2}^{n}}{M_{1}-M_{2}}$, with $M_{2}-M_{1}=(\phi_{1}-\phi_{2})\SR[X_{0}]\neq0$ by \eqref{eq:SR-pos}. \hfill\(\Box\)

Formula \eqref{eq:SR-coproduct} has the form of a deformed coproduct: the entropy of each subsystem is multiplied, on the left and on the right, by two different factors. And \eqref{eq:SR-number} says that $n$ copies of a system have as deformed entropy the deformed number of $n$, built on the two functions $M_{1}$ and $M_{2}$.

\begin{theorem}[Deformed entropies of the two gases]\label{thm:SR-gas}
Suppose $\Hphi$, $a>0$, $x,\zeta>0$, $n\in\mathbb{N}$, $0\leq k\leq n$ and $j\in\mathbb{N}\cup\{0\}$. For the Bose gas of Proposition~\ref{prop:BE-FD}(i) and the Fermi gas of Proposition~\ref{prop:BE-FD}(ii),
\begin{align}
\MM_{a}[\eta]&=\prod_{i=0}^{n-1}\frac{(1-\fq^{x+i})^{a}}{1-\fq^{a(x+i)}}=(\phi_{1}-\phi_{2})^{n(a-1)}\prod_{i=0}^{n-1}\frac{\pn{x+i}^{a}}{\pn{a(x+i)}},\label{eq:MB}\\
\MM_{a}[\xi]&=\prod_{i=0}^{n-1}\frac{\phi_{1}^{ai}+\zeta^{a}\phi_{2}^{ai}}{(\phi_{1}^{i}+\zeta\phi_{2}^{i})^{a}},\label{eq:MF}\\
\MM_{a}[\xi\,|\,N=k]&=\qbin{n}{k}^{-a}\Bigg[\begin{array}{c}n\\k\end{array}\Bigg]_{\fq^{a}}=\prod_{r=1}^{k}\frac{\pn{a(n-k+r)}}{\pn{ar}}\Big(\frac{\pn{r}}{\pn{n-k+r}}\Big)^{a}\nn\\
&=:\mathfrak{m}_{a}(n,k),\label{eq:MFc}\\
\MM_{a}[\eta\,|\,J=j]&=\mathfrak{m}_{a}(n+j-1,j),\label{eq:MBc}
\end{align}
and the deformed entropies are
\begin{align}
\SR[\eta]&=\frac{1}{\phi_{1}-\phi_{2}}\Bigg((\phi_{1}-\phi_{2})^{n(\phi_{2}-1)}\prod_{i=0}^{n-1}\frac{\pn{x+i}^{\phi_{2}}}{\pn{\phi_{2}(x+i)}}\nn\\
&\qquad\qquad\qquad-(\phi_{1}-\phi_{2})^{n(\phi_{1}-1)}\prod_{i=0}^{n-1}\frac{\pn{x+i}^{\phi_{1}}}{\pn{\phi_{1}(x+i)}}\Bigg),\label{eq:SRB}\\
\SR[\xi\,|\,N=k]&=\frac{\mathfrak{m}_{\phi_{2}}(n,k)-\mathfrak{m}_{\phi_{1}}(n,k)}{\phi_{1}-\phi_{2}},\nn\\
\SR[\eta\,|\,J=j]&=\frac{\mathfrak{m}_{\phi_{2}}(n+j-1,j)-\mathfrak{m}_{\phi_{1}}(n+j-1,j)}{\phi_{1}-\phi_{2}} .\label{eq:SRc}
\end{align}
\end{theorem}
{\it Proof.}
The occupations being independent, $\MM_{a}$ is multiplicative, and
\begin{align*}
\MM_{a}[\eta_{i}]&=\sum_{f\geq0}(1-\fq^{x+i})^{a}\,\fq^{a(x+i)f}\\
&=\frac{(1-\fq^{x+i})^{a}}{1-\fq^{a(x+i)}}\\
&=\frac{\phi_{1}^{-a(x+i)}(\phi_{1}^{x+i}-\phi_{2}^{x+i})^{a}}{\phi_{1}^{-a(x+i)}(\phi_{1}^{a(x+i)}-\phi_{2}^{a(x+i)})}\\
&=(\phi_{1}-\phi_{2})^{a-1}\,\frac{\pn{x+i}^{a}}{\pn{a(x+i)}},\\
\MM_{a}[\xi_{i}]&=\Big(\frac{\phi_{1}^{i}}{\phi_{1}^{i}+\zeta\phi_{2}^{i}}\Big)^{a}+\Big(\frac{\zeta\phi_{2}^{i}}{\phi_{1}^{i}+\zeta\phi_{2}^{i}}\Big)^{a}=\frac{\phi_{1}^{ai}+\zeta^{a}\phi_{2}^{ai}}{(\phi_{1}^{i}+\zeta\phi_{2}^{i})^{a}} .
\end{align*}
For the conditional laws, \eqref{eq:FD-uniform} and \eqref{eq:inversions} in base $\fq^{a}$ give
\begin{align*}
\MM_{a}[\xi|N=k]&=\qbin{n}{k}^{-a}\sum_{e:\ \sum_{i}e_{i}=k}\fq^{a\,\mathrm{inv}(e)}\\
&=\qbin{n}{k}^{-a}\Bigg[\begin{array}{c}n\\k\end{array}\Bigg]_{\fq^{a}}\\
&=\prod_{r=1}^{k}\frac{1-\fq^{a(n-k+r)}}{1-\fq^{ar}}\Big(\frac{1-\fq^{r}}{1-\fq^{n-k+r}}\Big)^{a}\\
&=\prod_{r=1}^{k}\frac{\phi_{1}^{-a(n-k+r)}\,\pn{a(n-k+r)}}{\phi_{1}^{-ar}\,\pn{ar}}\cdot\frac{\phi_{1}^{-ar}\,\pn{r}^{a}}{\phi_{1}^{-a(n-k+r)}\,\pn{n-k+r}^{a}},
\end{align*}
where the powers of $\phi_{1}$ cancel. For bosons, $\ZB{n}{j}=\qbins{n+j-1}{j}$ replaces $\qbins{n}{k}$. The entropies follow from \eqref{eq:def-SR}. \hfill\(\Box\)

\begin{theorem}[Deformed entropy of the beta laws]\label{thm:SR-beta}
Suppose $\Hphi$, $x,y>0$ and $a>0$. Then
\begin{align}
\MM_{a}[J_{x,y}]&=\XB{y}{x}^{-a}\sum_{j\geq0}\Big(\frac{(\fq^{y};\fq)_{j}}{(\fq;\fq)_{j}}\Big)^{a}\,\fq^{ajx},\label{eq:MJ}\\
\SR[J_{x,y}]&=\frac{1}{\phi_{1}-\phi_{2}}\sum_{j\geq0}\Big(\PP(J_{x,y}=j)^{\phi_{2}}-\PP(J_{x,y}=j)^{\phi_{1}}\Big),\label{eq:SJ}\\
\MM_{2}[J_{x,y}]&=\XB{y}{x}^{-2}\;{}_{2}\varphi_{1}\big(\fq^{y},\fq^{y};\fq;\fq,\fq^{2x}\big),\label{eq:MJ2}\\
\SR[J_{x,1}]&=\frac{1}{\phi_{1}-\phi_{2}}\Big((\phi_{1}-\phi_{2})^{\phi_{2}-1}\,\frac{\pn{x}^{\phi_{2}}}{\pn{\phi_{2}x}}-(\phi_{1}-\phi_{2})^{\phi_{1}-1}\,\frac{\pn{x}^{\phi_{1}}}{\pn{\phi_{1}x}}\Big),\label{eq:SJ1}
\end{align}
where ${}_{2}\varphi_{1}(b,b';c;\fq,w)=\sum_{j\geq0}\frac{(b;\fq)_{j}(b';\fq)_{j}}{(\fq;\fq)_{j}(c;\fq)_{j}}w^{j}$. The probability that two independent copies of the index coincide is $\MM_{2}[J_{x,y}]$.
\end{theorem}
{\it Proof.}
The first two relations are \eqref{eq:J-law-q} and \eqref{eq:def-SR}; the series converge because $(\fq^{y};\fq)_{j}/(\fq;\fq)_{j}$ is bounded and $\fq^{ax}<1$. For $a=2$, the general term is $\frac{(\fq^{y};\fq)_{j}(\fq^{y};\fq)_{j}}{(\fq;\fq)_{j}(\fq;\fq)_{j}}\fq^{2jx}$, that of ${}_{2}\varphi_{1}$ with $c=\fq$. For $y=1$, $\XB{1}{x}=1/(1-\fq^{x})$ and
\begin{align*}
\MM_{a}[J_{x,1}]&=(1-\fq^{x})^{a}\sum_{j\geq0}\fq^{ajx}=\frac{(1-\fq^{x})^{a}}{1-\fq^{ax}}=(\phi_{1}-\phi_{2})^{a-1}\,\frac{\pn{x}^{a}}{\pn{ax}},
\end{align*}
which is the one-level factor in \eqref{eq:MB}. The equality $\PP(J=J')=\sum_{j}\PP(J=j)^{2}$ concludes. \hfill\(\Box\)

\begin{theorem}[Deformed conditional entropy of the gas with random fugacity]\label{thm:SR-super}
Suppose $\Hphi$, $x,y>0$ and $n\in\mathbb{N}$, and let $\xi$ be the Fermi gas of Theorem~\ref{thm:FD-urn}. Then
\begin{align}
\SR[\xi\,|\,k_{n}]&=\frac{1}{\phi_{1}-\phi_{2}}\sum_{k=0}^{n}\pi_{n;x,y}(k)^{\phi_{2}}\,\big(\mathfrak{m}_{\phi_{2}}(n,k)-\mathfrak{m}_{\phi_{1}}(n,k)\big),\label{eq:SRs1}\\
\SR[\xi]&=\SR[\xi\,|\,k_{n}]+\sum_{k=0}^{n}\mathfrak{m}_{\phi_{1}}(n,k)\;\sigma_{\mathcal{R}(p,q)}\big(\pi_{n;x,y}(k)\big)\label{eq:SRs2}\\
&=\frac{1}{\phi_{1}-\phi_{2}}\sum_{k=0}^{n}\Big(\pi_{n;x,y}(k)^{\phi_{2}}\,\mathfrak{m}_{\phi_{2}}(n,k)-\pi_{n;x,y}(k)^{\phi_{1}}\,\mathfrak{m}_{\phi_{1}}(n,k)\Big),\label{eq:SRs3}\\
\SR[k_{n}]&\leq\frac{(n+1)^{1-\phi_{2}}-(n+1)^{1-\phi_{1}}}{\phi_{1}-\phi_{2}},\qquad \SR[k_{n}\,|\,k_{n+m}=k]=\sum_{j}\sigma_{\mathcal{R}(p,q)}\big(\mathfrak{h}_{n,m;k}(j)\big),\label{eq:SRs4a}
\end{align}
the bound \eqref{eq:SRs4a} assuming $\phi_{2}\leq1\leq\phi_{1}$, and $\mathfrak{h}_{n,m;k}$ denoting the law \eqref{eq:retro}, $m\in\mathbb{N}$, $0\leq k\leq n+m$.
\end{theorem}
{\it Proof.}
The law of $\xi$ given $k_{n}=k$ is \eqref{eq:FD-uniform}, so that $\MM_{a}[\xi|k_{n}=k]=\mathfrak{m}_{a}(n,k)$, and \eqref{eq:SRs1} is definition \eqref{eq:def-SRc}. Since $k_{n}$ is a function of $\xi$, $\SR[\xi]=\SR[k_{n},\xi]$, and \eqref{eq:SR-chain} with $X=k_{n}$, $Y=\xi$ gives \eqref{eq:SRs2}. Expanding $\sigma_{\mathcal{R}(p,q)}$,
\begin{align*}
&\pi^{\phi_{2}}\,\big(\mathfrak{m}_{\phi_{2}}-\mathfrak{m}_{\phi_{1}}\big)+\big(\pi^{\phi_{2}}-\pi^{\phi_{1}}\big)\,\mathfrak{m}_{\phi_{1}}=\pi^{\phi_{2}}\,\mathfrak{m}_{\phi_{2}}-\pi^{\phi_{1}}\,\mathfrak{m}_{\phi_{1}},
\end{align*}
which is \eqref{eq:SRs3}. The equality in \eqref{eq:SRs4a} is definition \eqref{eq:def-SR}. Finally, if $\phi_{2}\leq1\leq\phi_{1}$, $\SR$ is concave and symmetric, hence maximal, among laws on $n+1$ points, at the uniform law, and \eqref{eq:SR-unif} gives the bound. \hfill\(\Box\)

The Shannon entropy depends only on the ratio $\fq$. The deformed entropy depends on the two functions $\phi_{1}$ and $\phi_{2}$ separately: two deformations with the same ratio have the same gas but not the same deformed entropy. Together with the moments of $T$ and $T'$, it is what distinguishes the deformations of a same gauge orbit.

\section{Gauge invariance and particular cases}\label{sec:II-gauge}

\emph{Several usual deformations satisfy $\Hphi$ only up to a factor. We extend the previous results to this framework, making the factor visible through the number $\pn{1}$, and then give the physical parameters of the main deformations.}

Let $c=c(p,q)>0$, meromorphic in $(p,q)$ like $\mathcal{R}(p,q)$, $\phi_{1}$ and $\phi_{2}$. The gauged hypothesis is
\begin{align}
\Hgauge\qquad \mathcal{R}(p^{n},q^{n})&=c\,\frac{\phi_{1}^{n}-\phi_{2}^{n}}{\phi_{1}-\phi_{2}},\qquad n\in\mathbb{N}\cup\{0\},\qquad \pn{a}:=c\,[a]_{\phi},\quad [a]_{\phi}:=\frac{\phi_{1}^{a}-\phi_{2}^{a}}{\phi_{1}-\phi_{2}},\label{eq:II-Hc}
\end{align}
so that $\pn{1}=c$. The integral $\dR t$ is divided by $c$, and, by \cite{PI}, $\GR(z)=c^{z-1}\Gamma_{\phi}(z)$, $\BR=c^{-1}\mathfrak{B}_{\phi}$, $\BB=c^{-1}\mathcal{B}_{\phi}$, the index $\phi$ denoting the objects built on $[a]_{\phi}$.

\begin{theorem}[Gauged Bose-Einstein and Fermi-Dirac statistics]\label{thm:stat-gauge}
Suppose $\Hgauge$. Then
\begin{align}
\BR(x,y)&=\phi_{1}^{1-x-y}\Big(\frac{\phi_{1}-\phi_{2}}{\pn{1}}\Big)^{y}\GR(y)\,\XB{y}{x},\nn\\
\BB(x,n-x)&=\frac{1-\fq}{\pn{1}}\,\phi_{1}^{1-x-\binom{n}{2}}\sum_{l\in\mathbb{Z}}\frac{\fq^{lx}}{\XF{n}{\fq^{l}}},\label{eq:stat-c1}\\
\EE[\eta_{i}]&=\frac{\pn{1}\,\phi_{2}^{x+i}}{(\phi_{1}-\phi_{2})\,\pn{x+i}},\qquad
\mathrm{Var}[\eta_{i}]=\frac{\pn{1}^{2}\,(\phi_{1}\phi_{2})^{x+i}}{(\phi_{1}-\phi_{2})^{2}\,\pn{x+i}^{2}},\label{eq:stat-c2}\\
\frac{\EE\big([\eta_{i}]_{2,\fq}\big)}{\EE\big([\eta_{i}]_{\fq}\big)^{2}}&=\frac{\pn{2}\,\pn{x+i+1}}{\pn{1}\,\pn{x+i+2}},\nn\\
\sum_{i=0}^{n-1}\PP(\eta_{i}\geq1\,|\,J=j)&=\frac{\pn{n}\,\pn{j}}{\pn{1}\,\pn{n+j-1}},\label{eq:stat-c3}\\
S_{\mathrm{B}}&=\log\frac{\pn{1}^{n}\,\phi_{1}^{x+n-1}\,\BR(x,n)}{(\phi_{1}-\phi_{2})^{n}\,\pf{n-1}}+\beta\delta\,\big(x\,\EE[J]+\EE[\mathcal{U}]\big),\label{eq:stat-c4}\\
\EE\big([J_{x+y,y'}]_{\fq}\,\big|\,J_{x,y}+J_{x+y,y'}=m\big)&=\pn{1}^{-1}\,\phi_{2}^{y}\,\phi_{1}^{1-m}\,\frac{\pn{m}\,\pn{y'}}{\pn{y+y'}} .\label{eq:stat-c5}
\end{align}
The conditions are those of Theorems~\ref{thm:partition-beta}, \ref{thm:occupation}, \ref{thm:canonical}, \ref{thm:BE-thermo} and~\ref{thm:BE-share}. The formulas of Subsection~\ref{subsec:hyp-A} are treated in Proposition~\ref{prop:hyp-gauge}. All other formulas of Section~\ref{sec:BE-FD} stated in the definitions, theorems and corollaries are true as they stand under $\Hgauge$, and all probabilities, expectations and entropies appearing there depend only on $\fq$, $x$, $y$, $\zeta$ and $n$, except for the moments of $T$ and $T'$, which also depend on $\phi_{1}$.
\end{theorem}
{\it Proof.}
By \eqref{eq:beta-XB} written for $[\,\cdot\,]_{\phi}$, $\BR=c^{-1}\mathfrak{B}_{\phi}$ and $\Gamma_{\phi}(y)=c^{1-y}\GR(y)$,
\begin{align*}
\BR(x,y)&=c^{-1}\,\phi_{1}^{1-x-y}\,(\phi_{1}-\phi_{2})^{y}\,\Gamma_{\phi}(y)\,\XB{y}{x}\\
&=c^{-1}\,c^{1-y}\,\phi_{1}^{1-x-y}\,(\phi_{1}-\phi_{2})^{y}\,\GR(y)\,\XB{y}{x}\\
&=\phi_{1}^{1-x-y}\Big(\frac{\phi_{1}-\phi_{2}}{c}\Big)^{y}\GR(y)\,\XB{y}{x},
\end{align*}
and $\BB=c^{-1}\mathcal{B}_{\phi}$ gives the second relation of \eqref{eq:stat-c1}. With $[a]_{\phi}=c^{-1}\pn{a}$,
\begin{align*}
\frac{\phi_{2}^{x+i}}{(\phi_{1}-\phi_{2})\,[x+i]_{\phi}}&=\frac{c\,\phi_{2}^{x+i}}{(\phi_{1}-\phi_{2})\,\pn{x+i}},\\
\frac{[2]_{\phi}\,[x+i+1]_{\phi}}{[x+i+2]_{\phi}}&=\frac{c^{-2}\,\pn{2}\,\pn{x+i+1}}{c^{-1}\,\pn{x+i+2}}=\frac{\pn{2}\,\pn{x+i+1}}{c\,\pn{x+i+2}},\\
\frac{[n]_{\phi}\,[j]_{\phi}}{[n+j-1]_{\phi}}&=\frac{\pn{n}\,\pn{j}}{c\,\pn{n+j-1}},\\
\frac{[m]_{\phi}\,[y']_{\phi}}{[y+y']_{\phi}}&=\frac{\pn{m}\,\pn{y'}}{c\,\pn{y+y'}},
\end{align*}
and \eqref{eq:stat-c4} follows from the first relation of \eqref{eq:stat-c1} for $y=n$, where $\GR(n)=\pf{n-1}$. For the other formulas, one counts the deformed numbers. The coefficients $\Rbins{n}{k}$ and the quotients $\pn{mn}/\pn{m}$ are of degree zero in $c$, which settles \eqref{eq:XB}--\eqref{eq:ZF}, \eqref{eq:fusion-binom}, \eqref{eq:BF-conv-R}, \eqref{eq:rec-power-RB} and \eqref{eq:rec-power-RF}. The quotients
\begin{align*}
&\frac{\pf{r}}{\Pch{\pn{x+i+1}}{r}},\quad \frac{[j]_{r,\mathcal{R}(p,q)}}{[n+j-1]_{r,\mathcal{R}(p,q)}},\quad \frac{[k]_{r,\mathcal{R}(p,q)}}{[n-k+r]_{r,\mathcal{R}(p,q)}},\\
&\frac{\Pch{\pn{x}}{k}\,\Pch{\pn{y}}{n-k}}{\Pch{\pn{x+y}}{n}},\quad \frac{\pn{x+k_{i}}}{\pn{x+y+i}},\quad \frac{\Pch{\pn{x}}{r}}{\Pch{\pn{y-r}}{r}},\quad \frac{\pn{x+k}}{\pn{y+n-k-1}},\\
&\frac{\Pch{\pn{x}}{m}\,\Pch{\pn{y}}{n}}{\Pch{\pn{x+y}}{n+m}},\quad \frac{\pn{n+m}\,\pn{x+m}}{\pn{m+1}\,\pn{x+y+n+m}}
\end{align*}
contain as many deformed numbers in the numerator as in the denominator, which settles \eqref{eq:occ-fact}, \eqref{eq:BE-can}, \eqref{eq:FD-can}, \eqref{eq:BE-share}, \eqref{eq:FD-config}--\eqref{eq:FD-extreme}, \eqref{eq:FD-fug}, \eqref{eq:FD-fug-post}, \eqref{eq:BNB-R}, \eqref{eq:BNB-rec} and \eqref{eq:common-vacuum}. In \eqref{eq:fusion-beta} and \eqref{eq:cond-beta}, the factors of $c$ are
\begin{align*}
\frac{c^{-1}\cdot c^{-1}}{c^{-1}}&=c^{-1}=\frac{c^{y-1}\cdot c^{y'-1}}{c^{y+y'-1}},\qquad c\cdot c^{-1}=1,
\end{align*}
and $\frac{\partial}{\partial x}\log\BR(x,n)$ does not depend on $c$ in \eqref{eq:BE-number}. Finally, the probabilities are given by the forms in $\fq$ of the proofs, in which neither $c$ nor $\phi_{1}$ appears, and $T=\fq^{J}/\phi_{1}$, $T'=\fq^{L}/\phi_{1}$. \hfill\(\Box\)

\begin{theorem}[Gauged covariances and entropies]\label{thm:new-gauge}
Suppose $\Hgauge$, $x,y>0$ and $n\in\mathbb{N}$. Then
\begin{align}
\pn{a+1}\,\pn{a+b}-\pn{a}\,\pn{a+b+1}&=\pn{1}\,(\phi_{1}\phi_{2})^{a}\,\pn{b},\qquad a,b\in\mathbb{C},\label{eq:gc1}\\
\mathrm{Var}[w]&=\phi_{2}^{2y}\,\frac{\pn{1}\,(\phi_{1}\phi_{2})^{x}\,\pn{x}\,\pn{y}}{\pn{x+y}^{2}\,\pn{x+y+1}},\label{eq:gc2}\\
\mathrm{Cov}(J,K)&=-\frac{\pn{1}^{2}}{(\phi_{1}-\phi_{2})^{2}}\sum_{i\geq0}\frac{(\phi_{1}\phi_{2})^{x+y+i}}{\pn{x+y+i}^{2}},\label{eq:gc3}\\
\MM_{a}[\eta]&=\Big(\frac{\phi_{1}-\phi_{2}}{\pn{1}}\Big)^{n(a-1)}\prod_{i=0}^{n-1}\frac{\pn{x+i}^{a}}{\pn{a(x+i)}},\label{eq:gc5}\\
-\partial_{\mathcal{R}(p,q)}\MM_{t}[P]\Big|_{t=1}&=\pn{1}\,\frac{\MM_{\phi_{2}}[P]-\MM_{\phi_{1}}[P]}{\phi_{1}-\phi_{2}} .\label{eq:gc6}
\end{align}
The Shannon entropies depend only on $\fq$, $x$, $y$, $n$ and $k$.
\end{theorem}
{\it Proof.}
Write each formula for $[a]_{\phi}=c^{-1}\pn{a}$. In identity \eqref{eq:turan}, the left-hand side contains two deformed numbers and the right-hand side only one:
\begin{align*}
c^{-2}\big(\pn{a+1}\pn{a+b}-\pn{a}\pn{a+b+1}\big)&=c^{-1}\,(\phi_{1}\phi_{2})^{a}\,\pn{b}.
\end{align*}
The quotient \eqref{eq:var-w} contains two deformed numbers in the numerator and three in the denominator, whence the factor $c^{-2}\cdot c^{3}=c$; each term of \eqref{eq:pair-cov} contains $[x+y+i]_{\phi}^{-2}=c^{2}\pn{x+y+i}^{-2}$. In \eqref{eq:MB}, each factor $[x+i]_{\phi}^{a}/[a(x+i)]_{\phi}$ equals $c^{1-a}\pn{x+i}^{a}/\pn{a(x+i)}$. Finally, $\partial_{\mathcal{R}(p,q)}=c\,\partial_{\phi}$. The forms in $\fq$ of the laws $\pi_{n;x,y}$ and $\mathfrak{h}_{n,m;k}$ and of the entropies contain neither $c$ nor $\phi_{1}$. \hfill\(\Box\)

\begin{proposition}[Gauged hypergeometric series]\label{prop:hyp-gauge}
Suppose $\Hgauge$, $x,y>0$, $n,r\in\mathbb{N}$ and $r<y$. Relations \eqref{eq:hA-conv}, \eqref{eq:hA-F}--\eqref{eq:hA-one}, \eqref{eq:hA-heine}--\eqref{eq:hA-avF}, \eqref{eq:hA-dN}, \eqref{eq:hA-dM}, \eqref{eq:hA-tail} and \eqref{eq:hA-add}--\eqref{eq:hA-retro} are unchanged, and
\begin{align}
\EE\big[\fq^{-rM}\,[M]_{r,\fq}\big]&=\pn{1}^{-r}\,\phi_{1}^{-r(n+x-1)-\binom{r}{2}}\,\phi_{2}^{\,r(y-r)}\,\frac{\Pch{\pn{n}}{r}\,\Pch{\pn{x}}{r}}{\Pch{\pn{y-r}}{r}} .\label{eq:hA-gauge}
\end{align}
\end{proposition}
{\it Proof.}
With $\Pch{\pn{a}}{k}=c^{k}\,\Pch{[a]_{\phi}}{k}$ and $\pf{k}=c^{k}\,[k]_{\phi}!$, the general term of \eqref{eq:hA-def2} contains the factor
\begin{align*}
\frac{(c^{k})^{r}}{(c^{k})^{r-1}\,c^{k}}&=1 .
\end{align*}
Hence the series do not depend on $c$, nor do the prefactors $\Pch{\pn{y}}{n}/\Pch{\pn{s}}{n}$ and $\Rbins{m}{k}/\Rbins{n+m}{k}$. In \eqref{eq:hA-tail}, $\pn{x}\,\BR(x,y)=c\,[x]_{\phi}\cdot c^{-1}\mathfrak{B}_{\phi}(x,y)$. In \eqref{eq:hA-mom}, the quotient contains $2r$ deformed numbers in the numerator and $r$ in the denominator, whence the factor $c^{-r}$. \hfill\(\Box\)

Table~\ref{tab:cases} translates these results for the main deformations \cite{ChakrabartiJagannathan, Mahouton_Kyemba_Rpq_calculs, HounkonnouNgompe, JagannathanSrinivasa}; the data $(\phi_{1},\phi_{2},c)$ are those of \cite{PI}. The column $\beta\delta$ is the gap between two levels in units of temperature. Two deformations with the same ratio $\fq$ describe the same gas.

\begin{table}[ht]
\centering
\caption{Physical parameters of the two gases.}\label{tab:cases}
\renewcommand{\arraystretch}{1.5}
\resizebox{\linewidth}{!}{%
\begin{tabular}{llll}
\hline
Deformation & $(\phi_{1},\phi_{2},c)$ & $\fq$ & $\beta\delta$\\
\hline
Jagannathan-Srinivasa Rao, $0<q<p$ & $(p,q,1)$ & $q/p$ & $\log(p/q)$\\
Jackson, $0<q<1$ & $(1,q,1)$ & $q$ & $\log(1/q)$\\
Chakrabarti-Jagannathan, $pq<1$ & $(p^{-1},q,1)$ & $pq$ & $-\log(pq)$\\
Generalized $q-$Quesne, $pq<1$ & $(q^{-1},p,p/q)$ & $pq$ & $-\log(pq)$\\
Hounkonnou-Ngompe, $pq<1$ & $(p^{-\mu}q^{\nu-1},\,p^{1-\mu}q^{\nu},\,hp^{1-\mu}q^{\nu-1})$ & $pq$ & $-\log(pq)$\\
\hline
\end{tabular}}
\end{table}

\medskip\noindent\textbf{Jagannathan-Srinivasa Rao deformation.}
For $0<q<p$, $\phi_{1}=p$, $\phi_{2}=q$ and $[a]_{p,q}=(p^{a}-q^{a})/(p-q)$. The filling rule of the Fermi gas, the variance of the fugacity and the covariance of the pair are
\begin{align*}
\PP(\xi_{i}=1\,|\,\mathcal{F}_{i})&=q^{\,y+i-k_{i}}\,\frac{[x+k_{i}]_{p,q}}{[x+y+i]_{p,q}},\qquad
\mathrm{Var}[w]=q^{2y}\,\frac{(pq)^{x}\,[x]_{p,q}\,[y]_{p,q}}{[x+y]_{p,q}^{2}\,[x+y+1]_{p,q}},\\
\mathrm{Cov}(J,K)&=-\sum_{i\geq0}\frac{(pq)^{x+y+i}}{(p^{x+y+i}-q^{x+y+i})^{2}}.
\end{align*}
The fraction of variance revealed by the gas is $(q/p)^{x+y}$, and the deformed entropy of a uniform block with $W$ states is $(W^{1-q}-W^{1-p})/(p-q)$.

The generating function of the fermion number is
\begin{align*}
\EE\big[t^{N}\big]&=p^{nx}\prod_{i=0}^{n-1}\frac{[y+i]_{p,q}}{[x+y+i]_{p,q}}\;{}_{2}F_{1}^{(p,q)}\left(\begin{matrix}-n,\,x\\ 1-n-y\end{matrix}\,\middle|\,p^{1-x-y}q\,t\right) .
\end{align*}

\medskip\noindent\textbf{Jackson's case.}
For $\phi_{1}=1$ and $\phi_{2}=q$, the deformed entropy is the Tsallis entropy of index $q$, where $q$ is at the same time the Boltzmann factor of the gas. With $[a]_{q}=(1-q^{a})/(1-q)$,
\begin{align*}
\SR[X,Y]&=\SR[X]+\SR[Y]+(1-q)\,\SR[X]\,\SR[Y]\qquad\text{($X$, $Y$ independent),}\\
\SR[\eta]&=\frac{1}{1-q}\Bigg((1-q)^{n(q-1)}\prod_{i=0}^{n-1}\frac{[x+i]_{q}^{\,q}}{[q(x+i)]_{q}}-1\Bigg),
\end{align*}
the first relation resulting from \eqref{eq:SR-add} with $\MM_{1}=1$ and $\MM_{q}[X]=1+(1-q)\SR[X]$.

The generating functions \eqref{eq:hA-F} and \eqref{eq:hA-B} are then the usual basic series
\begin{align*}
\EE\big[t^{N}\big]&=\frac{(q^{y};q)_{n}}{(q^{x+y};q)_{n}}\;{}_{2}\phi_{1}\left(\begin{matrix}q^{-n},\,q^{x}\\ q^{1-n-y}\end{matrix}\,\middle|\,q;\,q\,t\right),\qquad
\EE\big[t^{M}\big]=\frac{(q^{y};q)_{n}}{(q^{x+y};q)_{n}}\;{}_{2}\phi_{1}\left(\begin{matrix}q^{n},\,q^{x}\\ q^{x+y+n}\end{matrix}\,\middle|\,q;\,q^{y}t\right) .
\end{align*}

\medskip\noindent\textbf{Deformations with ratio $pq$.}
The Chakrabarti-Jagannathan, generalized $q-$Quesne and Hounkonnou-Ngompe deformations have, for $pq<1$, the same ratio $\fq=pq$. They therefore describe the same gas, with gap $\beta\delta=\log\frac{1}{pq}$, and the same urn. For Chakrabarti-Jagannathan, $\phi_{1}\phi_{2}=q/p$ and $\pn{a}=(p^{-a}-q^{a})/(p^{-1}-q)$, whence
\begin{align*}
\mathrm{Var}[w]&=q^{2y}\Big(\frac qp\Big)^{x}\frac{\pn{x}\,\pn{y}}{\pn{x+y}^{2}\,\pn{x+y+1}},\\
\SR\big[\tfrac1W,\ldots,\tfrac1W\big]&=\frac{W^{1-q}-W^{1-1/p}}{p^{-1}-q} .
\end{align*}
For $p<1$ and $q<1$, one has $\phi_{2}<1<\phi_{1}$, so that the deformed entropy is concave (Theorem~\ref{thm:SR}). For the other two deformations, the factor $\pn{1}=c$ of Theorem~\ref{thm:new-gauge} enters. Only the deformed entropy then distinguishes the three deformations.

\section{Conclusion and open questions}\label{sec:II-concl}

We were looking for the physical system described by the $\mathcal{R}(p,q)-$deformed beta functions of \cite{PI}. This system is a pair of quantum gases with equidistant levels. At fixed fugacity, the first kind is the grand partition function of the bosons, and the second a sum over fugacities of the inverse of that of the fermions (Theorem~\ref{thm:partition-beta}). At random fugacity, the two functions become prior laws, and a single urn contains the two gases: its successive draws are the fermionic levels, and stopping it at the $n-$th black ball gives the bosons (Theorem~\ref{thm:BF-common}). Hypergeometric series confirm this unity. The two gases have the same ${}_{2}F_{1}^{\mathcal{R}(p,q)}$ series, up to the sign of the first parameter (Theorem~\ref{thm:hyp-gas}). Chu-Vandermonde, Gauss and Heine are then no longer three identities to be checked, but three ways of saying that probabilities sum to one, with or without knowledge of the fugacity (Theorem~\ref{thm:hyp-heine}).

To observe the gas is to shift the arguments of the beta functions. Explicit conditional probabilities, expectations and covariances result (Theorems~\ref{thm:bayes-beta}, \ref{thm:cov-eps} and~\ref{thm:pair-cov}). One fact seems to us specific to the deformed case: since the total number of particles is finite, even a complete observation leaves an uncertainty on the fugacity (Theorem~\ref{thm:martingale}), and the covariance of the pair $(J,K)$ is its measure. Conditional entropy quantifies this loss, and the deformed entropy follows the addition formula of the deformed numbers (Theorems~\ref{thm:pair-ent} and~\ref{thm:SR}).

These results concern several disciplines. In statistical physics, the model is a solvable example of superstatistics \cite{BeckCohen2003} for indistinguishable particles, with any number of levels. It makes it possible to separate two effects that data mix: exclusion or bunching on the one hand, uncertainty on the fugacity on the other. In probability, the two deformed beta laws are conjugate for ordered, non-identically distributed observations, and they give a case, entirely computable, in which infinitely many observations do not suffice to identify the parameter. On the side of special functions, the shift rules of the beta functions become rules of conditioning, their logarithmic convexity a positivity of relative entropy, and the transformations of ${}_{2}\phi_{1}$ series equalities between two ways of counting. For quantum algebras, finally, the ratio $\fq=\phi_{2}/\phi_{1}$ is a Boltzmann factor, and several deformations of the literature therefore describe one and the same gas (Theorem~\ref{thm:stat-gauge}).

These results have limits. The levels are equidistant and the particles do not interact. The fermions considered are without degeneracy: each level is empty or occupied. A usual gas of spin $\left(\frac{1}{2}\right)$ fermions, with two spin states per spatial level, would require two copies of the urn with a common fugacity, whose cross covariances would be given by \eqref{eq:eps-cond}. We have not compared the model with any experimental data. Three questions remain open and follow directly from the computations. The first concerns other spectra: one should replace $\fq^{i}$ by a general sequence, and determine which laws of the fugacity remain conjugate when the levels are no longer equidistant. The second is the passage from two to $r$ coupled modes. The partition function should be a deformed beta function of several variables, the laws those of \cite{Melong2022} or deformed Dirichlet laws, and the generating functions multiple hypergeometric series. The third is the probabilistic reading of the transformations of ${}_{3}\phi_{2}$ series and of the Saalschütz-type summations, which conditioning on two variables should produce.

Two applications seem to us to have priority. For cold atoms, the task is to estimate $x$, $y$ and $\fq$ from occupations measured in a harmonic trap, and then to test the filling rule \eqref{eq:FD-fill}. In information theory, it remains to give an operational meaning to the $\mathcal{R}(p,q)-$deformed entropy, for instance by means of a coding problem. The question of when the correlations computed here become entanglement is the subject of \cite{PB}.

\end{document}